\documentclass[11pt]{article}

\usepackage[a4paper,margin=1in,marginparsep=3mm,marginparwidth=20mm]{geometry}
\usepackage{marginnote}
\usepackage[T1]{fontenc}
\usepackage{xcolor}
\usepackage{lmodern,microtype,amsmath,amssymb,amsthm,booktabs}
\usepackage{mathtools}
\usepackage{thm-restate}
\usepackage{enumitem}
\usepackage{tikz,float,graphicx}
\usetikzlibrary{backgrounds}

\definecolor{countblue}{HTML}{2864A0}
\definecolor{countorange}{HTML}{B96516}
\definecolor{countgreen}{HTML}{237A65}
\definecolor{maskpurple}{HTML}{7952A3}

\newcommand{\seedterm}[1]{\textcolor{countgreen}{#1}}
\newcommand{\maskterm}[1]{\textcolor{maskpurple}{#1}}
\newcommand{\trackterm}[1]{\textcolor{countorange}{#1}}
\colorlet{spoilerred}{red!60!black}
\tikzset{
 counter location/.style={draw,rounded corners=2pt,align=center,
   minimum width=19mm,minimum height=10mm,inner sep=3pt,font=\small},
 counter main/.style={counter location,draw=countblue,fill=countblue!10},
 counter first/.style={counter location,draw=countorange,fill=countorange!12},
 counter second/.style={counter location,draw=countgreen,fill=countgreen!12},
 counter end/.style={counter location,draw=black!55,fill=black!5},
 counter link/.style={draw=black!65,thick},
 counter label/.style={fill=white,inner sep=3pt,font=\small}
}

\usepackage[colorlinks=true,allcolors=black]{hyperref}
\usepackage[capitalise,nameinlink]{cleveref}

\DeclareRobustCommand{\Spoiler}{\texorpdfstring{\textcolor{spoilerred}{\textnormal{\textsc{Spoiler}}}}{Spoiler}}
\DeclareRobustCommand{\Duplicator}{\texorpdfstring{\textcolor{countblue}{\textnormal{\textsc{Duplicator}}}}{Duplicator}}
\newcommand{\pebbledvertex}[2]{%
  \tikz[baseline=(pebbled.base)]{%
    \node[draw=none,fill=#1!10,rounded corners=2pt,
      inner xsep=2pt,inner ysep=1pt] (pebbled) {$#2$};}}
\newcommand{\spebble}[1]{\pebbledvertex{spoilerred}{#1}}
\newcommand{\dpebble}[1]{\pebbledvertex{countblue}{#1}}

\usepackage{bm}

\newcommand{\graphvertex}[3]{%
  \mathrm{#1}\if\relax\detokenize{#2}\relax\else_{#2}\fi
  \IfValueT{#3}{\bm{[}#3\bm{]}}}
\NewDocumentCommand{\vcoord}{m o}{\seedterm{\graphvertex{crd}{#1}{#2}}}
\NewDocumentCommand{\vtrack}{m o}{\trackterm{\graphvertex{trk}{#1}{#2}}}
\NewDocumentCommand{\vmask}{m o}{\maskterm{\graphvertex{msk}{#1}{#2}}}
\NewDocumentCommand{\vupdate}{m o}{\graphvertex{upd}{#1}{#2}}
\NewDocumentCommand{\vcoef}{m o}{\maskterm{\graphvertex{coef}{#1}{#2}}}
\NewDocumentCommand{\vsum}{m o}{\graphvertex{sum}{#1}{#2}}
\NewDocumentCommand{\vjunc}{m o}{\graphvertex{junc}{#1}{#2}}

\newtheorem{theorem}{Theorem}[section]
\newtheorem{lemma}[theorem]{Lemma}
\newtheorem{fact}[theorem]{Fact}
\newtheorem{corollary}[theorem]{Corollary}
\newtheorem{observation}[theorem]{Observation}
\theoremstyle{definition}
\newtheorem{definition}[theorem]{Definition}
\newtheorem{example}[theorem]{Example}
\newtheorem{remark}[theorem]{Remark}

\newcommand{\laxurl}[2]{\href{https://laxarchive.org/lax-119563/Lax119563.#1.html}{#2}}
\newcommand{\laxnote}[1]{\leavevmode\marginnote{\raggedright\upshape\sffamily\scriptsize\color{blue!60!black}%
  \rlap{\tikz[baseline=(lax.base)]\node[rounded corners=2pt,fill=green!12,line width=0.4pt,inner xsep=3pt,inner ysep=3pt,outer sep=0pt] (lax) {#1};}}\ignorespaces}
\newcommand{\laxarchive}[1]{\laxnote{\laxurl{#1}{LaxLeanArchive}}}

\newcommand{\F}{\mathbb F_2}

\newcommand{\supp}{\operatorname{supp}}

\newcommand{\rank}{\operatorname{rank}}

\newcommand{\Var}{\operatorname{Var}}
\newcommand{\Eqs}{\operatorname{Eqs}}

\newcommand{\CA}{{\mathcal A}}

\newcommand{\CD}{{\mathcal D}}
\newcommand{\CE}{{\mathcal E}}
\newcommand{\CF}{{\mathcal F}}

\newcommand{\CH}{{\mathcal H}}
\newcommand{\CI}{{\mathcal I}}

\newcommand{\CK}{{\mathcal K}}

\newcommand{\CM}{{\mathcal M}}

\newcommand{\CP}{{\mathcal P}}

\newcommand{\complexityclass}[1]{\textnormal{\textsf{#1}}}

\newcommand{\PTIME}{\complexityclass{PTIME}}
\newcommand{\NP}{\complexityclass{NP}}

\newcommand{\EXPTIME}{\complexityclass{EXPTIME}}

\newcommand{\XP}{\complexityclass{XP}}
\newcommand{\Wone}{\complexityclass{W[1]}}
\newcommand{\TC}{\complexityclass{TC}}

\newcommand{\WLDistinguishing}{\textnormal{\textsc{WL Distinguishing}}}
\newcommand{\kWLDistinguishing}[1][k]{\textnormal{\ensuremath{#1}-\WLDistinguishing}}

\title{Lower Bounds for the Weisfeiler--Leman Algorithm\\via Implicit Parity Systems}

\usepackage{authblk}
\author[1,2]{Radu Curticapean}
\author[2]{Mingjun Liu}
\author[3]{Daniel Neuen}
\author[1]{Tim Seppelt}
\affil[1]{IT University Copenhagen, Denmark}
\affil[2]{University of Regensburg, Germany}
\affil[3]{TU Dresden, Germany}

\begin{document}
\normalmarginpar
\pagenumbering{gobble}
\maketitle
\begin{abstract}
The $k$-dimensional Weisfeiler--Leman algorithm ($k$-WL) is a simple combinatorial algorithm that was originally designed as a heuristic for the graph isomorphism problem, but which also has surprising connections to areas such as logic, homomorphism counts, linear programming, proof complexity, (symmetric) algebraic complexity, and machine learning.

In this work, we obtain several new lower bounds in the context of WL:
\begin{itemize}
  \item For every fixed $k \geq 3$, whether two given graphs $G_0,G_1$ are distinguished by $k$-WL cannot be decided (unconditionally) in time $O(n^{k-1-\varepsilon})$ for any $\varepsilon > 0$.
  This lower bound almost matches the classical upper bound of $O(n^{k+1}\log n)$.
  Also, when $k$ is part of the input, the problem is \EXPTIME-complete and \XP-complete.
  \item The iteration number of $k$-WL is $\Omega(n^{k-1})$. This improves over a previous lower bound of $\Omega(n^{k/2})$ [JACM 2025] and precisely matches a recently obtained upper bound.
  \item We obtain an almost optimal lower bound of $2^{\Omega(n^{k-1})}$ on the witness size for homomorphism indistinguishability over the class of graphs of treewidth at most $k$, which is known to characterize $k$-WL.
\end{itemize}
All results are obtained via a unified framework. We introduce the notion of implicit parity systems, which are succinctly represented equation systems over $\F$.
For each implicit parity system with $k$ coordinate blocks, we construct a pair of graphs such that $k$-WL exactly simulates a unit propagation process of the underlying equation system.
This unit propagation process is sufficiently general to allow modeling of arbitrary computations.
We expect this machinery to have further applications in related areas such as proof complexity. 
\end{abstract}

\newpage
\pagenumbering{arabic}

\section{Introduction}

The Weisfeiler--Leman (WL) algorithm~\cite{WL1968} iteratively colors tuples of vertices in a graph $G$, attempting to assign different colors to structurally different tuples, i.e., tuples that cannot be mapped to each other by an automorphism of $G$.
Its one-dimensional version, also known as \emph{color refinement}, starts by assigning the same color to every vertex. In each round, the new color of a vertex consists of its current color and the multiset of current colors of its neighbors. The process terminates when the coloring has \emph{stabilized}, i.e., when a further refinement step would not split any color class.
A run of color refinement is shown below.

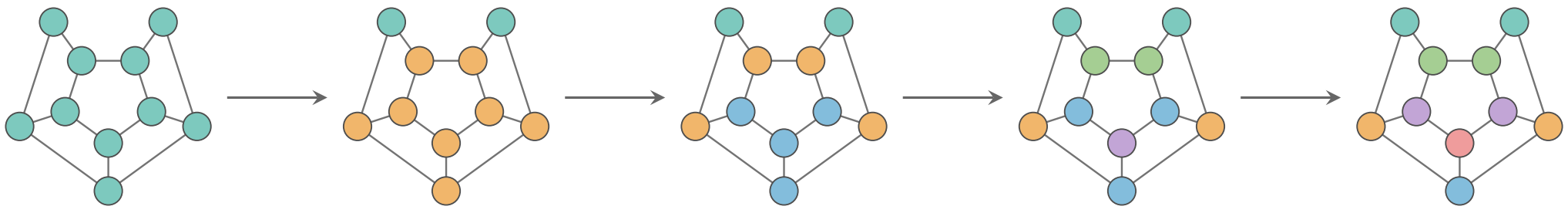
\begin{figure}[H]
\centering
\begingroup
\definecolor{wlzero}{HTML}{7DC9BE}
\definecolor{wlone}{HTML}{F1B66B}
\definecolor{wltwo}{HTML}{83BDDC}
\definecolor{wlthree}{HTML}{A5CE93}
\definecolor{wlfour}{HTML}{C2A5D6}
\definecolor{wlfive}{HTML}{EF9C9C}
\tikzset{wl vertex/.style={circle,draw=black!70,line width=.35pt,
  minimum size=2.4mm,inner sep=0pt},
  wl color 0/.style={fill=wlzero},wl color 1/.style={fill=wlone},
  wl color 2/.style={fill=wltwo},wl color 3/.style={fill=wlthree},
  wl color 4/.style={fill=wlfour},wl color 5/.style={fill=wlfive}}
\newcommand{\wlteaserpanel}[2]{%
  \begin{scope}[xshift=#1cm]
    \foreach \i in {0,...,4} {
      \pgfmathsetmacro{\angle}{126-72*\i}
      \pgfmathtruncatemacro{\j}{\i+5}
      \coordinate (v\i) at (\angle:.8);
      \coordinate (v\j) at (\angle:.39);
    }
    \draw[black!55,line width=.45pt]
      (v1)--(v2)--(v3)--(v4)--(v0)
      (v5)--(v6)--(v7)--(v8)--(v9)--(v5);
    \foreach \i in {0,...,4} {
      \pgfmathtruncatemacro{\j}{\i+5}
      \draw[black!55,line width=.45pt] (v\i)--(v\j);
    }
    \foreach \v/\c in {#2}
      \node[wl vertex,wl color \c] at (v\v) {};
  \end{scope}}
\begin{tikzpicture}
\wlteaserpanel{0}{0/0,1/0,2/0,3/0,4/0,5/0,6/0,7/0,8/0,9/0}
\wlteaserpanel{2.9}{0/0,1/0,2/1,3/1,4/1,5/1,6/1,7/1,8/1,9/1}
\wlteaserpanel{5.8}{0/0,1/0,2/1,3/2,4/1,5/1,6/1,7/2,8/2,9/2}
\wlteaserpanel{8.7}{0/0,1/0,2/1,3/2,4/1,5/3,6/3,7/2,8/4,9/2}
\wlteaserpanel{11.6}{0/0,1/0,2/1,3/2,4/1,5/3,6/3,7/4,8/5,9/4}
\foreach \x in {0,2.9,5.8,8.7}
  \draw[->,>=stealth,black!60,line width=.6pt]
    (\x+1.02,0)--(\x+1.88,0);
\end{tikzpicture}
\endgroup
\end{figure}

For every $k \geq 2$, the $k$-dimensional version ($k$-WL) instead colors $k$-tuples of vertices of $G$.
The initial colors record equalities and adjacencies between the coordinates of each tuple, and 
the coloring is refined iteratively using information from tuples that differ in at most one position, until it stabilizes.
Below is a run for $k=2$ on the graph above, with pairs arranged in matrix form. Note that the first figure shows the adjacency matrix of $G$ (with a special symbol marking diagonal entries).

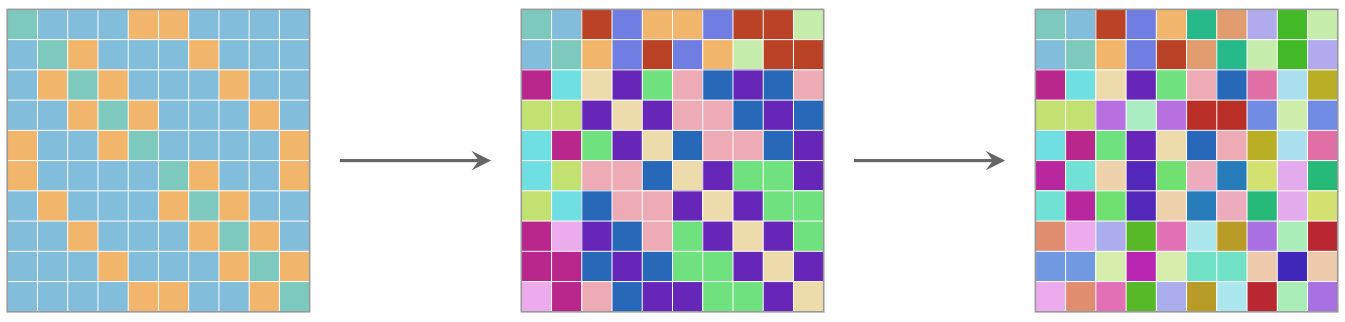
\begin{figure}[H]
\centering
\begingroup
\definecolor{wlpair0}{HTML}{7DC9BE}
\definecolor{wlpair1}{HTML}{F1B66B}
\definecolor{wlpair2}{HTML}{83BDDC}
\definecolor{wlpair3}{HTML}{B94227}
\definecolor{wlpair4}{HTML}{707DE1}
\definecolor{wlpair5}{HTML}{C6EDAB}
\definecolor{wlpair6}{HTML}{B9278D}
\definecolor{wlpair7}{HTML}{70DFE1}
\definecolor{wlpair8}{HTML}{EDDBAB}
\definecolor{wlpair9}{HTML}{6627B9}
\definecolor{wlpair10}{HTML}{70E17F}
\definecolor{wlpair11}{HTML}{EDABB5}
\definecolor{wlpair12}{HTML}{2768B9}
\definecolor{wlpair13}{HTML}{C3E170}
\definecolor{wlpair14}{HTML}{EBABED}
\definecolor{wlpair15}{HTML}{27B98A}
\definecolor{wlpair16}{HTML}{E19C70}
\definecolor{wlpair17}{HTML}{B1ABED}
\definecolor{wlpair18}{HTML}{44B927}
\definecolor{wlpair19}{HTML}{E170A7}
\definecolor{wlpair20}{HTML}{ABDFED}
\definecolor{wlpair21}{HTML}{B9AF27}
\definecolor{wlpair22}{HTML}{B870E1}
\definecolor{wlpair23}{HTML}{ABEDC2}
\definecolor{wlpair24}{HTML}{B92F27}
\definecolor{wlpair25}{HTML}{708BE1}
\definecolor{wlpair26}{HTML}{CEEDAB}
\definecolor{wlpair27}{HTML}{B9279F}
\definecolor{wlpair28}{HTML}{70E1D4}
\definecolor{wlpair29}{HTML}{EDD2AB}
\definecolor{wlpair30}{HTML}{5327B9}
\definecolor{wlpair31}{HTML}{70E171}
\definecolor{wlpair32}{HTML}{EDABBE}
\definecolor{wlpair33}{HTML}{277BB9}
\definecolor{wlpair34}{HTML}{D2E170}
\definecolor{wlpair35}{HTML}{E3ABED}
\definecolor{wlpair36}{HTML}{27B978}
\definecolor{wlpair37}{HTML}{E18D70}
\definecolor{wlpair38}{HTML}{ABADED}
\definecolor{wlpair39}{HTML}{57B927}
\definecolor{wlpair40}{HTML}{E170B5}
\definecolor{wlpair41}{HTML}{ABE7ED}
\definecolor{wlpair42}{HTML}{B99C27}
\definecolor{wlpair43}{HTML}{A970E1}
\definecolor{wlpair44}{HTML}{ABEDB9}
\definecolor{wlpair45}{HTML}{B92732}
\definecolor{wlpair46}{HTML}{7099E1}
\definecolor{wlpair47}{HTML}{D7EDAB}
\definecolor{wlpair48}{HTML}{B927B2}
\definecolor{wlpair49}{HTML}{70E1C5}
\definecolor{wlpair50}{HTML}{EDCAAB}
\definecolor{wlpair51}{HTML}{4127B9}
\begin{tikzpicture}[x=2mm,y=-2mm]
\begin{scope}[xshift=0.0cm]
\foreach \j/\c in {0/0,1/2,2/2,3/2,4/1,5/1,6/2,7/2,8/2,9/2}
  \fill[wlpair\c] (\j,0) rectangle ++(1,1);
\foreach \j/\c in {0/2,1/0,2/1,3/2,4/2,5/2,6/1,7/2,8/2,9/2}
  \fill[wlpair\c] (\j,1) rectangle ++(1,1);
\foreach \j/\c in {0/2,1/1,2/0,3/1,4/2,5/2,6/2,7/1,8/2,9/2}
  \fill[wlpair\c] (\j,2) rectangle ++(1,1);
\foreach \j/\c in {0/2,1/2,2/1,3/0,4/1,5/2,6/2,7/2,8/1,9/2}
  \fill[wlpair\c] (\j,3) rectangle ++(1,1);
\foreach \j/\c in {0/1,1/2,2/2,3/1,4/0,5/2,6/2,7/2,8/2,9/1}
  \fill[wlpair\c] (\j,4) rectangle ++(1,1);
\foreach \j/\c in {0/1,1/2,2/2,3/2,4/2,5/0,6/1,7/2,8/2,9/1}
  \fill[wlpair\c] (\j,5) rectangle ++(1,1);
\foreach \j/\c in {0/2,1/1,2/2,3/2,4/2,5/1,6/0,7/1,8/2,9/2}
  \fill[wlpair\c] (\j,6) rectangle ++(1,1);
\foreach \j/\c in {0/2,1/2,2/1,3/2,4/2,5/2,6/1,7/0,8/1,9/2}
  \fill[wlpair\c] (\j,7) rectangle ++(1,1);
\foreach \j/\c in {0/2,1/2,2/2,3/1,4/2,5/2,6/2,7/1,8/0,9/1}
  \fill[wlpair\c] (\j,8) rectangle ++(1,1);
\foreach \j/\c in {0/2,1/2,2/2,3/2,4/1,5/1,6/2,7/2,8/1,9/0}
  \fill[wlpair\c] (\j,9) rectangle ++(1,1);
\foreach \i in {1,...,9}
  \draw[white,line width=.18pt] (0,\i)--(10,\i) (\i,0)--(\i,10);
\draw[black!40,line width=.3pt] (0,0) rectangle (10,10);
\end{scope}
\begin{scope}[xshift=3.4cm]
\foreach \j/\c in {0/0,1/2,2/3,3/4,4/1,5/1,6/4,7/3,8/3,9/5}
  \fill[wlpair\c] (\j,0) rectangle ++(1,1);
\foreach \j/\c in {0/2,1/0,2/1,3/4,4/3,5/4,6/1,7/5,8/3,9/3}
  \fill[wlpair\c] (\j,1) rectangle ++(1,1);
\foreach \j/\c in {0/6,1/7,2/8,3/9,4/10,5/11,6/12,7/9,8/12,9/11}
  \fill[wlpair\c] (\j,2) rectangle ++(1,1);
\foreach \j/\c in {0/13,1/13,2/9,3/8,4/9,5/11,6/11,7/12,8/9,9/12}
  \fill[wlpair\c] (\j,3) rectangle ++(1,1);
\foreach \j/\c in {0/7,1/6,2/10,3/9,4/8,5/12,6/11,7/11,8/12,9/9}
  \fill[wlpair\c] (\j,4) rectangle ++(1,1);
\foreach \j/\c in {0/7,1/13,2/11,3/11,4/12,5/8,6/9,7/10,8/10,9/9}
  \fill[wlpair\c] (\j,5) rectangle ++(1,1);
\foreach \j/\c in {0/13,1/7,2/12,3/11,4/11,5/9,6/8,7/9,8/10,9/10}
  \fill[wlpair\c] (\j,6) rectangle ++(1,1);
\foreach \j/\c in {0/6,1/14,2/9,3/12,4/11,5/10,6/9,7/8,8/9,9/10}
  \fill[wlpair\c] (\j,7) rectangle ++(1,1);
\foreach \j/\c in {0/6,1/6,2/12,3/9,4/12,5/10,6/10,7/9,8/8,9/9}
  \fill[wlpair\c] (\j,8) rectangle ++(1,1);
\foreach \j/\c in {0/14,1/6,2/11,3/12,4/9,5/9,6/10,7/10,8/9,9/8}
  \fill[wlpair\c] (\j,9) rectangle ++(1,1);
\foreach \i in {1,...,9}
  \draw[white,line width=.18pt] (0,\i)--(10,\i) (\i,0)--(\i,10);
\draw[black!40,line width=.3pt] (0,0) rectangle (10,10);
\end{scope}
\begin{scope}[xshift=6.8cm]
\foreach \j/\c in {0/0,1/2,2/3,3/4,4/1,5/15,6/16,7/17,8/18,9/5}
  \fill[wlpair\c] (\j,0) rectangle ++(1,1);
\foreach \j/\c in {0/2,1/0,2/1,3/4,4/3,5/16,6/15,7/5,8/18,9/17}
  \fill[wlpair\c] (\j,1) rectangle ++(1,1);
\foreach \j/\c in {0/6,1/7,2/8,3/9,4/10,5/11,6/12,7/19,8/20,9/21}
  \fill[wlpair\c] (\j,2) rectangle ++(1,1);
\foreach \j/\c in {0/13,1/13,2/22,3/23,4/22,5/24,6/24,7/25,8/26,9/25}
  \fill[wlpair\c] (\j,3) rectangle ++(1,1);
\foreach \j/\c in {0/7,1/6,2/10,3/9,4/8,5/12,6/11,7/21,8/20,9/19}
  \fill[wlpair\c] (\j,4) rectangle ++(1,1);
\foreach \j/\c in {0/27,1/28,2/29,3/30,4/31,5/32,6/33,7/34,8/35,9/36}
  \fill[wlpair\c] (\j,5) rectangle ++(1,1);
\foreach \j/\c in {0/28,1/27,2/31,3/30,4/29,5/33,6/32,7/36,8/35,9/34}
  \fill[wlpair\c] (\j,6) rectangle ++(1,1);
\foreach \j/\c in {0/37,1/14,2/38,3/39,4/40,5/41,6/42,7/43,8/44,9/45}
  \fill[wlpair\c] (\j,7) rectangle ++(1,1);
\foreach \j/\c in {0/46,1/46,2/47,3/48,4/47,5/49,6/49,7/50,8/51,9/50}
  \fill[wlpair\c] (\j,8) rectangle ++(1,1);
\foreach \j/\c in {0/14,1/37,2/40,3/39,4/38,5/42,6/41,7/45,8/44,9/43}
  \fill[wlpair\c] (\j,9) rectangle ++(1,1);
\foreach \i in {1,...,9}
  \draw[white,line width=.18pt] (0,\i)--(10,\i) (\i,0)--(\i,10);
\draw[black!40,line width=.3pt] (0,0) rectangle (10,10);
\end{scope}
\foreach \x in {0,3.4}
  \draw[->,>=stealth,black!60,line width=.6pt]
    ([xshift=\x cm]2.2cm,-1cm)--([xshift=\x cm]3.2cm,-1cm);
\end{tikzpicture}
\endgroup
\end{figure}

The $k$-WL algorithm is most commonly applied as a \emph{graph isomorphism} heuristic:
If it detects different color statistics in graphs $G$ and $H$, then they are not isomorphic.
The converse fails unless $k = \Omega(n)$ \cite{CFI}, but the $1$-WL algorithm is nevertheless a key ingredient of virtually all practical graph isomorphism solvers \cite{AS2021,JK2007,JK2011,LPFA2009,McKay1981,MP2014} and is already powerful enough to serve as a complete isomorphism test for almost all graphs~\cite{BES1980}.
While $1$-WL fails to distinguish non-isomorphic \emph{regular} graphs, the $2$-WL algorithm even distinguishes almost all pairs of non-isomorphic regular graphs \cite{Bollobas1982}.

The $k$-WL algorithm is also widely used as a subroutine in theoretical isomorphism algorithms (see, e.g., \cite{ANPZ2026,GN2026TwinWidth,NeuenTopological2024,NeuenGenus2024}), most notably in Babai's quasipolynomial-time isomorphism test \cite{Babai2016}, which uses dimension $k = O(\log n)$ (see also \cite{GN2021,GS2020,NeuenSurvey2026} for surveys).
For many restricted classes of graphs, $k$-WL gives a complete isomorphism test for some fixed $k \geq 1$.
For example, $3$-WL identifies every planar graph \cite{KPS2019}. More generally, every class of graphs $\mathcal G$ excluding a fixed minor $H$ is handled by $k$-WL \cite{Grohe2017} for some $k \geq 1$ depending only on $H$.
Other examples include interval graphs \cite{EPT2000} and classes of bounded rank-width \cite{GN2023}.

Remarkably, the relevance of the WL algorithm reaches beyond isomorphism testing into a vast number of other, seemingly unrelated, areas. This suggests that it captures a fundamental mathematical concept.
More concretely, its expressive power can be characterized \emph{exactly} via bounded-variable fragments of first-order logic with counting \cite{CFI,IL1990} and corresponding pebble games \cite{hella_logical_1996}, homomorphism counts \cite{dvorak_recognizing_2010,DGR}, linear programming relaxations \cite{AM2013,GO2012}, proof complexity \cite{BG}, and concepts from category theory \cite{dawar_lovasz-type_2021,abramsky_pebbling_2017}.
Moreover, there are important connections to combinatorial optimization \cite{GKMS2014}, (symmetric) algebraic complexity \cite{dawar_symmetric_2020,dawar_symmetric_2026,dwivedi_lower_2026}, and machine learning \cite{GroheGNN2021,Morris2019,MorrisSurvey2023}, as well as recent applications to temporal graphs \cite{KKM2026}.

\subsection{Complexity of Distinguishing Graphs by WL}

In the following, we write $n$ and $m$ for the numbers of vertices and edges of a graph $G$, respectively.
The $1$-WL coloring can be computed in $O((n+m) \log n)$ time (see, e.g., \cite{BBG2017}).
For $k \geq 2$, the $k$-WL coloring can be computed in time $O(n^{k+1}\log n)$ \cite{IL1990}.
Trivially, computing the entire $k$-WL coloring requires at least time $n^{k}$, since an algorithm needs to output a color for every $k$-tuple of vertices.
However, in many applications, there is no need to output the entire coloring, which in principle may enable faster algorithms.

Arguably, the most fundamental computational task in this context is the \kWLDistinguishing{} problem: 
Given two graphs $G$ and $H$, it asks whether $k$-WL distinguishes between $G$ and $H$. Formally, is there a color of $k$-tuples that appears a different number of times in $G$ than in $H$?
We also consider \WLDistinguishing{} with $k$ as part of the input (e.g., Babai's algorithm chooses $k = O(\log n)$).
Clearly, the above upper bounds still apply by simply computing the $k$-WL colorings for both graphs and then comparing color histograms.
On the other hand, since the output is now only a single bit, faster algorithms are not ruled out a priori.

\paragraph{Fixed dimension.}
For every fixed $k \geq 1$, Grohe~\cite{Grohe} proved that \kWLDistinguishing{} is \PTIME{}-complete (see also \cite{LRS} for a simplified proof).
Although this identifies the correct complexity class of this problem, the result gives little insight into the best possible running time for solving \kWLDistinguishing{}, even under standard complexity assumptions.
As our first main result, we prove an \emph{unconditional} running time lower bound for \kWLDistinguishing{} that almost matches the upper bounds from above.

\begin{restatable}{theorem}{mainruntimelowerbound}
    \label{thm:main-runtime}
    \laxarchive{RuntimeLowerBound}
    For every fixed $k \geq 3$ and $\varepsilon > 0$, no deterministic multitape Turing machine solves \kWLDistinguishing{} in time $O(n^{k-1-\varepsilon})$.
\end{restatable}

We stress that the lower bound is unconditional; our proof builds on the time hierarchy theorem and provides a simulation of arbitrary Turing machines within the iterative refinement process of WL. 
Results of this flavor have previously been known for existential pebble games~\cite{Berkholz}.\footnote{This result is related, since $k$-WL is characterized by \emph{bijective pebble games} \cite{CFI,IL1990,hella_logical_1996}; our proofs make heavy use of this characterization. However, existential pebble games allow for easier modeling of computations, and our unconditional lower bounds match existing upper bounds more closely.}

\paragraph{Unbounded dimension.}
Determining the complexity of \WLDistinguishing{} with $k$ as part of the input has repeatedly been posed as an open problem (see, e.g., \cite{Berkholz,BN,LRS,seppelt_algorithmic_2024}).
Prior to this work, this problem was known only to be \NP{}-hard \cite{LRS,seppelt_algorithmic_2024} and was conjectured to be \EXPTIME{}-complete (see, e.g., \cite{BN}).
We confirm this conjecture and fully settle the classical complexity of \WLDistinguishing{}.
We also settle its parameterized complexity, where even \Wone{}-hardness was previously open~\cite{Berkholz,seppelt_algorithmic_2024}.

\begin{restatable}{theorem}{mainwlcomplexity}
    \label{thm:main-xp-exptime}
    \laxarchive{EXPTIMEHardness}
    The problem \WLDistinguishing{} is \EXPTIME{}-complete when the dimension $k$ is part of the input.
    \laxarchive{XPHardness}It is \XP{}-complete when parameterized by $k$.
\end{restatable}

\subsection{Iteration Number}

Another key parameter of the $k$-WL algorithm is its \emph{iteration number}, i.e., the number of rounds it requires until stabilization (see, e.g., \cite{KieferThesis2020}).
This number naturally plays a role in the algorithms discussed above.
For example, it is known that $O(\log n)$ iterations of $k$-WL can be computed in $\TC^1$ \cite{GV2006}, which gives rise to a parallel graph isomorphism algorithm for graph classes on which $O(\log n)$ iterations of $k$-WL suffice for a complete isomorphism test (such results are known for, e.g., planar graphs \cite{GK}, graphs of bounded treewidth \cite{GV2006}, and interval graphs \cite{BGKO2023}).

Moreover, for many of the characterizations of WL in different areas mentioned above, the iteration number has natural correspondences.
For example, the expressive power of $k$-WL is characterized by $\mathsf{C}^{k+1}$, the $(k+1)$-variable fragment of first-order logic with counting quantifiers, and the iteration number directly corresponds to the quantifier depth of the formulas.

\paragraph{Upper bounds.}
Since the partitions into color classes of tuples are iteratively refined in $k$-WL, the algorithm trivially terminates after at most $n^{k}-1$ refinement steps.
For $k = 1$, Kiefer and McKay proved that this bound is in fact optimal \cite{KM2020} for infinitely many instances.
In contrast, for $k = 2$, D\"oring and Neuen~\cite{DN} recently showed that $2$-WL always requires at most $O(n)$ iterations, improving over previous bounds from \cite{KS2019,LPS2019} and asymptotically matching Fürer's $\Omega(n)$ lower bound~\cite{Furer}.
For $k \geq 3$, the best known upper bound is $O(n^{k-1})$ \cite{DN}.

\paragraph{Lower bounds.}
The first super-linear lower bound on the iteration number was obtained by Berkholz and Nordström~\cite{BN}, who proved that $k$-WL requires $n^{\Omega(k/\log k)}$ iterations to stabilize in the worst case.
This was improved to $n^{\Omega(k)}$ in \cite{GLN}.
However, both papers provide only $k$-ary \emph{relational structures}, and their lower bounds do not apply to graphs.
The first super-linear lower bound for \emph{graphs} was obtained by Grohe, Lichter, Neuen and Schweitzer~\cite{GLNS}, who proved that $k$-WL requires $\Omega_{k}(n^{k/2})$ iterations, even improving over the previous lower bounds for arbitrary structures.
Still, a significant gap remained between upper and lower bounds for all $k \geq 3$.

We close this gap and improve the lower bound to match the upper bound of $O(n^{k-1})$ (up to constant factors in $k$).
In fact, as in previous works \cite{BN,GLN,GLNS}, we obtain pairs of graphs that are distinguished only after $\Omega_k(n^{k-1})$ rounds.

\begin{restatable}{theorem}{mainroundlowerbound}
    \label{thm:main-round-number}
    \laxarchive{IterationNumber}
    Let $k \geq 3$ be fixed.
    For every $n_0 \in \mathbb{N}$ there are some $n \geq n_0$ and $n$-vertex graphs $G_0,G_1$ such that $k$-WL distinguishes between $G_0$ and $G_1$, but only after $\Omega_k(n^{k-1})$ iterations.
\end{restatable}

Via the correspondence with logic, the theorem also gives lower bounds on the quantifier depth required in the logic $\mathsf{C}^{k+1}$.
The graph pairs from the theorem are distinguished by a sentence in $\mathsf{C}^{k+1}$, but every such sentence needs to have quantifier depth at least $\Omega_k(n^{k-1})$.

Let us also remark that lower bounds on the iteration number of WL are tied to proof complexity (see, e.g., \cite{RFJNP2024,BLV}), and we expect our improved lower bounds as well as the underlying proof technique to have further implications in this area.

\subsection{Witness Size}

Theorem~\ref{thm:main-round-number} can also be interpreted in the context of homomorphism counts.
Lov\'asz~\cite{lovasz_operations_1967} proved that two graphs $G,H$ are isomorphic if and only if $\hom(F,G)=\hom(F,H)$ for every graph $F$.
Here, $\hom(F,G)$ denotes the number of homomorphisms from $F$ to $G$.
Dvo\v{r}\'ak~\cite{dvorak_recognizing_2010} proved that two graphs $G,H$ are not distinguished by $k$-WL if and only if $\hom(F,G) = \hom(F,H)$ for every graph $F$ of treewidth at most $k$.
More generally, we call two graphs $G,H$ \emph{homomorphism indistinguishable} over a graph class $\CF$ if $\hom(F,G) = \hom(F,H)$ for all $F \in \CF$.
Inspired by the result of Dvo\v{r}\'ak \cite{dvorak_recognizing_2010} (see also \cite{DGR}) as well as Man\v{c}inska and Roberson's characterization of homomorphism indistinguishability over planar graphs in terms of quantum isomorphism~\cite{MR2020}, the area of homomorphism indistinguishability has established itself as a field in its own right \cite{cerny_homomorphism_2025,CNNSY2026,GRS2025,Kristjansson26,NS2026,roberson_oddomorphisms_2026,seppelt_algorithmic_2024}.
We also refer to \cite{SeppeltThesis2024} for further background.

In this context, a natural question concerns the \emph{witness size} of a graph $F \in \CF$ required to distinguish two given graphs $G,H$ if they are homomorphism distinguishable over $\CF$.
Via the characterization of \cite{dvorak_recognizing_2010,DGR} (see also \cite{AFSS,dawar_lovasz-type_2021}), Theorem~\ref{thm:main-round-number} directly provides a lower bound on the depth of witnesses.
More precisely, consider the $n$\nobreakdash-vertex graphs $G,H$ from Theorem~\ref{thm:main-round-number}.
For a graph $F$ of treewidth at most $k$ that witnesses $\hom(F,G) \neq \hom(F,H)$, every width\nobreakdash-$k$ tree decomposition of $F$ has depth at least $\Omega_k(n^{k-1})$.
However, in the general context of homomorphism indistinguishability, the much more natural witness size measure is the \emph{number of vertices} rather than the decomposition depth.
Here, our methods give the following exponential lower bound.

\begin{theorem}[restate=mainwitnesssize,name={}]
    \label{thm:main-witness-size}
    \laxarchive{WitnessLowerBound}
    Let $k \geq 3$ be fixed. For every $n_0 \in \mathbb{N}$ there exist some $n \geq n_0$
    and $n$-vertex graphs $G_0,G_1$, distinguished by $k$-WL, such that every colored
    graph $F$ with $\operatorname{tw}(F) \leq k$ and $\hom(F,G_0) \neq \hom(F,G_1)$
    satisfies $|V(F)| \geq 2^{\Omega_k(n^{k-1})}$.
\end{theorem}

This is tight up to a logarithmic factor in the exponent: every pair of
$n$-vertex graphs distinguished by $k$-WL already has a witness with
$2^{O_k(n^{k-1}\log n)}$ vertices (Section~\ref{sec:hom-upper-bound}),
using the stabilization bound of D\"oring and Neuen~\cite{DN}.
We thereby improve upon the previous best upper bound of $2^{O_k(n^{k+1})}$ from \cite{seppelt_algorithmic_2024}.
We note that, in recent independent work, Lichter and Vinall-Smeeth \cite{lichter_almost-tight_2026} give a $2^{\Omega_k(n^{k/2})}$ lower bound.

\subsection{AI Statement}

On 19~September 2026, we used ChatGPT-6 to find a proof of $\mathsf{W[1]}$-hardness of $k$-WL indistinguishability.
The proof was based on a reduction from the problem of deciding whether a linear system of equations $Ax =b$ over $\mathbb{F}_2$ contains an unsatisfiable $k$-set of equations.
In the following days, we used ChatGPT to push this argument further:
On 28~September, ChatGPT constructed the compiler that yielded the $\mathsf{EXPTIME}$- and $\mathsf{XP}$-completeness results.
On the same day, it proved the $\Omega(n^{k-1})$ lower bound on the iteration number and the $2^{\Omega_k(n^{k-1})}$ lower bound on the size of the pattern that distinguishes the graphs via homomorphism counts.
On 29~September, we used Claude to recover $\mathsf{PTIME}$-completeness of $k$-WL with fixed~$k$, as first shown by Grohe~\cite{Grohe}.
On the same day, ChatGPT produced the unconditional time lower bound (Theorem~\ref{thm:main-runtime}).

On 7~October, we published the then-current version of the manuscript on Zenodo~\cite{zenodo} in light of the following events.\footnote{See \url{https://curticapean.net/math-notes/results/the-complexity-of-weisfeiler-leman-refinement}.} 

On 6 October 2026 at 11:58 pm CEST, OpenAI published four preprints \cite{OA2,OA1,OA3,OA4} dated 25 September 2026 pertaining to lower bounds for the Weisfeiler--Leman algorithm. Among the claimed results are the $\mathsf{EXPTIME}$-completeness of deciding $k$-WL indistinguishability when $k$ is part of the input \cite{OA4} and an unconditional $n^{ck}$-time lower bound for some absolute constant $c > 0$ and sufficiently large $k$ \cite{OA3}.
OpenAI's results include no $\mathsf{XP}$-completeness result (\cref{thm:main-xp-exptime}), iteration number lower bound (\cref{thm:main-round-number}), or homomorphism witness lower bound (\cref{thm:main-witness-size}).
Their unconditional runtime lower bound \cite{OA3} is superseded by our \cref{thm:main-runtime}.

Another key difference between this work and OpenAI's preprints is that our results all follow from the same graph compiler construction whereas their four papers \cite{OA2,OA1,OA3,OA4} appear isolated and ad~hoc. 

As indicated above, all results in this paper are obtained with the help of ChatGPT-6 and Claude. Both tools were also used heavily to support the writing process.
However, we stress that the current write-up, particularly its unified view of our results via a common technical framework (see Section~\ref{sec:technical-overview}), is largely driven by the authors and is the result of many discussions between the authors and the large language models.

The authors verified the correctness and originality of all content, including references.
Lean formalizations of our results can be found at~\cite{lax-119563}.

\section{Technical overview}\label{sec:technical-overview}

In this section, we give an overview of the technical ingredients used to prove Theorems~\ref{thm:main-runtime}--\ref{thm:main-witness-size}.
All results use the same key technical tool:

\begin{center}
\begin{minipage}{0.85\linewidth}
\centering
We map a large class of \textbf{succinctly represented linear systems} over $\F$ efficiently into \textbf{pairs of small graphs} such that $k$-WL on the graph pairs behaves like \emph{unit propagation} on these linear systems.
\end{minipage}
\end{center}

Precedents for making WL simulate computations include Grohe's one-way switches~\cite{Grohe}, the color-refinement circuit gadgets of Arvind, K\"obler, Rattan, and Verbitsky~\cite{AKRV}, and the higher-dimensional circuit constructions of Lichter, Ra{\ss}mann, and Schweitzer~\cite{LRS}.
The main contribution of our paper lies in developing a succinct translation (a \emph{compiler}) from unit propagation processes into $k$-WL.
Our compiler gives tight control over the resulting graph size, WL dimension, number of refinement rounds, and the size of homomorphism witnesses. 
Combined with encodings of Turing machine computations into unit propagation on succinct linear systems, it yields the lower bounds in Theorems~\ref{thm:main-runtime}--\ref{thm:main-witness-size} as relatively direct consequences.

\subsubsection*{Parity systems}

Throughout this paper, we work with \emph{parity systems}, which are merely linear equation systems over $\F$ in a certain normal form. 
Formally, a parity system is a triple $\CP = (V,\CH,K_0)$ consisting of a finite variable set $V=\{X_1,\ldots,X_n\}$ over $\F$,
a set of homogeneous linear equations $\CH$ on two or three variables each, and initial facts $K_0\subseteq V\times\F$.
Each initial fact $(X,b) \in K_0$ is interpreted as setting $X = b$.

\begin{example}[A path of equalities]\label{ex:path-parity-system-technical}
Consider variables $X_1,\ldots,X_n$, for $n\geq3$, and the equations
\begin{equation}
  \label{eq:path-parity-system-technical}
  X_1+X_2=0,\quad X_2+X_3=0,\quad\ldots,\quad X_{n-1}+X_n=0.
\end{equation}
These equations force all variables to have the same value.
With initial facts $X_1=1$ and $X_n=1$, the system is satisfiable.
With $X_1=1$ and $X_n=0$, it is inconsistent.
\end{example}

Parity systems dressed up as graphs are a well-known weak spot of $k$-WL, going back to the seminal work of Cai, Fürer, and Immerman~\cite{CFI}, who show that $k$-WL for every fixed $k \in \mathbb N$ fails to distinguish certain natural graph encodings of parity systems.
The reason is that $k$-WL cannot reproduce the global linear reasoning about linear systems that enables efficient techniques such as Gaussian elimination~\cite{CFI,ABD}.
In fact, variants of parity systems underlie many existing hardness results for $k$-WL (see, e.g., \cite{BN,Furer,GLN,GLNS,roberson_oddomorphisms_2026}). They also provide hard instances in proof complexity (see, e.g., \cite{Tseitin1970,Urquhart1987}) and other areas (see, e.g., \cite{ABD,AD,Hastad2001,Schoenebeck2008}).

\subsubsection*{Unit propagation on parity systems}
As mentioned above, $k$-WL for fixed $k \in \mathbb N$ cannot reproduce Gaussian elimination. 
Our construction even makes $k$-WL regress to \emph{unit propagation}, a near-trivial local rule for deriving new facts about the underlying parity system.
For an equation $h\colon X+Y+Z=0$ on three variables, the rules are
\[
  \frac{Y=0\quad Z=0}{X=0}
  \qquad
  \frac{Y=0\quad Z=1}{X=1}
  \qquad
  \frac{Y=1\quad Z=1}{X=0}.
\]
The roles of $X,Y,Z$ are interchangeable in that knowing the values of any two variables determines the third.
Equations on two variables are handled in the same way.
A conflict occurs when both $X=0$ and $X=1$ have been inferred for some variable $X$.
This proof system uses the equations in $\CH$ to infer only new \emph{facts} $X=b$. The set $\CH$ remains fixed.

We define $\tau(\CP)$ to be the first round with a conflict, or $\infty$ if no conflict occurs.
For example, with the initial facts $X_1=1$ and $X_n=0$, the system $\CP$ from Example~\ref{ex:path-parity-system-technical} has $\tau = \lfloor n/2\rfloor$:
The initial facts propagate inward one ``edge'' per round, and a contradiction
appears only when they meet.
This simple example forms the basis for Fürer's linear lower bound on the iteration number of $k$-WL~\cite{Furer}, obtained by creating suitable gadgets for each variable and equation.

However, note that if $\tau(\CP) < \infty$, then $\tau(\CP) \leq 2n$, since there are only $2n$ possible facts to discover.
Hence, as long as variables and equations are encoded explicitly (i.e., there is a separate gadget for each variable or equation), we cannot hope to surpass the linear lower bound.

\subsubsection*{Previous implicit representations of large parity systems}
Recent works on $k$-WL~\cite{BN,GLN,GLNS} obtain superlinear lower bounds on the iteration number by using \emph{compression arguments}:
Starting with variants of parity systems whose associated structures require many WL rounds, these approaches ``compress'' the resulting pairs of relational structures to reduce their number of vertices.
Thus, variables and equations are no longer represented by individual gadgets.
However, previous approaches to compression are quite limited:
The constructions in~\cite{BN,GLN} require stronger properties of the initial parity system and produce only $k$-ary relational structures, whereas the compression in~\cite{GLNS} is tailored to the specific parity system underlying Fürer's linear lower bound~\cite{Furer} and does not achieve optimal compression.

\subsubsection*{Our implicit representations}

To resolve the above issues, and as our first main contribution, we introduce a certain succinct representation of parity systems that (i) can model general Turing machine computations and also (ii) admits an efficient translation into suitable graph pairs for $k$-WL. Unit propagation in the parity system corresponds directly to propagation of color information by the Weisfeiler--Leman algorithm.
The translation preserves three key resource measures required for our main theorems:
\begin{enumerate}[label = (\Alph*)]
  \item The number of coordinates needed to ``read'' a variable in the implicit parity system directly corresponds to the WL dimension.
  \item The derivation length in the parity system determines the number of
WL refinement rounds.
  \item The size of a derivation tree controls the size of a homomorphism witness.
\end{enumerate}

As a striking example of these properties, we obtain the tight WL-round lower bound from Theorem~\ref{thm:main-round-number} by compiling a basic counter program that uses $(k-1)\log n$ bits and merely increments a number $2^{(k-1)\log n} = n^{k-1}$ times.
This program is compiled into an implicit parity system and then into a pair of graphs $(G_0,G_1)$ on $O_k(n)$ vertices.
The execution of $k$-WL on $(G_0,G_1)$ precisely parallels the execution of the counter program, with $\Theta_k(1)$ refinement rounds corresponding to one step of the program execution.
Since the counter program runs for $n^{k-1}$ steps, $k$-WL requires $\Omega_k(n^{k-1})$ iterations to stabilize.

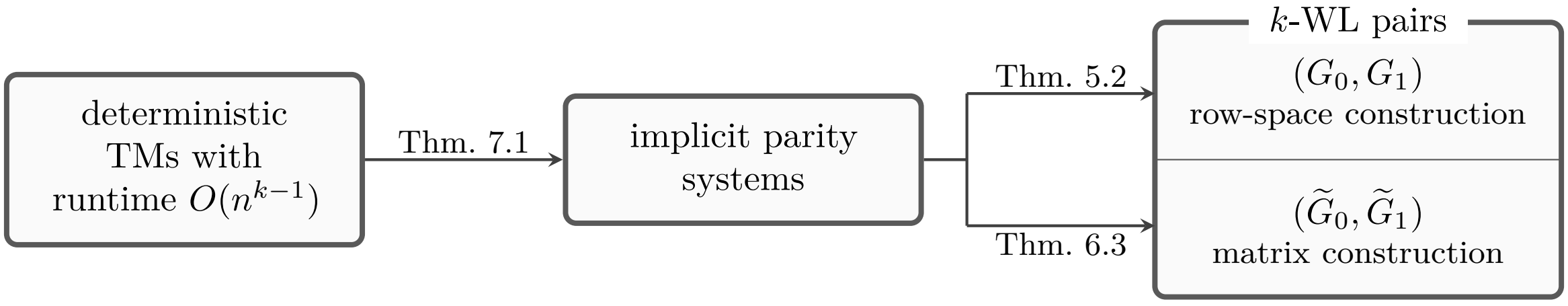
\begin{figure}
\centering
\begin{tikzpicture}[
  x=1cm,y=1cm,font=\small,>=stealth,
  pipeline box/.style={draw=black!65,line width = 1.5pt,fill=black!2,rounded corners=3pt,
    text width=3cm,minimum height=1.25cm,inner sep=2.5mm,align=center},
  pipeline arrow/.style={->,thick,draw=black!75},
  pipeline label/.style={font=\footnotesize,inner sep=1.5pt}
]
\node[pipeline box] (pipeline-programs) at (0.7,0)
  {deterministic TMs with\\runtime $O(n^{k-1})$};
\node[pipeline box] (pipeline-parity) at (6.2,0)
  {implicit parity\\systems};

\draw[draw=black!65,line width = 1.5pt,fill=black!2,rounded corners=3pt]
  (10.25,-1.35) rectangle (14.25,1.35);
\draw[draw=black!65] (10.25,0) -- (14.25,0);
\node[fill=white,inner xsep=2mm,inner ysep=0.5mm] at (12.25,1.35)
  {$k$-WL pairs};
\node[align=center,text width=3.6cm] at (12.25,0.65)
  {$(G_0,G_1)$\\[-1pt]\footnotesize row-space construction};
\node[align=center,text width=3.6cm] at (12.25,-0.65)
  {$(\widetilde G_0,\widetilde G_1)$\\[-1pt]\footnotesize matrix construction};

\draw[pipeline arrow] (pipeline-programs.east) --
  node[pipeline label,above] {Thm.~\ref{thm:dtm-unified-reduction}}
  (pipeline-parity.west);
\draw[thick,draw=black!75] (pipeline-parity.east) -- (8.4,0);
\draw[thick,draw=black!75] (8.4,-0.65) -- (8.4,0.65);
\draw[pipeline arrow] (8.4,0.65) --
  node[pipeline label,above] {Thm.~\ref{thm:compiler}} (10.25,0.65);
\draw[pipeline arrow] (8.4,-0.65) --
  node[pipeline label,below] {Thm.~\ref{thm:compiler-matrix}} (10.25,-0.65);
\end{tikzpicture}
\caption{Deterministic multitape Turing machines with a runtime bound $O(n^{k-1})$ are compiled into implicit parity systems and then into a pair of graphs for $k$-WL.
 Our constructions (the \emph{row-space} and \emph{matrix} compilers) differ only in how they realize a specific gadget.
 Their resource guarantees are incomparable; we choose the suitable variant depending on the application.}
\label{fig:technical-pipeline}
\end{figure}

The same compilation essentially works for arbitrary deterministic Turing machines terminating in at most $O(n^{k-1})$ steps (the resulting graph pairs are slightly larger and have size $\widetilde{O}_k(n)$, where $\widetilde{O}(\cdot)$ hides poly-logarithmic factors).
For example, Theorem~\ref{thm:main-runtime} is then obtained via the time hierarchy theorem.
Figure~\ref{fig:technical-pipeline} summarizes the common pipeline.

We view the definition of \emph{implicit parity systems} (Section~\ref{sec:parity-systems}) and the graph construction that turns an implicit parity system into a $k$-WL pair of graphs (Section~\ref{sec:graph-compiler}) as the key technical contributions of this work.
Below, we first use Theorem~\ref{thm:main-round-number} as a guiding example to illustrate the key techniques.
Afterwards, we briefly discuss how the other results can be obtained from the same pipeline.

\subsection{Formal specification of implicit parity systems}
\label{subsec:technical-parity}

We start by representing variables by \emph{addresses} consisting of $k$ \emph{blocks}; in the later graph construction, each address is represented by a $k$-tuple of vertices, one vertex per block of the address.
The number of blocks equals the WL dimension.

\paragraph{Addresses.}
The variables of our implicit parity systems will be indexed by \emph{addresses}.
Fix $k\geq3$ and $\ell \geq 1$.
We use the \emph{coordinate set} $\mathfrak{C} \coloneqq [k]\times\F^\ell$, consisting of $k$ \emph{blocks}, each a copy of~$\F^\ell$.
We call the elements of $\F^\ell$ \emph{block coordinates}.
An \emph{address} is a tuple
\begin{equation}
  \label{eq:checksum-condition}
  a = (a_1,\dots,a_k) \in (\F^{\ell})^k \quad\text{such that}\quad \sum_{i = 1}^k a_i = 0;
\end{equation}  
we write $\Sigma$ for the set of addresses.
Observe that such a tuple can also be viewed as the set of coordinates $\{(1,a_1),\dots,(k,a_k)\}$.
In the constructed graphs, the idea is to have a pair of vertices for each coordinate; selecting $k$ such coordinates then allows us to fix an address and thus a variable.

Our arguments also require an alternative description of addresses and a more general set of \emph{codewords}.
Indeed, an address can also be represented as a vector $a \in \F^{\mathfrak{C}}$ (to be precise, as the indicator vector of $\{(1,a_1),\dots,(k,a_k)\}$).
For a vector $x \in \F^{\mathfrak{C}}$, we write $\supp(x) \coloneqq \{(i,b) \in \mathfrak{C} \mid x_{i,b} = 1\}$ for the coordinates \emph{supported} by $x$.

Let $C$ consist of the binary vectors $x \in \F^{\mathfrak{C}}$ satisfying the following conditions.
\begin{enumerate}[label = (C.\arabic*)]
  \item For $i \in [k]$, write $x_i$ for the restriction of $x$ to the block $\{i\}\times \F^\ell$.
    We require that all restrictions $x_i$ have the same parity (when summing over all entries of $x_i$) and call $x$ \emph{block-odd} or \emph{block-even} accordingly.
  \item The sum of the block coordinates $b \in \F^\ell$ over all coordinates $(i,b)$ with $x_{i,b}=1$ is the zero vector in $\F^\ell$, i.e.,
    \[\sum_{(i,b) \in \mathfrak{C}} x_{i,b}  b = 0.\]
\end{enumerate}
Being linear, these conditions define a linear code $C \subseteq \F^{\mathfrak{C}}$ that admits a matrix $B \in \F^{(k-1+\ell) \times \mathfrak{C}}$ with
$C = \ker B \coloneqq \{x \in \F^{\mathfrak{C}} \mid Bx = 0\}$; this matrix plays a key role in our graph constructions.

\begin{figure}
\centering
\begin{tikzpicture}[x=3.7mm,y=1cm]
\foreach \block/\shade in {1/black!8,2/black!18,3/black!28,4/black!38} {
 \fill[\shade] ({8*(\block-1)},-0.24) rectangle ({8*\block},0.24);
 \fill[\shade] ({8*(\block-1)},-1.14) rectangle ({8*\block},-0.66);
}
\foreach \pos/\block/\coordlabel in {0.5/1/000,1.5/1/001,2.5/1/010,3.5/1/011,4.5/1/100,5.5/1/101,6.5/1/110,7.5/1/111,13.5/2/101,18.5/3/010,28.5/4/100} {
 \draw[black!20,line width=0.3pt] (\pos,0.24) -- (\pos,0.63);
 \node[anchor=west,rotate=65,inner sep=0pt,text=black!65,
   font=\fontsize{6}{7}\selectfont] at (\pos,0.73) {$(\block,\coordlabel)$};
}
\foreach \pos in {3.5,13.5,18.5,28.5} {
 \draw[black!20,line width=0.3pt] (\pos,-0.24) -- (\pos,-0.66);
}
\foreach \pos in {10,16,23.5,31} {
 \node[text=black!65,font=\footnotesize] at (\pos,0.95) {$\cdots$};
}
\node[anchor=east,font=\footnotesize] at (-0.4,0.95) {coordinates $\mathfrak{C}$};
\node[anchor=east,font=\footnotesize] at (-0.4,0) {codeword $x$};
\node[anchor=east,font=\footnotesize] at (-0.4,-0.9) {address $a$};
\foreach \digit [count=\pos from 0] in {1,1,1,0,0,0,0,0,1,1,0,0,1,0,0,0,1,0,1,0,1,0,0,0,0,1,1,1,0,0,0,0} {
 \node[font=\ttfamily\normalsize,inner sep=0pt] at (\pos+0.5,0) {\digit};
}
\foreach \digit [count=\pos from 0] in {0,0,0,1,0,0,0,0,0,0,0,0,0,1,0,0,0,0,1,0,0,0,0,0,0,0,0,0,1,0,0,0} {
 \node[font=\ttfamily\normalsize,inner sep=0pt] at (\pos+0.5,-0.9) {\digit};
}
\node[font=\footnotesize,text=black!75] at (16,-1.65)
 {selected block coordinates: $011+101+010+100
   =000$ in $\F^3$};
\end{tikzpicture}
\caption{A codeword and an address for $k=4$, $\ell=3$; gray shades mark the four blocks.
Coordinates are shown for the first block and the address-selected entries in the other blocks.}
\label{fig:code-address}
\end{figure}
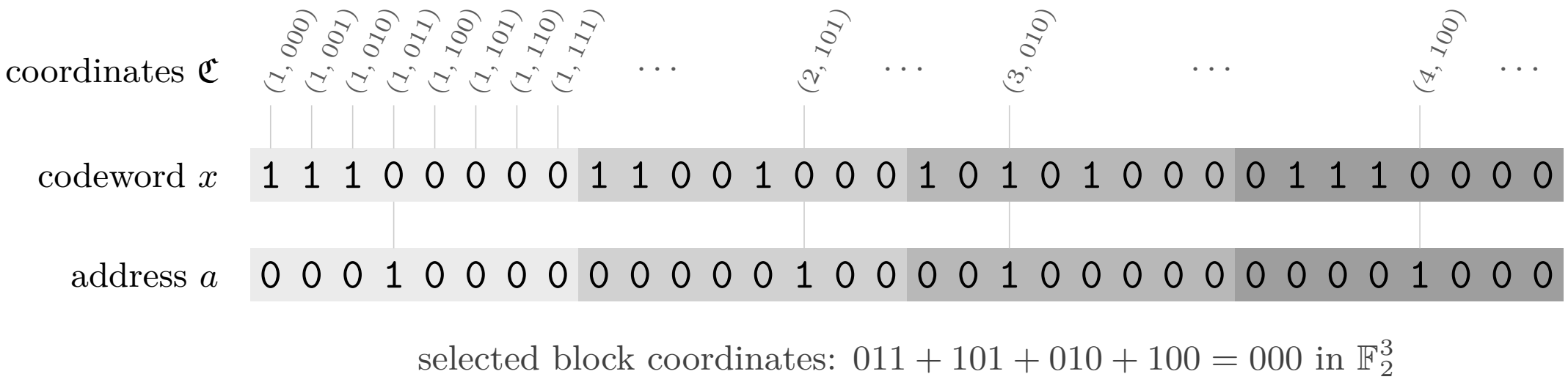

Note that addresses are exactly those codewords in $C$ with one $1$ per block; we use both representations of addresses interchangeably.
See Figure~\ref{fig:code-address} for examples of a codeword and an address.

\paragraph{Equation schemas.}
Using the addresses defined above, we can now specify the variables of our implicit linear system.
Let $W$ be a finite set of \emph{locations}.
Each variable $X_{v,a}$ is indexed by a location $v \in W$ and an address $a \in \Sigma$.
In our later machine simulation, a location can, e.g., represent a control state,
while the address bits roughly encode tape positions and time steps.
For each location $v \in W$, we choose a \emph{coordinate domain} $\mathfrak{C}_v\subseteq \mathfrak{C}$ and create variables $X_{v,a}$ for all $a \in \Sigma$ such that $\supp(a) \subseteq \mathfrak{C}_v$.

Having defined the variables, we next describe the equations, which are also represented implicitly.
More precisely, we describe families of equations among these variables by templates, called \emph{equation schemas}.
For example, one schema can simultaneously specify $X_{v,a}+X_{w,a}=0$ for every address~$a$ available at both locations $v,w \in W$.
More generally, it can restrict the coordinates available to $a$ and obtain $a'$ from $a$ by a permutation of coordinates.
We say a permutation $\pi\colon \mathfrak{C} \to \mathfrak{C}$ is \emph{block-induced} if there exist a permutation $f\colon [k] \to [k]$ and vectors $\delta_1,\dots,\delta_k \in \F^\ell$ with $\sum_{i=1}^k\delta_i=0$ such that
\[\pi(i,b) = (f(i),b + \delta_i)\]
for all $(i,b) \in \mathfrak{C}$.
For a codeword $x \in C$, we obtain $\pi x$ by permuting coordinates according to $\pi$, i.e., $(\pi x)_{i,b} = x_{\pi^{-1}(i,b)}$.
Observe that $\pi x \in C$ and, if $a \in \Sigma$ is an address, then $\pi a$ is again an address.
Of course, we also allow ternary equations.

\begin{restatable}[Equation schema]{definition}{equationschemadefinition}\label{def:equation-schema}
\laxarchive{ImplicitParitySystems}
A \emph{(ternary) equation schema} is a tuple $e=(u,v,w,\mathfrak{C}_e,\sigma,\tau,\pi)$
consisting of three distinct locations
$u,v,w\in W$, a coordinate domain $\mathfrak{C}_e\subseteq\mathfrak{C}$,
and block-induced permutations $\sigma,\tau,\pi\colon\mathfrak{C}\to\mathfrak{C}$ satisfying
\[
 \sigma(\mathfrak{C}_e)\subseteq\mathfrak{C}_u,\qquad
 \tau(\mathfrak{C}_e)\subseteq\mathfrak{C}_v,\qquad
 \pi(\mathfrak{C}_e)\subseteq\mathfrak{C}_w.
\]
Its \emph{allowed addresses} are all $a\in\Sigma$ with
$\supp(a)\subseteq\mathfrak{C}_e$. For each such address~$a$, the schema gives the equation
\[
 X_{u,\sigma a}+X_{v,\tau a}+X_{w,\pi a}=0.
\]
Analogously, a \emph{binary equation schema} is a tuple $e=(u,v,\mathfrak{C}_e,\sigma,\tau)$
consisting of two distinct locations $u,v\in W$, a coordinate domain $\mathfrak{C}_e\subseteq\mathfrak{C}$,
and block-induced permutations $\sigma,\tau\colon\mathfrak{C}\to\mathfrak{C}$ with
$\sigma(\mathfrak{C}_e)\subseteq\mathfrak{C}_u$ and $\tau(\mathfrak{C}_e)\subseteq\mathfrak{C}_v$;
for each allowed address~$a$, it gives the equation $X_{u,\sigma a}+X_{v,\tau a}=0$.
\end{restatable}

For each equation schema $e$, let $B_e$ be the restriction of the check matrix $B$ defined above to the columns in~$\mathfrak{C}_e$, with zero rows deleted.
It has no zero columns and satisfies $\ker B_e=C\cap\F^{\mathfrak{C}_e}$,
where vectors on $\mathfrak{C}_e$ are extended by zero to $\mathfrak{C}$.
Only the row space will matter, so equivalent check matrices may be used.

\begin{example}
Take $k=3$, $\ell=1$, and three locations $u,v,w$ with full coordinate domain $\mathfrak{C}$.
Set $\mathfrak{C}_e=\mathfrak{C}$, so every address is allowed.
Let $\sigma$ and $\pi$ be the identity, while $\tau$ exchanges blocks $1$ and $2$, keeping their block coordinates unchanged.
In array notation, $\tau(a_1,a_2,a_3)=(a_2,a_1,a_3)$, which preserves the checksum.
The schema specifies four equations, one for each address
$a\in\{000,011,101,110\}$:
\[
 X_{u,a}+X_{v,\tau a}+X_{w,a}=0.
\]
For instance, the address $011$ gives $X_{u,011}+X_{v,101}+X_{w,011}=0$.
The addresses $000$ and $110$ are unchanged by $\tau$.
\end{example}

We now combine such schemas and initial facts into one implicit system.

\begin{restatable}[Implicit parity system]{definition}{implicitparitysystemdefinition}\label{def:implicit-parity-system}
\laxarchive{ImplicitParitySystems}
An \emph{implicit parity system} $\CI$ consists of
\begin{enumerate}[label = (\roman*)]
  \item a finite set $W$ of locations,
  \item a coordinate set $\mathfrak{C}=[k]\times\F^\ell$ for some $k\geq3$ and $\ell\geq1$, and coordinate domains $\mathfrak{C}_v\subseteq \mathfrak{C}$ for each $v\in W$,
  \item\label{item:schema-meet} a finite set $\mathcal E$ of (binary or ternary) equation schemas whose sets of locations intersect pairwise in at most one element, and
  \item an initialization $\iota\colon W \to \{0,1,\star\}$.
\end{enumerate}

Every implicit parity system $\CI$ defines a parity system with variables and equations as described in \cref{def:equation-schema}.
For each location $v \in W$, if $\iota(v) \in \{0,1\}$, we add initial facts $(X_{v,a},\iota(v))$ for all addresses $a \in \Sigma$ such that $\supp(a) \subseteq \mathfrak{C}_v$.
If $\iota(v) = \star$, no initial facts at location $v$ are added.
\end{restatable}

With a slight abuse of notation, we also view an implicit parity system $\CI$ as a parity system.
In particular, we write $\tau(\CI)$ for its first conflict round (under unit propagation).

\paragraph{A compactly described counter.}
Implicit parity systems are powerful enough to model arbitrary computations on Turing machines compactly.
As a simple example, we briefly discuss a binary counter. 
More precisely, we can construct a small implicit parity system $\CI_{\mathrm{ctr}}^{k,\ell}$ that expands into an exponentially long path of equalities as in \eqref{eq:path-parity-system-technical} (see Section~\ref{sec:implicit-counter} for details).
Fix $k \geq 3$ and $\ell \geq 1$.
Writing the block coordinates as columns gives the address array
\begin{equation}\label{eq:address-array-technical}
 a=\left(\vphantom{\begin{matrix}(a_k)_1\\\vdots\\(a_k)_\ell\end{matrix}}
 \smash[b]{{\color{black}\underbrace{\color{black}\begin{matrix}
 (a_1)_1 & \cdots & (a_{k-1})_1\\
 \vdots & & \vdots\\
 (a_1)_\ell & \cdots & (a_{k-1})_\ell
 \end{matrix}}_{\text{data bits}}}}
 \quad
 \smash[b]{{\color{black!55}\underbrace{\color{black!55}\begin{matrix}
 (a_k)_1\\ \vdots\\ (a_k)_\ell
 \end{matrix}}_{\text{checksum}}}}
 \right)\vphantom{\underbrace{\begin{matrix}(a_k)_1\\\vdots\\(a_k)_\ell\end{matrix}}_{\text{checksum}}},
 \qquad \textcolor{black!55}{a_k=\sum_{i=1}^{k-1}a_i}.
\end{equation}
We use the first $m=(k-1)\ell$ free \emph{data bits} of an address as a binary counter.
Write $n \coloneqq 2^\ell$. Using $O(m)$ equation schemas, we can build a parity system with roughly $2^m = n^{k-1}$ variables and binary equations connecting ``successive'' variables as in \eqref{eq:path-parity-system-technical}.
Hence, $\tau(\CI_{\mathrm{ctr}}^{k,\ell}) = \Omega_k(n^{k-1})$.
Here, $n$ is also roughly the number of vertices of the graphs constructed from the implicit parity system $\CI_{\mathrm{ctr}}^{k,\ell}$.
In other words, this concrete parity system yields Theorem~\ref{thm:main-round-number}, provided we can construct a pair of graphs $G_0,G_1$ of size $O_k(n)$ that are distinguished by $k$-WL only after $\tau(\CI_{\mathrm{ctr}}^{k,\ell})$ rounds.

\subsection{Graph construction and bijective pebble games}
\label{subsec:technical-compiler}

Given an implicit parity system $\CI = (W,\mathfrak{C},(\mathfrak{C}_v)_{v \in W},\CE,\iota)$, where $\mathfrak{C} = [k] \times \F^\ell$, we construct a pair of vertex-colored graphs\footnote{A vertex-colored graph is a pair $(G,\chi_G)$ where $\chi_G\colon V(G) \to \CK$ assigns each vertex a color from a set of colors $\CK$. Using standard gadgets (see, e.g., \cite{LRS}), one can remove the vertex colors while preserving all relevant properties.} $G_0,G_1$ that are distinguished by $k$-WL if and only if $\tau(\CI) < \infty$.
Moreover, if $\tau(\CI) < \infty$, the two graphs are distinguished by $k$-WL after $\Theta_k(\tau(\CI))$ rounds.

\paragraph{Bijective pebble game.} We analyze the WL algorithm through the \emph{bijective pebble game} with $k+1$ pebble pairs, which is known to characterize WL~\cite{CFI,hella_logical_1996,IL1990} (see also \cite{Grohe2017,KieferThesis2020}).
The game is played in rounds between two players, called \Spoiler{} and \Duplicator{}.
There are $k+1$ pebble pairs $(p_1,q_1),\dots,(p_{k+1},q_{k+1})$, initially placed beside the graphs.
Each round proceeds as follows.
First, \Spoiler{} picks up a pebble pair $(p_i,q_i)$ for some $i \in [k+1]$.
Then \Duplicator{} chooses a bijection $f\colon V(G_0) \to V(G_1)$ (the constructed graphs always have the same number of vertices).
Finally, \Spoiler{} chooses a vertex $v \in V(G_0)$ and sets $p_i = v$ and $q_i = f(v)$ (i.e., he places the $i$-th pebble pair on $(v,f(v))$).
\Spoiler{} wins the game if the mapping induced by $p_i \mapsto q_i$ is not a partial isomorphism.\footnote{In particular, a partial isomorphism requires $p_i$ and $q_i$ to have the same color.} \Duplicator{} wins if the game proceeds indefinitely.

\paragraph{Row-space construction.}
Now, roughly speaking, the graphs $G_0$ and $G_1$ are constructed as follows (here, we describe the \emph{row-space construction}; some of our arguments require a slightly modified construction, which we refer to as the \emph{matrix construction}).
For each location $v \in W$ and each coordinate $c \in \mathfrak{C} = [k] \times \F^\ell$ (we assume $\mathfrak{C}_v = \mathfrak{C}$ for simplicity), we introduce the following vertices to represent variables and initial facts.
\begin{itemize}
  \item If $v$ is uninitialized (i.e., $\iota(v) = \star$), use the pair
  $\textcolor{countgreen}{\{\vcoord{v,c}[0],\vcoord{v,c}[1]\}}$ in both graphs.
  \item If $v$ is initialized (i.e., $\iota(v) \in \{0,1\}$), use a singleton depending on the graph:
  use $\textcolor{countgreen}{\{\vcoord{v,c}[0]\}}$ in $G_0$,
  and use $\textcolor{countgreen}{\{\vcoord{v,c}[\iota(v)]\}}$ in $G_1$ for coordinates in the first block (i.e., all $c = (i,b)$ for which $i = 1$) and $\textcolor{countgreen}{\{\vcoord{v,c}[0]\}}$ elsewhere.
\end{itemize}
Each vertex $\textcolor{countgreen}{\vcoord{v,c}[b]}$ is colored by $\textcolor{countgreen}{\vcoord{v,c}}$; this forces \Duplicator{} to map $\textcolor{countgreen}{\{\vcoord{v,c}[0],\vcoord{v,c}[1]\}}$ onto itself. Otherwise \Spoiler{} wins immediately because vertex colors are not preserved.

There are also suitable gadgets for each equation schema; let us only consider a simplified variant (which does not provide the desired properties\footnote{The final construction uses $k+2$ ``layers'' of update and mask vertices, together with additional copies of the coordinate vertices that are private to each schema $e$. \Duplicator's strategy crucially relies on the fact that one layer is always free of pebbled vertices.}) for a basic binary schema $e = (v,w,\mathfrak{C},\operatorname{id},\operatorname{id})$.
For each $c \in \mathfrak{C}$, we introduce the \emph{update color class} $\textcolor{countorange}{\{\vupdate{e,c}[s,t]:s,t\in\F\}}$.
Each vertex $\textcolor{countorange}{\vupdate{e,c}[s,t]}$ is connected to $\textcolor{countgreen}{\vcoord{v,c}[s]}$ and $\textcolor{countgreen}{\vcoord{w,c}[t]}$.
Also, we introduce a \emph{mask vertex} $\textcolor{maskpurple}{\vmask{h}[x]}$ for every $\maskterm{x\in\operatorname{rowspan}(B_e)}$. Together, these vertices form one \emph{mask color class}.
We connect $\textcolor{countorange}{\vupdate{e,c}[s,t]}$ to $\textcolor{maskpurple}{\vmask{h}[x]}$ exactly if $s + t = x_c$.

Now suppose that $\tau(\CI) < \infty$, and let $X_{v,a}$ denote a variable at which the first conflict appears (breaking ties arbitrarily).
To win the game, \Spoiler{} uses the first $k$ rounds to place pebbles on the vertices $\textcolor{countgreen}{\vcoord{v,c}[0]}$ for all $c \in \supp(a)$ in $G_0$.
In other words, if $a = (a_1,\dots,a_k)$, then \Spoiler{} places pebbles on $\textcolor{countgreen}{\vcoord{v,(i,a_i)}[0]}$ for all $i \in [k]$.
Let $\textcolor{countgreen}{\vcoord{v,c}[b_c]}$ be the corresponding pebbled vertices in $G_1$.
Using the pebble correspondences, we define the
\[
 \text{observed value of }X_{v,a}
 =\sum_{c\in\supp(a)}b_c \eqqcolon b \in\F.
\]
Since there is a conflict at $X_{v,a}$ (say after $r$ rounds of unit propagation), we have a derivation of the opposite fact $X_{v,a} = 1-b$.
For $r \geq 0$, let $K_r$ denote the set of facts that can be derived in $r$ rounds of unit propagation.
More precisely, there is an equation $h$ in some equation schema $e$ such that $X_{v,a}$ appears in $h$ and all other variables have known values in $K_{r-1}$.
Using the gadget for schema $e$ and the additional $(k+1)$st pebble, \Spoiler{} can, within $O_k(1)$ rounds, force a position of the form described above for a variable $X_{w,a'}$ (also appearing in $h$) such that its observed value contradicts its fact in $K_{r-1}$.

In the simplified construction above, \Spoiler{} uses the $(k+1)$st pebble to gradually move all pebbles to $\textcolor{countorange}{\vupdate{e,c}[0,0]}$ for all $c \in \supp(a)$.
Due to the edges between coordinate and update vertices, \Duplicator{} needs to respond with vertices $\textcolor{countorange}{\vupdate{e,c}[b_c,t_c]}$ for some $t_c \in \F$.
If $\sum_{c\in\supp(a)}b_c \neq \sum_{c\in\supp(a)}t_c$, \Spoiler{} can force a win by pebbling the mask vertex $\textcolor{maskpurple}{\vmask{h}[0]}$ in $G_0$; let $\textcolor{maskpurple}{\vmask{h}[x]}$ be \Duplicator{}'s response, where $\maskterm{x\in\operatorname{rowspan}(B_e)}$.
The edges between update and mask vertices enforce $x_c = b_c + t_c$ for every $c \in \supp(a)$; otherwise \Spoiler{} wins.
But now, $\sum_{c\in\supp(a)}b_c + t_c = a \cdot x$ and $a \cdot x = 0$ since $a \in C$ is a codeword and $C = \ker B$, contradicting the above inequality.
After the pebbles move from update vertices back to coordinate vertices $\textcolor{countgreen}{\vcoord{w,c}[t]}$ at location $w$, the observed value of $X_{w,a}$ is $\sum_{c\in\supp(a)}t_c = \sum_{c\in\supp(a)}b_c$.

Following this strategy, \Spoiler{} can, after $O_k(r)$ rounds, force a position in which the observed value contradicts an initial fact, at which point he wins the game.

\medskip

The significantly more difficult step is to show that \Duplicator{} can survive at least $\Omega_k(\tau(\CI))$ rounds.
Here, we highlight only a few aspects of the construction.
The key difficulty is that \Spoiler{} may deviate from the strategy outlined above to find a conflict.
To address this, we first define a set of \emph{observed variables and equations} for every possible set of $k+1$ pebbled vertices.
Notably, we can show that \Spoiler{} can observe at most one variable per location and one equation at any point.
At this point, let us only highlight the role of the checksum in the definition of an address in \eqref{eq:checksum-condition}.
Imagine that \Spoiler{} pebbles $k+1$ vertices from color classes of the form $\textcolor{countgreen}{\vcoord{v,c_i}}$ for coordinates $c_1,\dots,c_{k+1} \in \mathfrak{C}$.
Crucially, due to the checksum condition $\sum_{i}a_i = 0$ for all addresses $a = (a_1,\dots,a_k)$, there is at most one address $a$ such that $\supp(a) \subseteq \{c_1,\dots,c_{k+1}\}$.
Indeed, the checksum condition ensures that any two distinct addresses $a,a'$ differ in at least two entries, i.e., $|\supp(a) \cup \supp(a')| \geq k+2$.
Hence, even with $k+1$ pebble pairs on coordinate vertices, the value of at most one variable can be observed.
We refer to Section~\ref{subsec:dup-strategy} for all further details of \Duplicator{}'s strategy.

Overall, we obtain the following key technical contribution of this work.

\begin{theorem}\label{thm:compiler-technical}
\laxarchive{RowSpaceCompiler}
Let $k\geq3$ and $\ell\geq1$.
Let $\CI = (W,\mathfrak{C},(\mathfrak{C}_v)_{v\in W},\mathcal E,\iota)$ be an implicit parity system with coordinate set $\mathfrak{C}=[k]\times\F^\ell$, and let $\tau \coloneqq \tau(\CI)$.
Then there is a pair of colored graphs $(G_0,G_1)$ with the following properties:
\begin{enumerate}[label = (\Roman*)]
  \item If $\tau<\infty$, then \Spoiler{} wins the bijective pebble game on $(G_0,G_1)$ with $k+1$ pebbles in $O_k(\tau+1)$ rounds.
  \item \Duplicator{} survives the bijective pebble game on $(G_0,G_1)$ with $k+1$ pebbles for $\tau-1$ rounds, or indefinitely if $\tau=\infty$.
\end{enumerate}
Moreover, the number of vertices in both graphs is at most 
\begin{equation}
  \label{eq:size-technical}
  N=O\!\left(\sum_{v\in W}|\mathfrak C_v|
       +(k+1)\sum_{e\in\mathcal E}
          \bigl(|\mathfrak C_e|+2^{\rank B_e}\bigr)\right).
\end{equation}
\end{theorem}

By slightly overestimating, we can simplify \eqref{eq:size-technical} to $N =O_k((|W| + |\CE|) \cdot 2^\ell).$
The implicit parity system $\CI_{\mathrm{ctr}}^{k,\ell}$ described above for a counter uses $\Theta_k(\log n)$ locations and equation schemas, where $n = 2^{\ell}$.
Hence, the simplified estimate gives $N = O_k(n \log n)$.
A closer analysis in fact shows that $N = O_k(n)$. The analysis uses the fact that $|\mathfrak C_v|$ and $|\mathfrak C_e|$ are often much smaller than $|\mathfrak{C}|$, which the simplified size bound does not take into account.
Recalling that $\tau(\CI_{\mathrm{ctr}}^{k,\ell}) = \Omega_k(n^{k-1})$, we obtain Theorem~\ref{thm:main-round-number}.

At this point, let us also remark that \Spoiler{}'s strategy in Theorem~\ref{thm:compiler-technical} does not require any ``counting''.
More precisely, \Spoiler{} still wins in the pebble game characterizing the $(k+1)$-variable fragment $L_{k+1}$ of first-order logic (without counting quantifiers).
It follows that Theorems~\ref{thm:main-runtime}--\ref{thm:main-round-number} remain valid for equivalence under the logic $L_{k+1}$.

\subsection{Complexity results}
\label{subsec:technical-complexity}

Having outlined the proof of Theorem~\ref{thm:main-round-number}, we briefly address the other main theorems.
To obtain Theorems~\ref{thm:main-runtime} and~\ref{thm:main-xp-exptime}, we first describe a variant of the construction from Theorem~\ref{thm:compiler-technical}.
Indeed, a closer look at the size bound in \eqref{eq:size-technical} shows that $N$ depends exponentially on $k$ (since the rank of $B_e$ may grow linearly with $k$).
To prove \EXPTIME-hardness, we require a dimension $k$ that grows polynomially with $n$, and hence Theorem~\ref{thm:compiler-technical} is not sufficient for our purposes.
However, with a slight modification to the construction (see Section~\ref{sec:matrix-construction}), the dependence on $k$ can be reduced to a polynomial; we refer to this construction as the \emph{matrix construction}.

Now, to obtain Theorems~\ref{thm:main-runtime} and~\ref{thm:main-xp-exptime}, we first show how to translate, in time $\widetilde{O}(n)$, a deterministic multitape Turing machine $\CM$ running in time $O(n^s)$ together with an input word $x \in \{0,1\}^n$ into an implicit parity system that simulates $\CM$ on input $x$ and has a coordinate domain $\mathfrak{C} = [s+1] \times \F^\ell$ such that $|\F^\ell| = O_{s,\CM}(n)$ (see Theorem~\ref{thm:dtm-unified-reduction}).
Here, we rely on a classical construction (see, e.g., \cite[Appendix~B]{Shalunov}) that translates a Turing machine running in time $T$ into a circuit with $O(T \log T)$ gates.\footnote{The standard construction taught in undergraduate courses translates a deterministic Turing machine into a circuit with $O(T^2)$ gates. In that construction, there are $O(1)$ gates for each pair $(i,t)$ consisting of a cell position $i \in \{0,\dots,T\}$ and a time step $t \in \{0,\dots,T\}$.}
Using the time hierarchy theorem and the pipeline outlined in Figure~\ref{fig:technical-pipeline}, we obtain Theorem~\ref{thm:main-runtime}.
Theorem~\ref{thm:main-xp-exptime} can be obtained in a similar fashion.

\subsection{Homomorphism witnesses}
\label{subsec:technical-witnesses}

Finally, to prove Theorem~\ref{thm:main-witness-size}, we make use of the ability to simulate nondeterministic computations.
For a parity system, a \emph{derivation tree} of $(X,b)$ is a tree in which all leaves are labeled with facts from $K_0$ and each internal node is labeled by an equation, so that $(X,b)$ is derived at the root of the tree.
For the constructed graphs $(G_0,G_1)$ from Theorem~\ref{thm:compiler-technical}, it can additionally be shown that the size of a derivation tree for a conflict of the implicit parity system corresponds to the minimum size of a graph $F$ of treewidth at most $k$ such that $\hom(F,G_0) \neq \hom(F,G_1)$.
To obtain Theorem~\ref{thm:main-witness-size}, we can again use a basic counter, this time with nondeterminism to branch into two subtrees at each step of the computation.

\subsection{Outline}

The remainder of this work is structured as follows.
We give basic preliminaries in Section~\ref{sec:preliminaries}.

The main technical contributions are presented in Sections~\ref{sec:parity-systems}--\ref{sec:graph-compiler}.
First, Section~\ref{sec:parity-systems} gives formal definitions of implicit parity systems and various related concepts.
After that, Section~\ref{sec:graph-compiler} presents the row-space construction and gives the proof of Theorem~\ref{thm:compiler-technical}.
We obtain Theorem~\ref{thm:main-round-number} as a direct consequence in Section~\ref{sec:round-lower-bounds}.

Sections~\ref{sec:matrix-construction}--\ref{sec:hom-patterns} present the other applications of our main pipeline.
First, Section~\ref{sec:matrix-construction} presents the alternative matrix construction, which is required for our complexity results.
After that, Sections~\ref{sec:direct-dtm}--\ref{sec:register-complexity} translate Turing machines into implicit parity systems and establish all complexity results.
Finally, Theorem~\ref{thm:main-witness-size} is proved in Section~\ref{sec:hom-patterns}.

\section{Preliminaries}\label{sec:preliminaries}

For $n\in\mathbb{N}$, we write $[n]\coloneqq\{1,\ldots,n\}$.

\paragraph{Colored graphs.}
A \emph{colored graph} is a triple $G=(V(G),E(G),\chi_G)$ consisting of
a finite vertex set $V(G)$, an edge set $E(G)\subseteq\binom{V(G)}{2}$,
and a vertex coloring $\chi_G\colon V(G)\to\mathcal{K}$ into some set
$\mathcal{K}$ of colors. In particular, all graphs are simple and
undirected, and each vertex has exactly one color. We write $pq$ for an
edge $\{p,q\}\in E(G)$. For a color $A\in\mathcal{K}$, the
\emph{color class} of $A$ in $G$ is $\chi_G^{-1}(A)$. Whenever we compare
two colored graphs, we use the same set of colors for both.

Let $G,H$ be colored graphs, let $m\geq0$, and let
$\bar p=(p_1,\ldots,p_m)\in V(G)^m$ and $\bar q=(q_1,\ldots,q_m)\in V(H)^m$.
The map $p_i\mapsto q_i$ is a \emph{partial isomorphism} if, for all
$i,j\in[m]$,
\[
 p_i=p_j\iff q_i=q_j,\qquad
 p_ip_j\in E(G)\iff q_iq_j\in E(H),\qquad
 \chi_G(p_i)=\chi_H(q_i).
\]
The \emph{atomic type} $\operatorname{atp}_G(\bar p)$ is the isomorphism
type of $\bar p$, i.e., $\operatorname{atp}_G(\bar p)=\operatorname{atp}_H(\bar q)$
if and only if $p_i\mapsto q_i$ is a partial isomorphism.

\paragraph{The Weisfeiler--Leman algorithm.}
Fix $k\geq2$ and a colored graph $G$. For $\bar p=(p_1,\ldots,p_k)\in V(G)^k$
and $q\in V(G)$, let $\bar p[q/i]\coloneqq(p_1,\ldots,p_{i-1},q,p_{i+1},\ldots,p_k)$
be the tuple obtained by replacing the $i$-th entry by $q$.
The \emph{$k$-dimensional Weisfeiler--Leman algorithm} ($k$-WL) computes
colorings $\chi^{(r)}_k[G]$ of $V(G)^k$ for $r\geq0$, starting from
$\chi^{(0)}_k[G](\bar p)\coloneqq\operatorname{atp}_G(\bar p)$ and setting
\[
 \chi^{(r+1)}_k[G](\bar p)\coloneqq
 \Bigl(\chi^{(r)}_k[G](\bar p),\;
 \left\{\!\!\left\{\bigl(\chi^{(r)}_k[G](\bar p[q/1]),\ldots,
 \chi^{(r)}_k[G](\bar p[q/k])\bigr) : q\in V(G)\right\}\!\!\right\}\Bigr),
\]
where $\{\!\{\cdot\}\!\}$ denotes a multiset. Since colors are defined
syntactically, colors of tuples in different graphs can be compared.

Each coloring refines the previous one, so there is a minimal $r_\infty \geq 0$
such that $\chi^{(r_\infty)}_k[G]$ and $\chi^{(r_\infty+1)}_k[G]$ induce
the same partition of $V(G)^k$. We say that $k$-WL \emph{stabilizes after
$r_\infty$ rounds} on $G$.
Let $H$ be a second colored graph and $r\geq0$. Then $k$-WL
\emph{distinguishes $G$ and $H$ after $r$ rounds} if there is a color $c$ such that
\[
 \bigl|\{\bar p\in V(G)^k : \chi^{(r)}_k[G](\bar p)=c\}\bigr|
 \neq
 \bigl|\{\bar q\in V(H)^k : \chi^{(r)}_k[H](\bar q)=c\}\bigr|.
\]
If this holds after $r$ rounds, it also holds after $r+1$ rounds.
We say that $k$-WL \emph{distinguishes} $G$ and $H$ if it does so after
some number of rounds, and that $G$ and $H$ are \emph{first distinguished
after $r$ rounds} if $r$ is the least such number.
\label{fact:wl-compare}
If $k$-WL distinguishes $G$ and $H$ and stabilizes after $r_\infty$
rounds on $G$, then it distinguishes $G$ and $H$ after at most
$r_\infty+1$ rounds.

\paragraph{The bijective pebble game.}
Let $G,H$ be colored graphs and $m\geq1$. The \emph{bijective $m$-pebble
game} $\mathrm{BP}_m(G,H)$ is played by two players, \Spoiler{} and
\Duplicator{}, with $m$ pairs of pebbles. A \emph{game state} is a partial
map $S$ that assigns a pair $S(i)=(p_i,q_i)\in V(G)\times V(H)$ to each
pebble index $i\in[m]$ in its domain. We say that the $i$-th pebble pair is
placed on $p_i$ and $q_i$. The game starts in the empty game state. If
$|V(G)|\neq|V(H)|$, \Spoiler{} wins immediately. Otherwise, each
\emph{round} (or \emph{move}) consists of the following steps:
\begin{enumerate}[nosep]
\item \Spoiler{} chooses $i\in[m]$ and lifts the $i$-th pebble pair,
removing $i$ from the domain of $S$ if the pair is currently placed.
\item \Duplicator{} chooses a bijection $f\colon V(G)\to V(H)$.
\item \Spoiler{} chooses $p\in V(G)$ and places the $i$-th pebble pair
on $p$ and $f(p)$, i.e., sets $S(i)\coloneqq(p,f(p))$.
\end{enumerate}
\Spoiler{} wins after a round if the map $p_i\mapsto q_i$, for the
placed pairs $S(i)=(p_i,q_i)$, is not a partial isomorphism.
For $r\geq0$, \Spoiler{} \emph{wins within $r$ rounds} if he has a
strategy that wins after one of the first $r$ rounds against every
strategy of \Duplicator{}; otherwise, \Duplicator{} \emph{survives $r$
rounds}. \Duplicator{} \emph{wins} $\mathrm{BP}_m(G,H)$ if she survives
$r$ rounds for every $r\geq0$.
We prove all bounds in this paper in terms of rounds of the
bijective pebble game and transfer them to $k$-WL via
Theorem~\ref{thm:game-wl}.

\begin{theorem}[\cite{CFI,IL1990,hella_logical_1996}; see also \cite{Grohe2017,KieferThesis2020}]\label{thm:game-wl}
\laxarchive{GameCharacterization}
Let $k\geq2$, let $G,H$ be colored graphs, and let $r\geq0$.
\begin{enumerate}[label=(\arabic*)]
\item If \Spoiler{} wins $\mathrm{BP}_{k+1}(G,H)$ within $r$ rounds,
then $k$-WL distinguishes $G$ and $H$ after at most $r$ rounds.
\item If $k$-WL distinguishes $G$ and $H$ after $r$ rounds, then \Spoiler{}
wins $\mathrm{BP}_{k+1}(G,H)$ within $r+k$ rounds.
\end{enumerate}
In particular, \Duplicator{} wins $\mathrm{BP}_{k+1}(G,H)$ if and only if
$k$-WL does not distinguish $G$ and~$H$.
\end{theorem}

For graphs whose corresponding color classes have equal sizes, we use
the following \emph{color-first} variant of $\mathrm{BP}_m(G,H)$.
Game states and the winning condition are as before, and each round
consists of the following steps:
\begin{enumerate}[nosep]
\item \Spoiler{} chooses $i\in[m]$, lifts the $i$-th pebble pair, and
announces a color $A$.
\item \Duplicator{} chooses a bijection
$f_A\colon\chi_G^{-1}(A)\to\chi_H^{-1}(A)$.
\item \Spoiler{} either chooses $p\in\chi_G^{-1}(A)$ and sets
$S(i)\coloneqq(p,f_A(p))$ or chooses $q\in\chi_H^{-1}(A)$ and sets
$S(i)\coloneqq(f_A^{-1}(q),q)$.
\end{enumerate}

\begin{lemma}\label{lem:color-game}
Let $G,H$ be colored graphs such that $|\chi_G^{-1}(A)|=|\chi_H^{-1}(A)|$
for every color $A$, and let $m\geq1$ and $r\geq0$. From every game state,
\Duplicator{} survives $r$ rounds of $\mathrm{BP}_m(G,H)$ if and only if
she survives $r$ rounds of its color-first variant.
\end{lemma}
\begin{proof}
We use induction on $r$; the case $r=0$ is trivial since both games
have the same winning condition. Let $r\geq1$, fix a game state, and
suppose \Spoiler{} lifts the $i$-th pair.
If \Duplicator{} survives $r$ rounds of $\mathrm{BP}_m(G,H)$, she has a
color-preserving bijection $f$ such that every placement $(p,f(p))$
leads to a state from which she survives $r-1$ rounds. For an announced
color $A$, she answers with the restriction $f_A$ of $f$ to
$\chi_G^{-1}(A)$. Every placement in the color-first variant, including
$(f_A^{-1}(q),q)$, is of the form $(p,f(p))$.
Conversely, suppose that, for every color $A$, \Duplicator{} has a
bijection $f_A$ such that every placement leads to a state from which
she survives $r-1$ rounds of the color-first variant. Since corresponding
color classes have equal sizes, the union $f$ of all $f_A$ is a bijection
$V(G)\to V(H)$, and every placement $(p,f(p))$ is a placement for the
color $A=\chi_G(p)$. In both directions, the induction hypothesis
completes the round.
\end{proof}

\section{Parity Systems}
\label{sec:parity-systems}

In this section, we define a notion of implicit parity systems which build the key notion to prove our results.
We start by covering the basics of (explicit) parity systems.
To keep this section self-contained, we repeat some definitions already covered in Section~\ref{sec:technical-overview}.

\subsection{Basics}\label{sec:parity-basics}

A \emph{parity system} is a triple $\CP = (V,\CH,K_0)$ consisting of a finite variable set $V=\{X_1,\ldots,X_n\}$, with each variable taking values in $\F$,
a set of homogeneous linear equations $\CH$ and initial facts $K_0\subseteq V\times\F$.
Every equation in $\CH$ involves two or three distinct variables.
Formally, we view $\CH \subseteq \binom{V}{2} \cup \binom{V}{3}$ as a family of 2- or 3-element subsets of $V$.
For $V' \subseteq V$, a (partial) assignment $\alpha\colon V' \to \F$ \emph{satisfies} an equation $h \in \CH$ if $h \subseteq V'$ and $\sum_{X \in h} \alpha(X) = 0$.

Given a parity system, we may infer new facts from the set of initial equations.
We give equations labels so that each inference can refer to the equation it uses.
We only allow unit propagation, which only infers facts of the form $X=b$; it never infers new equations, and $\CH$ stays fixed.
For a labeled equation
$h\colon X+Y_1+\cdots+Y_m=0$, where $m\in\{1,2\}$, the rule is
\[
  \frac{Y_1=b_1\quad\cdots\quad Y_m=b_m}
      {X=b_1+\cdots+b_m}\;\text{\scriptsize\color{blue!60!black}by $h$}.
\]
The label beside each inference line identifies the equation used.

\label{par:prop-rounds}
Let $K_r \subseteq V \times \F$ be the set of facts known after round $r$, starting with the
initial facts $K_0$. To obtain $K_{r+1}$, keep all facts in $K_r$ and
add every fact that follows by one application of the rule above,
using only premises in $K_r$. More formally, we inductively define
\begin{equation}\label{eq:kr}
  K_{r+1} \coloneqq K_r \cup \Big\{\big(X,b_1 + \dots + b_m\big) ~\Big|~ \{X,Y_1,\dots,Y_m\} \in \CH, (Y_1,b_1),\dots,(Y_m,b_m) \in K_r\Big\}.
\end{equation}
For $r \geq 0$ and $V' \subseteq V$, an assignment $\alpha\colon V' \to \F$ \emph{agrees with $K_r$} if $\alpha(X) = b$ for all $(X,b) \in K_r$ such that $X \in V'$.

A conflict occurs when both $X=0$ and $X=1$ have been inferred for some variable $X$.
For $r \geq 0$, we say that $K_r$ is \emph{conflict-free} if it does not contain a conflict.
We define $\tau(\CP)$ to be the first round with a conflict, or $\infty$ if no conflict occurs.
Hence, $K_r$ is conflict-free for every $r < \tau(\CP)$.

\begin{definition}[Derivation and contradiction trees]\label{def:contradiction-trees}
\laxarchive{ContradictionTrees}
Fix a parity system $\CP=(V,\CH,K_0)$. A \emph{derivation tree} of a
fact $(X,b)\in V\times\F$ is a finite rooted tree whose nodes are
labeled by facts and whose root is labeled $(X,b)$. It is either
a single node with $(X,b)\in K_0$, or its root uses an equation
$h\in\CH$ with $X\in h$ and has one child for every
$Y\in h\setminus\{X\}$, rooting a derivation tree of some fact
$(Y,b_Y)$, such that $b=\sum_{Y\in h\setminus\{X\}}b_Y$.
Its \emph{height} is zero for a single node and one plus the maximum
height of the children otherwise.
A \emph{contradiction tree} has a new root with two children rooting
derivation trees of $(X,0)$ and $(X,1)$ for some $X\in V$.
Its height is the maximum of the heights of these two derivation trees.
The \emph{size} $|D|$ of either kind of tree is its number of nodes,
including the new root in the contradiction case.
\end{definition}

Distinct children root \emph{disjoint} subtrees: a fact used as a
premise twice gets two independent copies of its derivation.

\begin{lemma}\label{lem:contradiction-trees}
For a parity system $\CP$, a fact lies in $K_r$ if and only if it
has a derivation tree of height at most $r$. Consequently,
$\tau(\CP)$ is the minimum height of a contradiction tree,
or $\infty$ if there is none.
\end{lemma}
\begin{proof}
At $r=0$, both conditions mean that the fact is initial.
For the induction step, a fact in $K_{r+1}\setminus K_r$ is inferred
from premises in $K_r$, whose height-$\le r$ trees become the children
of a root using that equation; retained facts keep their trees.
Conversely, a nonleaf derivation tree of height at most $r+1$
has children of height at most $r$, so the induction hypothesis
puts its premises in $K_r$ and its conclusion in $K_{r+1}$.
Apply this to $(X,0)$ and $(X,1)$ for the conflict-time assertion.
\end{proof}

For a parity system $\CP$, write
\begin{equation}\label{eq:contradiction-size}
 S(\CP)\coloneqq
 \min\bigl\{|D|:D\text{ is a contradiction tree of }\CP\bigr\},
\end{equation}
where the minimum of the empty set is $\infty$.
Thus $S(\CP)<\infty$ if and only if $\tau(\CP)<\infty$.
The quantities $S(\CP)$ and $\tau(\CP)$ measure size and height,
respectively, of contradiction trees.

\begin{example}
Take the labeled equations
\[
 h_1\colon X+Y+Z=0,\qquad h_2\colon Z+W=0,
\]
with initial facts $X=1$ and $Y=0$. They give the derivation
\[
 \frac{\displaystyle
   \frac{\strut X=1\qquad Y=0}{\strut Z=1}\;\text{\scriptsize\color{blue!60!black}by $h_1$}
 }{\strut W=1}\;\text{\scriptsize\color{blue!60!black}by $h_2$}.
\]
We infer $Z=1$ in round one and $W=1$ in round two. The latter fact
is not available in round one, since each round uses only facts
already present in the preceding round.
\end{example}

Note that unit propagation is \emph{not} a complete proof system for refuting inconsistent linear equation systems, as it may fail to find a
contradiction.
For example, consider
\begin{equation}\label{eq:stall}
 X+A=0,\qquad X+B=0,\qquad A+B+Z=0,\qquad Z+Y=0,
\end{equation}
with the initial fact $Y=1$.
Unit propagation only infers $Z=1$ and then stops, as every remaining equation has at least two unknowns.
We shall intentionally use such propagation dead ends to prevent unwanted inferences when encoding computations.
For comparison, Gaussian elimination could add all equations to derive the contradiction $Y=0$ to the initial fact $Y=1$. 

\begin{lemma}[One-way propagation]\label{lem:parity-oneway}
In~\eqref{eq:stall}, let $A,B,Z$ be fresh, uninitialized
variables occurring in no other equations; the variables 
$X,Y$ may be
used elsewhere and may coincide. Then:
\begin{enumerate}[label=(\roman*)]
\item If $X=0$ is known by round $r$, then $Y=0$ is known by round $r+3$.
\item Until $X$ has a known value, neither $A$ nor $B$ has one.
In particular, the equations $X+A=0$ and $X+B=0$ cannot supply
the first fact at $X$, even if $Y$ is already known.
\item A derivation tree $D$ of $X=0$ gives one of $Y=0$ with
height $\operatorname{height}(D)+3$ and size $2|D|+4$.
\end{enumerate}
\end{lemma}
\begin{proof}
An input zero first gives $A=B=0$, then $Z=0$, then $Y=0$.
Before any of $X,A,B$ is known, every incident equation has at
least two unknowns among them, so it cannot supply their first
fact. A fact at $Y$ can reach $Z$ but does not change this argument.
For the tree assertion, copy $D$ twice, extend the copies to
$A=0$ and $B=0$, join them at $Z=0$, and extend to $Y=0$.
This adds four nodes and three levels. This constructs a tree;
a lower bound on all contradiction trees needs a separate argument.
\end{proof}

\paragraph{Round numbers.}
If unit propagation finds a contradiction in a parity system $\CP$ with $n$ variables,
then it does so after at most $2n$ rounds, i.e., if $\tau(\CP) < \infty$, then $\tau(\CP) \leq 2n$.
Indeed, there are only $2n$ possible facts, and every round either adds a new fact or the process stabilizes.
To force $\Omega(n)$ rounds, we can arrange binary equations along a long path to force equality on neighboring variables, while initial facts enforce opposite values at the endpoints (see also Example~\ref{ex:path-parity-system-technical}):
\begin{equation}
  \label{eq:path-parity-system}
  X_1 = 1, \qquad X_1+X_2=0,\quad X_2+X_3=0,\quad\ldots,\quad X_{n-1}+X_n=0,
  \qquad X_n = 0.
\end{equation}
The values propagate inward one edge per round, and a contradiction
appears only when they meet. This occurs after $\lfloor n/2\rfloor$ rounds.

The above shows that unit propagation cannot take more than $O(n)$ rounds. To obtain lower bounds, we use an \emph{exponentially} long path that is represented compactly. Rather than listing the entire
path, we specify its variables and transitions using a small collection of
\emph{equation schemas}, each describing a whole family of equations.
We will translate equation schemas to small graphs for which slow unit propagation translates into many rounds of WL refinement.

\paragraph{Binary versus ternary equations.}
For the long counter computation, binary equations and schemas suffice.
Metaphorically speaking, two facts just need to travel across a long path to meet; the journey is straightforward but takes time. 
We use \emph{ternary} equations to make
an inference depend on two previously derived facts. This lets us represent
a computation that proceeds only after \emph{both} prerequisite computations
have succeeded.
The example in \eqref{eq:stall} illustrates how a missing premise may block
progress.

\subsection{Addresses}
The variables of our implicit linear system will be indexed by \emph{addresses}, which are particular codewords from a very simple linear code.
This indexing lets us specify large sets of variables by restricting the available coordinates.

Fix $k\geq3$ and $\ell \geq 1$.
We use \emph{coordinates} $\mathfrak{C} \coloneqq [k]\times\F^\ell$ consisting of $k$ \emph{blocks}, each a copy of~$\F^\ell$.
We call the elements of $\F^\ell$ \emph{block coordinates}.
We now consider vectors $x \in \F^{\mathfrak{C}}$.
We write $\supp(x) \coloneqq \{(i,b) \in \mathfrak{C} \mid x_{i,b} = 1\}$ for the coordinates \emph{supported} by $x$.

Let $C$ consist of the binary vectors $x \in \F^{\mathfrak{C}}$ satisfying the following conditions.
\begin{enumerate}[label = (C.\arabic*)]
  \item\label{item:code-a} For $i \in [k]$, write $x_i$ for the restriction of $x$ to the block $\{i\}\times \F^\ell$.
    We require that all restrictions $x_i$ have the same parity (when summing over all entries of $x_i$) and then call $x$ \emph{block-odd} or \emph{block-even}.
  \item\label{item:code-b} The sum of the block coordinates $b \in \F^\ell$ over all coordinates $(i,b)$ with $x_{i,b}=1$ is the zero vector in $\F^\ell$, i.e.,
    \[\sum_{(i,b) \in \mathfrak{C}} x_{i,b}  b = 0.\]
\end{enumerate}
The above two conditions are linear equations, so they form a linear code $C \subseteq \F^{\mathfrak{C}}$.
For a matrix $B$, we write $\operatorname{nnz}(B)$ for the number of nonzero entries of $B$.

\begin{fact}\label{fact:check-matrix}
  There is a matrix $B \in \F^{(k-1+\ell) \times \mathfrak{C}}$ such that $C = \ker B \coloneqq \{x \in \F^{\mathfrak{C}} \mid Bx = 0\}$.
  Each column in $B$ contains at least one $1$, and $\operatorname{nnz}(B) \leq (k-1) \cdot 2^{\ell+1} + k \cdot \ell \cdot 2^\ell$.
\end{fact}
\begin{proof}
The definition of $C$ gives $k-1$ block-parity checks for \ref{item:code-a} and $\ell$
checksum checks for \ref{item:code-b}. Every coordinate occurs in a block-parity check,
so the check matrix has no zero columns.
Moreover, every block-parity check requires $2^{\ell+1}$ entries $1$.
Also, each of the $\ell$ checksum checks trivially requires at most $|\mathfrak{C}| = k 2^\ell$ many entries $1$.
\end{proof}

We emphasize that the matrix $B$ plays a key role in our constructions and arguments; we give an example below.

\begin{example}
\newcommand{\checkmatrixcolumn}[2]{%
  \makebox[\widthof{$0$}]{%
    \rotatebox{90}{\scriptsize\color{black!60}$(#1,\mathtt{#2})$}}}
For $k=3$ and $\ell=2$, we obtain 
\[
 B=\overset{
   \begin{array}{@{}*{12}{c}@{}}
     \checkmatrixcolumn{1}{00} & \checkmatrixcolumn{1}{01}
   & \checkmatrixcolumn{1}{10} & \checkmatrixcolumn{1}{11}
   & \checkmatrixcolumn{2}{00} & \checkmatrixcolumn{2}{01}
   & \checkmatrixcolumn{2}{10} & \checkmatrixcolumn{2}{11}
   & \checkmatrixcolumn{3}{00} & \checkmatrixcolumn{3}{01}
   & \checkmatrixcolumn{3}{10} & \checkmatrixcolumn{3}{11}
   \end{array}
 }{
   \left(\begin{array}{@{}*{12}{c}@{}}
     1 & 1 & 1 & 1  & 0 & 0 & 0 & 0  & 1 & 1 & 1 & 1 \\
     0 & 0 & 0 & 0  & 1 & 1 & 1 & 1  & 1 & 1 & 1 & 1 \\
     0 & 0 & 1 & 1  & 0 & 0 & 1 & 1  & 0 & 0 & 1 & 1 \\
     0 & 1 & 0 & 1  & 0 & 1 & 0 & 1  & 0 & 1 & 0 & 1
   \end{array}\right)
 }.
\]
The first two rows compare the parities of blocks~$1$ and~$2$, respectively, with the parity of block~$3$; this ensure \ref{item:code-a}.
The last two rows check the first and second checksum bits, respectively; this ensures \ref{item:code-b}.
\end{example}

An \emph{address} is a codeword in $C$ with exactly one $1$ per block;
write $\Sigma \subseteq C \subseteq \F^{\mathfrak{C}}$ for the set of addresses.
Note that every block-odd word in $C$ of weight at most $k+1$ is an address.
We use two equivalent representations of an address and switch between them as convenient:
\begin{enumerate}
  \item the codeword $a\in\Sigma$ itself;
  \item the array $a=(a_1,\ldots,a_k)\in \left(\F^{\ell}\right)^k$ recording the block coordinate $a_i$ of the unique $1$ in block~$i$.
\end{enumerate}
For an address $a \in \Sigma$, we write $a_i\in\F^\ell$ for the block coordinate of the unique $1$ in block $i$ and $a_{i,b} \in \F$ for the indicator entry at coordinate $(i,b)$; thus $a_{i,b}=1$ if and only if $b=a_i$.
In the second representation, the code condition becomes $a_1+\cdots+a_k=0$.
Observe that $\supp(a) = \{(i,a_i) \mid i \in [k]\}$ is the set of coordinates supported by $a$.
Thus, $k \cdot 2^\ell$ coordinates support $2^{\ell \cdot (k-1)}$ addresses, allowing many variables to share a small representation.
We index variables by addresses rather than arbitrary codewords because every address selects exactly $k$ coordinates.
This will let the WL argument read one variable with $k$ pebbles while keeping different variables locally separated.

To conclude the discussion of addresses, we observe that they cannot be adjacent on the Hamming cube; even stronger, their distance is at least $4$.
Moreover, specifying $\leq k+1$ ones identifies a unique address.

\begin{lemma}\label{lem:checksum}
Every two distinct addresses $a,a' \in \Sigma$ have Hamming distance at least four.
For every $\mathfrak{I}\subseteq \mathfrak{C}$ with $|\mathfrak{I}|\leq k+1$, at most one address $a \in \Sigma$ satisfies that $\supp(a) \subseteq \mathfrak{I}$.
\end{lemma}
\begin{proof}
Every $k-1$ block coordinates of an address determine the remaining one, so distinct addresses $a,a' \in \Sigma$ differ in at least two blocks; each changed block contributes two to the Hamming distance.
Also, this implies that $|\supp(a) \cup \supp(a')| \geq k+2$ for all distinct $a,a' \in \Sigma$, which implies the second claim.
\end{proof}

\subsection{Equation schemas}
Using the addresses defined above, we can now specify the variables of our implicit linear system.
Let $W$ be a finite set of \emph{locations}.
Each variable $X_{v,a}$ is indexed by a location $v \in W$ and an address $a \in \Sigma$.
In our later machine simulation, a location can represent a control state,
while the address encodes the register contents.
For each location $v \in W$, we choose a \emph{coordinate domain} $\mathfrak{C}_v\subseteq \mathfrak{C}$ and create variables $X_{v,a}$ for all $a \in \Sigma$ such that $\supp(a) \subseteq \mathfrak{C}_v$.

Next, we describe families of equations among these variables by templates,
called \emph{equation schemas}.
For example, one schema can simultaneously specify $X_{v,a}+X_{w,a}=0$ for every address~$a$ available at both locations $v,w \in W$.
More generally, it can restrict the coordinates available to $a$ and obtain $a'$ from $a$ by a permutation of coordinates.
We say a permutation $\pi\colon \mathfrak{C} \to \mathfrak{C}$ is \emph{block-induced} if there is a permutation $f\colon [k] \to [k]$ and $\delta_1,\dots,\delta_k \in \F^\ell$ with $\sum_{i=1}^k\delta_i=0$ such that
\[\pi(i,b) = (f(i),b + \delta_i)\]
for all $(i,b) \in \mathfrak{C}$.
For a codeword $x \in C$, we obtain $\pi x$ by permuting coordinates according to $\pi$, i.e., $(\pi x)_{i,b} = x_{\pi^{-1}(i,b)}$.
Observe that $\pi x \in C$ and, if $a \in \Sigma$ is an address, then $\pi a$ is again an address.
Of course, we also allow ternary equations.

\equationschemadefinition*

For each schema $e$, let $B_e$ be the restriction of the check matrix in
Fact~\ref{fact:check-matrix} to the columns in~$\mathfrak{C}_e$, with zero rows deleted.
It has no zero columns and satisfies
\begin{equation}
  \label{eq:schema-code}
  \ker B_e=C\cap\F^{\mathfrak{C}_e},
\end{equation}
where vectors on $\mathfrak{C}_e$ are extended by zero to $\mathfrak{C}$.
Only the row space will matter, so equivalent check matrices may be used.

We now combine such schemas and initial facts into one implicit system.

\implicitparitysystemdefinition*

Slightly abusing notation, we commonly view an implicit parity system $\CI$ also as a parity system.
In particular, we write $\tau(\CI)$ for its first conflict round and
$S(\CI)$ for its minimum contradiction-tree size, with the conventions
of Subsection~\ref{sec:parity-basics}.
The following hypergraph records which locations each schema connects; see Figure~\ref{fig:counter-schemas} for an example.
If all schemas involve only two variables, the hypergraph is a graph.

\begin{definition}[Schema hypergraph]\label{def:schema-hypergraph}
The \emph{schema hypergraph} of $\CI$ has vertex set $W$ and one hyperedge
for each schema $e\in\mathcal E$, consisting of its two or three argument locations.
\end{definition}

\begin{remark}\label{rem:systemsize}
To prove our complexity results, we need to represent implicit parity systems on Turing machines.
Towards this end, we write $\|\CI\|$ for the \emph{bit length} of an implicit parity system under the following explicit encoding.
\begin{itemize}
  \item The numbers $k,\ell$ ar encoded in binary, taking $O(\log(k+\ell))$ bits.
  \item Locations in $W$ are numbered from $1$ to $|W|$.
  \item Each coordinate domain $\mathfrak{C}_v$ or $\mathfrak{C}_e$ is given by its characteristic vector of length $k2^\ell$, overall using $O((|W| + |\CE|)k2^\ell)$ bits.
  \item Each block-induced permutation is encoded by its block permutation and its $k$ translation vectors, using $O(k(\log k+\ell))$ bits.
  \item $\iota$ can be encoded using $O(|W|)$ bits (using two bits per location).
\end{itemize}
Consequently,
\begin{equation}
  \label{eq:implicit-parity-system-bit-size}
  \begin{aligned}
    \|\CI\|&=O\!\left(
        (|W|+|\CE|)k2^\ell
        +|\CE|\bigl(k(\ell+\log k)+\log(|W|+1)\bigr)
        +\log(k+\ell)\right)\\
      &=O\!\left((|W|+|\CE|)2^\ell k\log k + |\CE| \log |W|\right).
  \end{aligned}
\end{equation}
\end{remark}

\subsection{Implicit assignments from seeds}
\label{sec:implicit-assignments}

We can also represent assignments compactly.
Let $v \in W$ be a location.
A \emph{seed} $\seedterm{z_v} \in \F^{\mathfrak{C}_v}$ assigns bits to the coordinates at location $v$, and each variable receives the parity selected by its address:
\begin{equation}\label{eq:coordinate-assignment}
 X_{v,a}\ \gets a\cdot \seedterm{z_v}.
\end{equation}
Note that we extend $\seedterm{z_v}$ by zero-entries on coordinates in $\mathfrak{C} \setminus \mathfrak{C}_v$ (in fact, it does not matter how those coordinates are set since they are zero in $a$ whenever the variable $X_{v,a}$ exists).

This is akin to the standard construction of pairwise-independent random bits by taking parities of subsets of seed bits
\cite{Vadhan2012,MitzenmacherUpfal2017}, restricted to our specific addresses.
Only a restricted family among the possible variable assignments arises this way.

\begin{example}\label{ex:init-lift}
To initialize all variables at $v$ to a common bit $b\in\F$, put $b$
on all coordinates of the first block in $\mathfrak{C}_v$ and zero on the other
blocks. Each address selects exactly one coordinate per block, so
$a\cdot \seedterm{z_v}=b$ for every variable at $v$.
\end{example}

\paragraph{Masks.}
The same assignment to the variables may have several seed representations. We crucially use this to let \Duplicator{} change a seed without changing the represented assignment. 
More formally, consider an equation schema $e$ with coordinate domain $\mathfrak{C}_e$ and restricted check matrix $B_e$.
Express each argument seed $\seedterm{y}$ in the schema's coordinate order: if its
permutation is~$\sigma$, use $\seedterm{z(c)}=\seedterm{y(\sigma(c))}$ for $c\in\mathfrak{C}_e$,
so $a\cdot \seedterm{z}=(\sigma a)\cdot \seedterm{y}$.

A \emph{mask} is a vector $\maskterm{x}\in\maskterm{\operatorname{rowspan}(B_e)}$, that is, a sum of rows of $B_e$.
For every seed $\seedterm{z}\in\F^{\mathfrak{C}_e}$ and every address $a\in\Sigma$ supported in $\mathfrak{C}_e$, we have
\[
 a\cdot(\seedterm{z}+\maskterm{x})=a\cdot \seedterm{z},
\]
since $B_ea=0$ implies $a\cdot \maskterm{x}=0$.
Adding $\maskterm{x}$ to this (reindexed) seed therefore preserves the represented values; in the original coordinates, this is the change $\seedterm{y}\mapsto \seedterm{y}+\sigma \maskterm{x}$, with $\maskterm{x}$ extended by zero outside~$\mathfrak{C}_e$.
Equivalently, seeds that differ by a mask form an equivalence class in
$\F^{\mathfrak{C}_e}/\maskterm{\operatorname{rowspan}(B_e)}$, and each equivalence class determines
the values of all allowed addresses.

\paragraph{Extending partial seeds.}
A partial seed assigns bits only to a coordinate subset.
We will need to extend such a seed while prescribing the value of a newly
supported address.

\begin{lemma}[Extending partial seeds]\label{proof:lem:boundary}
Let $\mathfrak{S}\subseteq\mathfrak{T}\subseteq\mathfrak{C}$ with
$|\mathfrak{T}|\leq k+1$.
Also let $\seedterm{z}\in\F^{\mathfrak{S}}$ such that
\[
\begin{aligned}
 x\cdot \seedterm{z}&=0
 &&\text{for all block-even }x\in C\text{ with } \supp(x) \subseteq \mathfrak{S}.
\end{aligned}
\]

Then $\seedterm{z}$ extends to a seed $\seedterm{z'}\in\F^{\mathfrak{T}}$ with the same property on $\mathfrak{T}$.
Additionally, if there is an address $a \in \Sigma$ such that $\supp(a) \subseteq \mathfrak{T}$, its value $a \cdot \seedterm{z'}$ may be
prescribed arbitrarily, provided it agrees with $a\cdot \seedterm{z}$ when $\supp(a)\subseteq\mathfrak{S}$. 
\end{lemma}
\begin{proof}
By adding coordinates one at a time, we may assume without loss of generality that $\mathfrak{T}=\mathfrak{S}\cup\{c\}$ with $c\notin\mathfrak{S}$.

Every block-odd codeword supported in $\mathfrak{T}$ is an address (since $|\mathfrak{T}|\leq k+1$), and Lemma~\ref{lem:checksum} allows at most one such address $a$.
If it exists, no nonzero block-even word $x$ is supported in $\mathfrak{T}$, since
$a+x$ would be a second address. The supported code is therefore
$\{\boldsymbol{0},a\}$, where $\boldsymbol{0}$ denotes the zero vector.
If $a_c=1$, choose the new bit to give $a$ its prescribed value;
if $a_c=0$, the old seed already gives that value and either bit works.

Otherwise all supported codewords are block-even. Each word $x$ with
$x_c=1$ requires
\[
 \seedterm{z'_c}=\sum_{c'\in\mathfrak{S}}x_{c'}\seedterm{z_{c'}}.
\]
Every two requirements agree, since the sum of their codewords is
supported in $\mathfrak{S}$ and has zero parity under $\seedterm{z}$.
Choose the required bit, or either bit if there is no requirement.
Words with $x_c=0$ are already satisfied.
\end{proof}

\subsection{A compactly described counter}
\label{sec:implicit-counter}
To illustrate the compression enabled by equation schemas, we construct a small implicit parity system $\CI_{\mathrm{ctr}}^{k,\ell}$ that expands into an exponentially long path of equalities, as in \eqref{eq:path-parity-system}.
Fix $k \geq 3$, $\ell \geq 1$ and coordinate set $\mathfrak{C} = [k] = \F^\ell$.
Writing the block coordinates as columns gives the address array
\begin{equation}\label{eq:address-array}
 a=\left(\vphantom{\begin{matrix}(a_k)_1\\\vdots\\(a_k)_\ell\end{matrix}}
 \smash[b]{{\color{black}\underbrace{\color{black}\begin{matrix}
 (a_1)_1 & \cdots & (a_{k-1})_1\\
 \vdots & & \vdots\\
 (a_1)_\ell & \cdots & (a_{k-1})_\ell
 \end{matrix}}_{\text{data bits}}}}
 \quad
 \smash[b]{{\color{black!55}\underbrace{\color{black!55}\begin{matrix}
 (a_k)_1\\ \vdots\\ (a_k)_\ell
 \end{matrix}}_{\text{checksum}}}}
 \right)\vphantom{\underbrace{\begin{matrix}(a_k)_1\\\vdots\\(a_k)_\ell\end{matrix}}_{\text{checksum}}},
 \qquad \textcolor{black!55}{a_k=\sum_{i=1}^{k-1}a_i}.
\end{equation}
We use the first $m=(k-1)\ell$ free \emph{data bits} of an address as a binary counter.
Then $3m+2$ schemas link all $2^m$ values in order, with opposite initial
facts at the ends. Intuitively speaking, unit propagation must count up from $0$ and down from $2^m-1$; it finds a conflict only when these counting processes meet.

Let us first describe the intended functionality of the counter.
The counter reads the first $k-1$ columns of \eqref{eq:address-array} row by row, from left to right and top to bottom, with $(a_1)_1$ interpreted as the least significant bit.
Starting from the address $s$ with data bits $00\cdots0$,
each increment flips the first consecutive $1$s to $0$ and changes the first $0$ to
$1$. The checksum is updated accordingly. The counter stops
at the address $t$ with data bits $11\cdots1$.
Thus $s$ has all block coordinates $0^\ell$, while $t$ has block coordinates
$1^\ell$ in the first $k-1$ blocks and checksum $(k-1)\,1^\ell$, which is
$1^\ell$ if $k$ is even and $0^\ell$ if $k$ is odd.

\begin{figure}[t]
\centering
\begin{tikzpicture}[x=1cm,y=1cm]
\node[counter main,minimum width=95mm] (main) at (0,0)
 {main location~$v$\\[-1pt]\footnotesize coordinate domain $\mathfrak{C}$};
\node[above=3pt,font=\footnotesize,text=black!65] at (main.north)
 {$2^m$ variables};
\node[counter end,minimum width=15mm] (zero) at (-6.4,0)
 {$z_0$\\[-1pt]\footnotesize $\mathfrak{C}_{z_0}$};
\node[counter end,minimum width=15mm] (one) at (6.4,0)
 {$z_1$\\[-1pt]\footnotesize $\mathfrak{C}_{z_1}$};
\node[above=3pt,font=\footnotesize] at (zero.north) {initial $0$};
\node[above=3pt,font=\footnotesize] at (one.north) {initial $1$};
\node[below=3pt,font=\footnotesize,text=black!65] at (zero.south) {1 variable};
\node[below=3pt,font=\footnotesize,text=black!65] at (one.south) {1 variable};
\draw[counter link] (zero) -- node[counter label] {$s$} (main);
\draw[counter link] (main) -- node[counter label] {$t$} (one);
\foreach \x/\idx/\tag/\count/\noun in {-3.7/0/zero/{2^{m-1}}/variables,-0.7/1/one/{2^{m-2}}/variables,2.9/{m-1}/last/1/variable} {
 \node[counter first,minimum width=15mm] (p-\tag) at (\x,-1.6) {$p_{\idx}$\\[-1pt]\footnotesize $\mathfrak{C}'_{\idx}$};
 \node[counter second,minimum width=15mm] (q-\tag) at (\x,-3.1) {$q_{\idx}$\\[-1pt]\footnotesize $\mathfrak{C}'_{\idx}$};
 \draw[counter link] (\x,-0.5) -- (p-\tag.north);
 \draw[counter link] (p-\tag.south) -- (q-\tag.north);
 \draw[counter link,rounded corners=3pt]
   (q-\tag.east) -- (\x+1.5,-3.1) -- (\x+1.5,-0.5);
 \node[anchor=west,font=\small,inner sep=3pt]
   at (\x+1.5,-2.35) {$T_{\idx}$};
 \node[below=5pt,align=center,font=\footnotesize,text=black!65]
   at (q-\tag.south)
   {$\count$ \noun};
}
\node at (1.3,-1.6) {$\cdots$};
\node at (1.3,-3.1) {$\cdots$};
\end{tikzpicture}%
\caption{The counter's schema hypergraph is a graph: boxes are locations (annotated with their coordinate
domains) and edges are binary schemas. Each column implements
$v\to p_j\to q_j\to v$, with $T_j$ applied on the return to $v$ and identity maps otherwise.
All cases share $v$; the side schemas attach the initialized variables at addresses $s,t$.}
\label{fig:counter-schemas}
\end{figure}
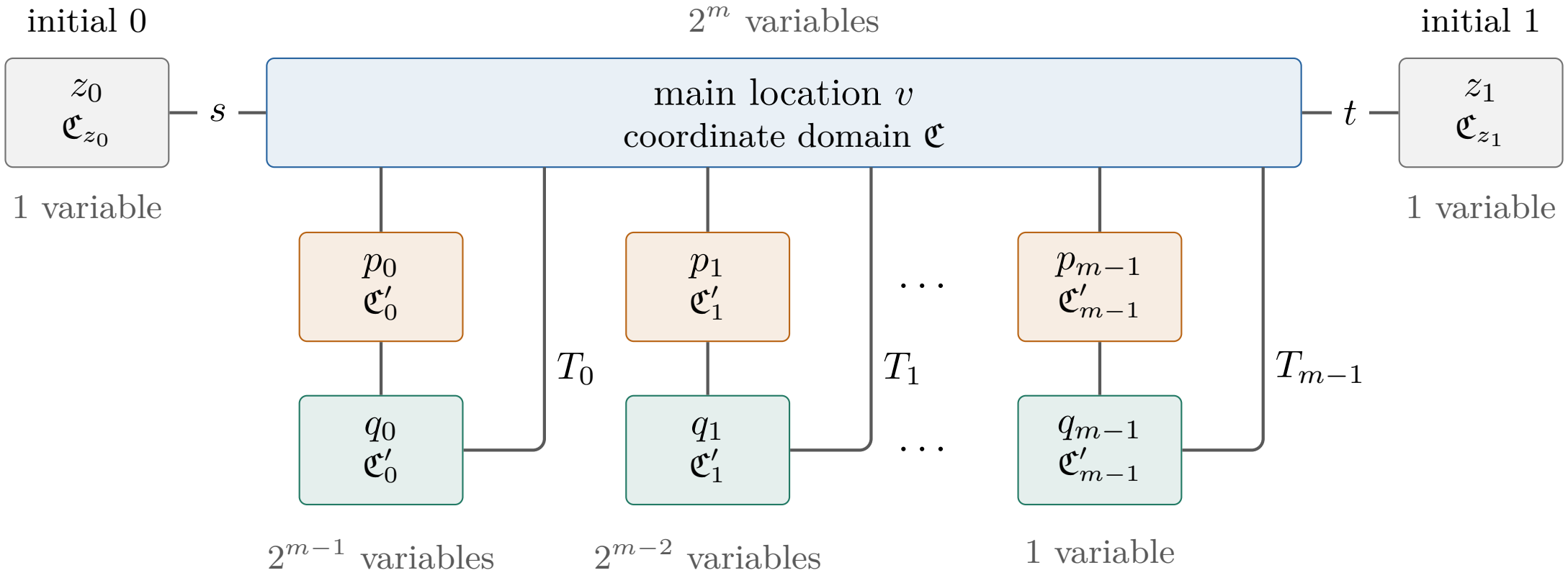

The implementation as the implicit parity system $\CI_{\mathrm{ctr}}^{k,\ell}$ is sketched in Figure~\ref{fig:counter-schemas} and defined formally below.
For each possible bit position $0\leq j<m$ that can be incremented, define the coordinate domain $\mathfrak{C}'_j \subseteq [k] \times \F^\ell$ as the set of all coordinates that appear if the data bits are of the form $1^j0x$ with $x \in \{0,1\}^{m-j-1}$, read across all blocks in the layout described above.
Recall the check matrix $B \in \F^{(k-1+\ell) \times \mathfrak{C}}$ from Fact~\ref{fact:check-matrix}.
Let $B_j$ denote the restriction of $B$ to columns from $\mathfrak{C}'_j$ (with zero rows deleted).

\begin{observation}
  \label{obs:counter-domain-size}
  Let $0\leq j<m$. Then
  \[|\mathfrak{C}'_j| \leq k \cdot 2^{\ell - r_j} \quad\quad\text{and}\quad\quad \rank(B_j) \leq k - 1 + \ell - r_j.\]
  where $r_j \coloneqq \lfloor j/(k-1) \rfloor$.
\end{observation}

\begin{proof}
  Observe that the date bits in the first $r_j$ rows in \eqref{eq:address-array} are fixed to $1$. Hence, in each column, there are at most $2^{\ell - r_j}$ remaining options.
  It follows that $|\mathfrak{C}'_j| \leq k \cdot 2^{\ell - r_j}$.

  For the second part, recall from the proof of Fact~\ref{fact:check-matrix} that $B$ has $k-1$ rows for ensuring \ref{item:code-a} and $\ell$ rows for ensuring \ref{item:code-b}.
  As noted above, the date bits in the first $r_j$ rows in \eqref{eq:address-array} are fixed to $1$.
  It follows that $r_j$ of the $\ell$ rows ensuring \ref{item:code-b} are identical in the matrix $B_j$.
  Moreover, the $r_j$ identical rows are in the span of the first $k-1$ ensuring \ref{item:code-a}.
  Hence, we get that $\rank(B_j) \leq k - 1 + \ell - r_j$.
\end{proof}

Now, we use the following locations for the implicit parity system $\CI_{\mathrm{ctr}}^{k,\ell}$:
\begin{itemize}
\item a \emph{main location} $v$ with coordinate domain $\mathfrak{C}$ is used to carry all $2^m$ counter values;
\item for each possible bit position $0\leq j<m$ that can be incremented, we use two \emph{private locations} $p_j$, $q_j$ that each hold a copy of $\mathfrak{C}'_j$;
\item \emph{endpoint locations} $z_0,z_1$ with coordinate domains
  $\mathfrak{C}_{z_0}\coloneqq \supp(s)$ and $\mathfrak{C}_{z_1}\coloneqq\supp(t)$.
  By Lemma~\ref{lem:checksum}, each domain supports
  only the address $s$ or $t$, respectively, and hence one variable.
\end{itemize}

The increments will be distinguished by the number $j$ of $1$s seen before the first $0$. 
For increment case $j=0,\ldots,m-1$, let $T_j$ perform the indicated flips and checksum
update. 
Three binary schemas with coordinate domain $\mathfrak{C}'_j$ implement the increment:
\[
 X_{v,a}=X_{p_j,a}=X_{q_j,a}=X_{v,T_ja}.
\]
Here $a$ ranges over all addresses supported in $\mathfrak{C}'_j$.
Each adjacent equality is one schema: all argument permutations are
identities except for $T_j$ at $v$ in the last schema.
The variables $X_{p_j,a}$ and $X_{q_j,a}$ are distinct occurrences of
counter value $a$, linked by equalities to the main occurrence $X_{v,a}$.
A direct equality to $X_{v,T_ja}$ would use location $v$ twice,
which is forbidden; with only one private location, the two schemas
would share both locations. Two private occurrences give the chain
$v,p_j,q_j,v$, in which distinct schemas share at most one location.

Two endpoint schemas use identity permutations and coordinate domains $\supp(s)$
and $\supp(t)$, respectively, to give
\[
 X_{z_0,s}=X_{v,s},\qquad X_{z_1,t}=X_{v,t}.
\]
Set $\iota(z_0)=0$, $\iota(z_1)=1$, and $\iota=\star$ elsewhere.
There are $3m+2$ schemas in total, and only the two endpoint variables
are initialized.

\begin{example}[Odd counter values]
Using the notation from Section~\ref{sec:implicit-assignments}, we can assign $1$ to exactly
the odd counter values at the counter's main location~$v$. Set the seed bit at each coordinate $(1,b)$
to the first bit $b_1$ of the block coordinate $b$, and put zero on all other blocks.
Then $a\cdot \seedterm{z_v}$ is the least significant data bit of $a$: it is $1$
for odd counter values and $0$ for even ones.
\end{example}

\begin{lemma}\label{lem:counter}
The implicit parity system $\CI_{\mathrm{ctr}}^{k,\ell}$ constructed above satisfies
\[\tau(\CI_{\mathrm{ctr}}^{k,\ell})=3\cdot2^{m-1} \qquad \text{where }m = (k-1)\ell.\]
\end{lemma}
\begin{proof}
Every counter value except the maximum has a unique first zero bit $j$,
so it enables exactly one increment. These increments visit all $2^m$
values in increasing order, with no shortcuts. Each increment contributes
three equality edges and the endpoint attachments contribute two more,
giving $3(2^m-1)+2=3\cdot2^m-1$ edges. The opposite endpoint bits
propagate inward one edge per round and first meet after
$3\cdot2^{m-1}$ rounds.
\end{proof}

For $\ell=1$, the description uses $O(k^3)$ bits but propagation takes exponentially many rounds in~$k$.
Later we reuse this counter with $k$ fixed and $\ell$ growing, and use the following bound on the size.

\begin{lemma}\label{lem:counter-resources}
Let $k \geq 3$ and $\ell \geq 1$, and suppose $\CI_{\mathrm{ctr}}^{k,\ell} = (W,\mathfrak{C},(\mathfrak{C}_v)_{v \in W},\CE,\iota)$.
Then
\[
 \sum_{v \in W}|\mathfrak{C}_v|+\sum_{e \in \CE}\bigl(|\mathfrak{C}_e|+2^{\rank B_e}\bigr) = O_k(2^\ell).
\]
\end{lemma}

\begin{proof}
For each $0\leq j<m$, the two private locations $p_j$ and $q_j$ and the three increment
schemas for bit position $j$ have coordinate domain $\mathfrak{C}'_j$.
For each of those schemas $e$, we have $B_e=B_j$. By
Observation~\ref{obs:counter-domain-size}, we have
$|\mathfrak{C}'_j|\leq k \cdot 2^{\ell-r_j}$ and $\rank B_j\leq k-1+\ell-r_j$,
where $r_j=\lfloor j/(k-1)\rfloor$. The joint contribution of those
locations and schemas satisfies
\[
  5 \cdot |\mathfrak{C}'_j| + 3\cdot2^{\rank B_j} \leq \bigl(5k+3\cdot2^{k-1}\bigr)2^{\ell-r_j} = O_k(2^{\ell-r_j}).
\]

For either endpoint address $a\in\{s,t\}$, the domain $\supp(a)$
contains exactly one coordinate per block and hence, the overall contribution is $O_k(1)$.

Finally, the main location contributes $k \cdot 2^\ell = O_k(2^\ell)$ coordinates.
Adding the contributions gives
\[
\begin{aligned}
 \sum_{v\in W}|\mathfrak{C}_v|
   +\sum_{e\in\CE}\bigl(|\mathfrak{C}_e|+2^{\rank B_e}\bigr)
 &=O_k(2^\ell) + O_k(1) + \sum_{j=0}^{m-1} O_k(2^{\ell-r_j})\\
 &=O_k(2^\ell) + O_k(1) + \sum_{r=0}^{\ell-1} O_k(2^{\ell-r}) = O_k(2^\ell).
\end{aligned}
\]
\end{proof}

\section{The graph compiler}
\label{sec:graph-compiler}

We now transform an implicit parity system $\CI$ with coordinate set $\mathfrak{C} = [k] \times \F^\ell$ into two colored graphs $G_0$ and $G_1$.
The construction makes $k$-WL distinguish the graphs exactly when unit propagation reaches a conflict. 
As we cannot afford to list all variables and equations explicitly, we need to work efficiently with the implicit representations.
As a result, we obtain Theorem~\ref{thm:compiler-technical}.

\subsection{The graph construction}\label{subsec:graph-construction}

Let $\CI = (W,\mathfrak{C},(\mathfrak{C}_v)_{v\in W},\CE,\iota)$ be an implicit parity system with coordinate set $\mathfrak{C}=[k]\times\F^\ell$.
We expand the schema hypergraph from \cref{def:schema-hypergraph} into graphs $G_\varepsilon$ for $\varepsilon\in\F$ by replacing each location by
\emph{coordinate color classes} and each schema by a gadget joining the coordinate color classes of its argument locations.
Each color class has a distinct color, forcing \Duplicator{} to match
vertices only within corresponding color classes of $G_0$ and $G_1$.

\begin{figure}
\centering
\resizebox{\linewidth}{!}{%
\begin{tikzpicture}[x=1cm,y=1cm,font=\footnotesize,
 row coordinate/.style={circle,draw=none,fill=countgreen,text=white,
   inner sep=0pt,outer sep=0pt,minimum size=3.5mm,font=\scriptsize},
 row track/.style={row coordinate,fill=countorange},
 row update/.style={circle,draw=none,fill=countorange,text=white,
   inner sep=0pt,outer sep=0pt,minimum size=4.5mm,font=\scriptsize},
 row mask/.style={circle,draw=none,fill=maskpurple,
   inner sep=0pt,outer sep=0pt,minimum size=3.5mm},
 row schematic/.style={draw=black!40,dashed,line width=0.8pt}]

\begin{scope}[on background layer]
 \draw[draw=countorange!50,fill=countorange!2,rounded corners=4pt]
   (-3.75,-14.35) rectangle (1.95,1.05);
 \foreach \x in {2.75,3.35,3.95,4.55} {
  \draw[draw=countorange!45,fill=countorange!2,rounded corners=3pt]
    (\x-.18,-14.35) rectangle (\x+.18,1.05);
 }
\end{scope}
\node[text=countorange] at (-.9,1.35) {stage $1$};
\node[text=countorange] at (2.75,1.35) {stage $2$};
\node[text=countorange] at (3.65,1.35) {$\cdots$};
\node[text=countorange] at (4.55,1.35) {stage $5$};
\node[text=countgreen] at (-5.35,1.95) {$\vcoord{u,c}[b]$};
\node[text=countorange] at (-1.4,1.95) {$\vupdate{e,1,c}[s,t]$};
\node[text=countorange] at (1.25,1.95) {$\vtrack{e,1,c}[b]$};
\node[text=countgreen] at (6,1.95) {$\vcoord{v,c}[b]$};

\foreach \r/\i/\b in {1/1/0,2/1/1,3/2/0,4/2/1,5/3/0,6/3/1} {
 \pgfmathsetmacro{\rowy}{-2*(\r-1)}
 \node[anchor=east,text=black!70] at (-6.05,\rowy)
   {$c_{\r}=(\i,\b)$};
 \begin{scope}[on background layer]
  \foreach \x in {-5.35,6} {
   \draw[draw=countgreen!55,fill=countgreen!7,rounded corners=4pt]
     (\x-.36,\rowy-.46) rectangle (\x+.36,\rowy+.46);
  }
  \draw[draw=countorange!55,fill=countorange!9,rounded corners=4pt]
    (-3.23,\rowy-.91) rectangle (.53,\rowy+.91);
  \draw[draw=countorange!55,fill=countorange!9,rounded corners=4pt]
    (.89,\rowy-.46) rectangle (1.61,\rowy+.46);
 \end{scope}
 \foreach \bit/\offset in {0/.22,1/-.22} {
  \node[row coordinate] (u-\r-\bit) at (-5.35,\rowy+\offset) {$\bit$};
  \node[row coordinate] (v-\r-\bit) at (6,\rowy+\offset) {$\bit$};
  \node[row track] (track-\r-\bit) at (1.25,\rowy+\offset) {$\bit$};
 }
 \foreach \x/\offset/\s/\t in {-2.85/.66/0/0,-1.85/.22/0/1,-.85/-.22/1/0,.15/-.66/1/1} {
  \node[row update] (upd-\r-\s\t) at (\x,\rowy+\offset) {$\s\t$};
 }
}

\def\rowmaskdata{-3/000000/0,-2.4/001111/1,-1.8/010101/1,-1.2/011010/0,
 -.6/100110/0,0/101001/1,.6/110011/1,1.2/111100/0}
\begin{scope}[on background layer]
 \draw[draw=maskpurple!55,fill=maskpurple!7,rounded corners=4pt]
   (-3.4,-13.7) rectangle (1.6,-11.9);
\end{scope}
\foreach \x/\mask/\bit in \rowmaskdata {
 \node[row mask] (mask-\mask) at (\x,-12.25) {};
 \node[rotate=90,anchor=east,text=maskpurple,inner sep=0pt]
   at (\x,-12.55) {$\mathtt{\mask}$};
}
\node[text=maskpurple] at (-.9,-14)
  {$\vmask{e,1}[x]$};

\begin{scope}[on background layer]
 \foreach \r in {1,...,6} {
  \foreach \s/\t in {0/0,0/1,1/0,1/1} {
   \draw[black,line width=0.8pt]
     (u-\r-\s) -- (upd-\r-\s\t);
   \draw[black,line width=0.8pt,
     preaction={draw=white,line width=1.8pt}]
     (upd-\r-\s\t) -- (track-\r-\t);
  }
  \foreach \bit in {0,1} {
   \draw[row schematic] (track-\r-\bit) -- (v-\r-\bit);
  }
 }
 \foreach \x/\mask/\bit in \rowmaskdata {
  \foreach \s in {0,1} {
   \pgfmathtruncatemacro{\t}{mod(\s+\bit,2)}
   \draw[black,line width=0.8pt,
     preaction={draw=white,line width=1.8pt}]
     (mask-\mask) -- (upd-6-\s\t);
  }
 }
\end{scope}
\end{tikzpicture}%
}
\caption{The row-space construction for a binary equation schema $e = (u,v,\mathfrak{C},\operatorname{id},\operatorname{id})$ setting $k=3$, $\ell=1$.
Only stage~$1$ is shown explicitly.
Moreover, edges between mask vertices and update vertices are only drawn for the coordinate $c_6 = (3,1)$, all other edges are omitted for visualization purposes.}
\label{fig:binary-encoding}
\end{figure}
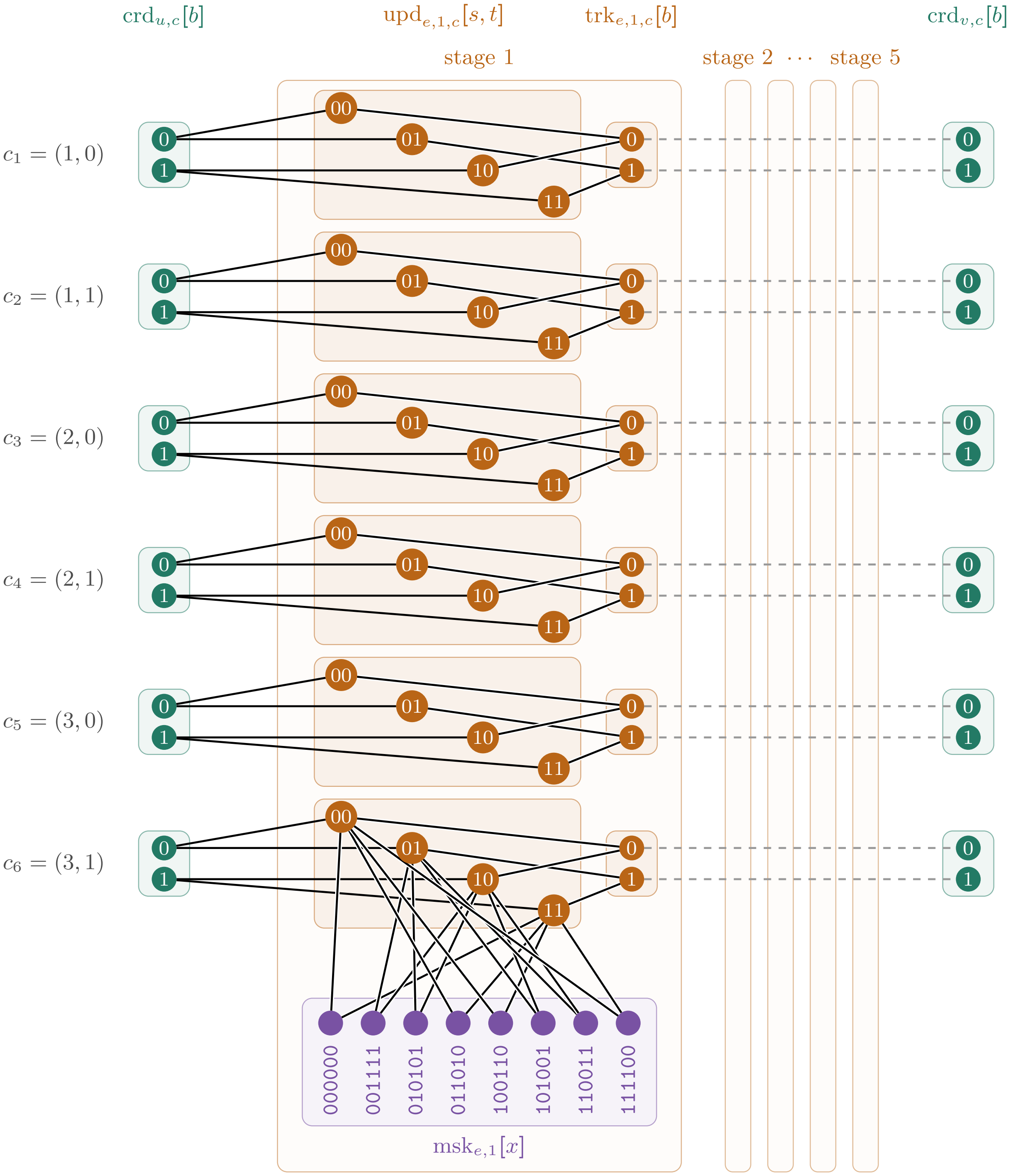

For a schema $e \in \CE$, we use the notation of \cref{def:equation-schema}:
we write $e=(u,v,w,\mathfrak{C}_e,\sigma,\tau,\pi)$ if $e$ is ternary and $e=(u,v,\mathfrak{C}_e,\sigma,\tau)$ if $e$ is binary.
We use the following conventions to describe the graphs $G_0$ and $G_1$.
A vertex name with its subscripts, such as $\vtrack{e,h,c}$, identifies a color class.
The bracketed bit (or tuple of bits) describes a vertex within that color class, e.g., there are two vertices $\vtrack{e,h,c}[s]$ for $s \in \F$ which together form a color class (i.e., the vertex $\vtrack{e,h,c}[s]$ is colored by $\vtrack{e,h,c}$).
Example~\ref{ex:binary-encoding} (below) and Figure~\ref{fig:binary-encoding} illustrate the construction for one binary schema.
\begin{enumerate}[label = (\Alph*)]
\item\label{item:graph-boundary}
For each location $v \in W$ and coordinate $c\in\mathfrak{C}_v$, create one
coordinate color class:
\begin{itemize}
\item If $v$ is uninitialized (i.e., $\iota(v) = \star$), use the pair
$\textcolor{countgreen}{\{\vcoord{v,c}[0],\vcoord{v,c}[1]\}}$ in both graphs.
\item If $v$ is initialized (i.e., $\iota(v) \in \{0,1\}$), use a singleton depending on the graph:
use $\textcolor{countgreen}{\{\vcoord{v,c}[0]\}}$ in $G_0$,
and use $\textcolor{countgreen}{\{\vcoord{v,c}[\iota(v)]\}}$ in $G_1$ for coordinates in the first block and $\textcolor{countgreen}{\{\vcoord{v,c}[0]\}}$ elsewhere.

We remark that every fixed block would work, since each address selects exactly one coordinate from it, so putting $\iota(v)$ there and $0$ in all other blocks gives every variable the initial value $\iota(v)$.
\end{itemize}

\noindent\textbf{Significance:} The coordinate vertices are the ``main'' vertices of the construction. By pebbling $k$ suitable coordinate vertices, \Spoiler{} can ``choose'' a variable in the implicit parity system (see Definition~\ref{def:observed-value} below).

\item\label{item:graph-junctions}
For a ternary schema $e \in \mathcal{E}$, first add the corresponding bits at $u$ and $v$.
For each $c \in \mathfrak{C}_e$, introduce a \emph{sum pair}
$\textcolor{countorange}{\{\vsum{e,c}[t]:t\in\F\}}$ to carry their sum, and a \emph{junction color class}
$\textcolor{countorange}{\{\vjunc{e,c}[s,t,s+t]: s,t \in \F\}}$.
Each junction vertex $\textcolor{countorange}{\vjunc{e,c}[s,t,s+t]}$ is adjacent to the vertices
\[
 \textcolor{countgreen}{\vcoord{u,\sigma(c)}[s]},\qquad \textcolor{countgreen}{\vcoord{v,\tau(c)}[t]},\qquad \textcolor{countorange}{\vsum{e,c}[s+t]}
\]
(whenever the indicated vertex exists); it has no other neighbors. Binary schemas need no junctions (i.e., there are no vertices $\textcolor{countorange}{\vsum{e,c}[t]}$ or $\textcolor{countorange}{\vjunc{e,c}[s,t,s+t]}$).

\item\label{item:graph-tracks}
Each schema $e \in \CE$ has a strip of $k+2$ \emph{stages}. Its internal track color classes are the pairs
$\textcolor{countorange}{\{\vtrack{e,h,c}[s]:s\in\F\}}$ for $1\leq h\leq k+1$ and $c\in \mathfrak{C}_e$.
For a binary schema, the strip connects the coordinate color classes at $u$ and $v$;
for a ternary schema, it connects the sum pairs to the coordinate color classes at $w$.
More precisely, we use the notation $\vtrack{e,h,c}[s]$ for $h \in \{0,k+2\}$ for the following vertices.
\[
\begin{aligned}
 \text{binary:}\quad &\vtrack{e,0,c}[s]=\textcolor{countgreen}{\vcoord{u,\sigma(c)}[s]},
 &\qquad \vtrack{e,k+2,c}[s]&=\textcolor{countgreen}{\vcoord{v,\tau(c)}[s]},\\
 \text{ternary:}\quad &\textcolor{countorange}{\vtrack{e,0,c}[s]}=\textcolor{countorange}{\vsum{e,c}[s]},
 &\qquad \vtrack{e,k+2,c}[s]&=\textcolor{countgreen}{\vcoord{w,\pi(c)}[s]}.
\end{aligned}
\]

For fixed $c$, the sequence of color classes indexed by $h=0,\ldots,k+2$
is its \emph{track}; each $\vtrack{e,h,c}[s]$ is a \emph{track vertex} at index $h$.
Stage $h$ connects the color classes at indices $h-1$ and $h$ through update vertices.

\item\label{item:graph-generators}
For each stage $1\leq h\leq k+2$, introduce a \emph{mask vertex}
$\textcolor{maskpurple}{\vmask{e,h}[x]}$ for every $\maskterm{x\in\operatorname{rowspan}(B_e)}$,
all forming one \emph{mask color class}.

For each $c\in \mathfrak{C}_e$, introduce the \emph{update color class}
$\textcolor{countorange}{\{\vupdate{e,h,c}[s,t]:s,t\in\F\}}$.
An update vertex $\textcolor{countorange}{\vupdate{e,h,c}[s,t]}$ is adjacent to its two track vertices
$\textcolor{countorange}{\vtrack{e,h-1,c}[s]}$ and $\textcolor{countorange}{\vtrack{e,h,c}[t]}$ (whenever the indicated vertex exists). Its mask neighbors are precisely
the vertices $\textcolor{maskpurple}{\vmask{e,h}[x]}$ with $s+t=\maskterm{x_c}$.
\end{enumerate}

There are no other edges. Only the choice of retained coordinate vertices
depends on $\varepsilon$.
The number of vertices in each graph is 
\begin{equation}\label{eq:size}
 N=\Theta\left(\sum_v|\mathfrak{C}_v|+(k+1)\sum_e(|\mathfrak{C}_e|+2^{\rank B_e})\right).
\end{equation}
The graphs can be constructed in time polynomial in the input size $\|\CI\|$ and $N$.

\begin{example}\label{ex:binary-encoding}
Let $k=3$ and $\ell=1$. Consider two (uninitialized) locations
$\textcolor{countgreen}{u},\textcolor{countgreen}{v}$ with full coordinate
domains $\mathfrak C_u=\mathfrak C_v=\mathfrak C=[3]\times\F$, and
a binary schema $e=(u,v,\mathfrak C,\operatorname{id},\operatorname{id})$ which
specifies the four equations
\[
 X_{u,a}=X_{v,a}
 \qquad\text{for }a\in\{000,011,101,110\}.
\]

We order the coordinates as
\[c_1 = (1,0), \quad c_2 = (1,1), \quad c_3 = (2,0), \quad c_4 = (2,1), \quad c_5 = (3,0), \quad c_6 = (3,1).\]
Then
\[
 B = B_e=\begin{pmatrix}
  1&1&0&0&1&1\\
  0&0&1&1&1&1\\
  0&1&0&1&0&1
 \end{pmatrix},
\]
and its row space consists of the eight masks
\[
 \maskterm{\operatorname{rowspan}(B_e)
 =\{\mathtt{000000},\mathtt{001111},\mathtt{010101},\mathtt{011010},
     \mathtt{100110},\mathtt{101001},\mathtt{110011},\mathtt{111100}\}}.
\]
A visualization of the corresponding graph gadget connecting coordinate vertices from locations $u,v$ is shown in Figure~\ref{fig:binary-encoding}.
\end{example}

We are ready to formulate the key technical theorem of this work which, together with \eqref{eq:size}, implies Theorem~\ref{thm:compiler-technical}.

\begin{theorem}\label{thm:compiler}
\laxarchive{RowSpaceCompiler}
Let $k\geq3$ and $\ell\geq1$.
Let $\CI = (W,\mathfrak{C},(\mathfrak{C}_v)_{v\in W},\mathcal E,\iota)$ be an implicit parity system with coordinate set $\mathfrak{C}=[k]\times\F^\ell$, and let $\tau \coloneqq \tau(\CI)$.
Let $G_0$ and $G_1$ be the graphs constructed from the system as above. Then the following hold:
\begin{enumerate}[label = (\Roman*)]
  \item\label{item:compiler-spoiler} If $\tau<\infty$, then \Spoiler{} wins the bijective pebble game on $(G_0,G_1)$ with $k+1$ pebbles in $O_k(\tau+1)$ rounds.
  \item\label{item:compiler-duplicator} \Duplicator{} survives the bijective pebble game on $(G_0,G_1)$ with $k+1$ pebbles for $\tau-1$ rounds, or indefinitely if $\tau=\infty$.
\end{enumerate}
\end{theorem}

The remainder of this section is devoted to the proof of Theorem~\ref{thm:compiler}.
Throughout, we write $\spebble{p}\leftrightarrow\dpebble{q}$
for a pebble pair matching vertex $\spebble{p}$ in $G_0$ with vertex $\dpebble{q}$ in $G_1$.
Red shading marks \Spoiler{}'s selected vertices; light blue shading marks
\Duplicator{}'s chosen images.
Recall the game states for the bijective pebble game defined in Section~\ref{sec:preliminaries}.

\begin{definition}[Observed value]\label{def:observed-value}
In a game state respecting vertex colors, the \emph{observed value}
of a matched vertex pair is the XOR of the two bracketed values (componentwise
for tuples or masks).

Let $v\in W$ be a location and $a\in\Sigma$ an address with
$\supp(a)\subseteq\mathfrak{C}_v$. If $\spebble{\vcoord{v,c}[s_c]}\leftrightarrow\dpebble{\vcoord{v,c}[t_c]}$
for every $c\in\supp(a)$, then
\[
 \text{observed value of }X_{v,a}
 =\sum_{c\in\supp(a)}(s_c+t_c)\in\F.
\]
We use the same convention for an address at a fixed track index.
\end{definition}

\subsection{\Spoiler{}'s strategy}\label{subsec:spoiler-strategy}

We start by showing Theorem~\ref{thm:compiler}\ref{item:compiler-spoiler}.
Suppose propagation derives contradictory facts $X_{v,a}=0$ and
$X_{v,a}=1$.
\Spoiler{} starts with one of these facts and repeatedly moves to a premise
derived in an earlier round, until reaching an initial fact.
He always plays in $G_0$ and chooses vertices whose bit or mask labels
are all zero; the observed values of the matched pairs are therefore just
the bracketed values of their images in $G_1$ chosen by \Duplicator{}.

More concretely, \Spoiler{} traces a walk through the schema hypergraph (cf.~Definition~\ref{def:schema-hypergraph}):
Each step of this walk goes from a conclusion's location through its inference schema to a premise location. 
The argument permutations determine the address at the next location.
At any given step, let $X_{v,a}=b$ be the current derived fact;
the pebbles encode the opposite value $1-b$.

\Spoiler{} begins by pebbling the $k$ coordinate vertices
$\spebble{\vcoord{v,c}[0]}$ in $G_0$ for all $c\in\supp(a)$.
Observe that \Duplicator{} needs to respond with vertices $\dpebble{\vcoord{v,c}[b_c]}$ (for some $b_c \in \F$) due to vertex colors (otherwise, \Duplicator{} loses immediately).
If the observed value is $b$, \Spoiler{} starts the walk with the derived fact $X_{v,a}=1-b$.
From now on, we assume throughout that \Spoiler{} holds $k$ coordinate representatives and uses one spare pebble to check each replacement.

\begin{example}\label{ex:counter-walk}
The counter from Section~\ref{sec:implicit-counter}, with main location $v$,
gives the equality path
\[
 0=X_{z_0,s}=\cdots=X_{v,a}=X_{p_j,a}=X_{q_j,a}
 =X_{v,T_ja}=\cdots=X_{z_1,t}=1.
\]
Here $j$ is the number of initial $1$s in the data bits of $a$, so $T_ja$
represents the next counter value. In this example, \Spoiler{} starts at an
interior variable $X_{v,a}$ for which both values have been derived.
He moves along the path by traversing the corresponding schema gadgets;
his direction depends on the observed value at $X_{v,a}$:
\begin{itemize}
  \item If the value is $1$, he moves left toward $X_{z_0,s}=0$.
  \item If the value is $0$, he moves right toward $X_{z_1,t}=1$.
\end{itemize}
The observed value stays unchanged until \Duplicator{} can no longer respond.
\end{example}

We now work inside the gadget of one schema $e$, with coordinate domain
$\mathfrak{C}_e$ and restricted check matrix $B_e$.
Stage $h$ connects track indices $h-1$ and $h$ using the update vertices
$\vupdate{e,h,c}[s,t]$ and the mask vertices $\vmask{e,h}[x]$.
The next lemma moves the pebbles selected by an allowed address through this stage
while preserving their observed value.

\begin{lemma}[Sweeping one stage]\label{proof:lem:rowspace-transport}
In the gadget of a schema $e\in\mathcal E$, fix an address
$a\in\Sigma$ supported in $\mathfrak{C}_e$ and a stage $1\leq h\leq k+2$.
Suppose that $k$ pebble pairs match
\[
\spebble{\vtrack{e,h-1,c}[0]} \leftrightarrow \dpebble{\vtrack{e,h-1,c}[\trackterm{b_c}]} \quad \text{for every }c\in\supp(a),
\] so the observed
value is $\sum_{c\in\supp(a)}\trackterm{b_c}$.
With one additional pebble pair and $O(k)$ moves, \Spoiler{} can either win or reach a game state matching
\[
\spebble{\vtrack{e,h,c}[0]} \leftrightarrow \dpebble{\vtrack{e,h,c}[\trackterm{t_c}]} \quad \text{for every }c\in\supp(a),
\]
such that the observed value $\sum_{c\in\supp(a)}\trackterm{t_c}=\sum_{c\in\supp(a)}\trackterm{b_c}$ is preserved. 
The same statement holds with the stage indices $h-1$ and $h$ interchanged.
\end{lemma}
\begin{proof}
Suppose the vertices held by \Spoiler{} are $\spebble{\vtrack{e,h-1,c}[0]}$, for $c\in\supp(a)$,
and their images have labels $\trackterm{b_c}$. 
Then \Spoiler{} performs three steps:
\begin{enumerate}
\item For each $c \in \supp(a)$, pebble $\spebble{\vupdate{e,h,c}[0,0]}$ before releasing $\spebble{\vtrack{e,h-1,c}[0]}$.
Its image must be adjacent to $\dpebble{\vtrack{e,h-1,c}[\trackterm{b_c}]}$, so \Duplicator{} must choose $\dpebble{\vupdate{e,h,c}[\trackterm{b_c},\trackterm{t_c}]}$ for some $\trackterm{t_c}\in\F$.
After these replacements, the $k$ held updates record the old and new bits.
\item Pebble $\spebble{\vmask{e,h}[0]}$ with the spare pair. Its image is $\dpebble{\vmask{e,h}[x]}$ for a
mask $\maskterm{x\in\operatorname{rowspan}(B_e)}$. Adjacency to all held updates
forces $\trackterm{b_c}+\trackterm{t_c}=\maskterm{x_c}$ for every $c \in \supp(a)$. Hence
\begin{equation}\label{proof:eq:parity-transport}
 \sum_{c\in\supp(a)}\trackterm{b_c}+\sum_{c\in\supp(a)}\trackterm{t_c}
 =a\cdot\maskterm{x}=0,
\end{equation}
since $B_ea=0$.
It follows that $\sum_{c\in\supp(a)}\trackterm{b_c} = \sum_{c\in\supp(a)}\trackterm{t_c}$ (or \Spoiler{} wins immediately).
\item Release the pair on $\spebble{\vmask{e,h}[0]}$ to obtain a spare pair.
For each $c \in \supp(a)$, use it to pebble $\spebble{\vtrack{e,h,c}[0]}$
while keeping $\spebble{\vupdate{e,h,c}[0,0]}$ pebbled.
The update's image $\dpebble{\vupdate{e,h,c}[\trackterm{b_c},\trackterm{t_c}]}$
forces \Duplicator{} to choose its unique neighbor
$\dpebble{\vtrack{e,h,c}[\trackterm{t_c}]}$ in the track color class at index $h$.
Then release the update's pair, making it available for the next coordinate $c \in \supp(a)$.
\end{enumerate}

Every replacement uses just the spare pebble pair. A failed adjacency
check wins immediately; otherwise the selected parity is preserved.
All queried zero vertices exist in $G_0$, including at initialized
locations. The same procedure works backwards through a stage,
interchanging track indices $h-1$ and $h$.
Each of the three steps takes $O(k)$ rounds to move the $k$ pebbles.
\end{proof}

The next lemma shows how following an inference is implemented with pebbles. 

\begin{lemma}[Following an inference]\label{proof:lem:rowspace-discrepancy}
Fix $e \in \CE$ and an equation $h:X_{u,\sigma a}+X_{v,\tau a}+X_{w,\pi a} = 0$ from equation schema $e$.
Consider the inference
\[
 \frac{\strut X_{u,\sigma a}=b_1\qquad X_{v,\tau a}=b_2}
      {\strut X_{w,\pi a}=b}\;\text{\scriptsize\color{blue!60!black}by $h$},
 \qquad b=b_1+b_2.
\]
Suppose $k$ pebble pairs match
\[
\spebble{\vcoord{w,\pi(c)}[0]} \leftrightarrow
\dpebble{\vcoord{w,\pi(c)}[b_c]}
\quad \text{for every }c\in\supp(a),
\]
with observed value $\sum_{c\in\supp(a)}b_c=1-b$.
With one additional pebble pair and $O(k^2)$ moves, \Spoiler{} can either
win or reach one of the following game states, for every $c\in\supp(a)$,
with the indicated observed value:
\[
\begin{aligned}
\spebble{\vcoord{u,\sigma(c)}[0]} &\leftrightarrow
\dpebble{\vcoord{u,\sigma(c)}[\alpha_c]},
&\qquad \sum_{c\in\supp(a)}\alpha_c&=1-b_1,\\[3pt]
\spebble{\vcoord{v,\tau(c)}[0]} &\leftrightarrow
\dpebble{\vcoord{v,\tau(c)}[\beta_c]},
&\qquad \sum_{c\in\supp(a)}\beta_c&=1-b_2.
\end{aligned}
\]
The same guarantee holds for binary instead of ternary equations.
\end{lemma}

The preceding lemma is symmetric in the choice of conclusion: $u$ or $v$
can play the role of $w$.
Also note that in the counter path of Example~\ref{ex:counter-walk}, each inference has only one premise to follow, since every equation is binary.

\begin{proof}[Proof of Lemma~\ref{proof:lem:rowspace-discrepancy}]
Sweep backwards from $w$ through the strip to
$\spebble{\vsum{e,c}[0]}$, for $c\in\supp(a)$, and write $\dpebble{\vsum{e,c}[\trackterm{t_c}]}$ for the images chosen by
\Duplicator{}. 
Lemma~\ref{proof:lem:rowspace-transport} then gives
$\sum_{c\in\supp(a)}\trackterm{t_c}=1-b$.

For every $c \in \supp(a)$, pebble $\spebble{\vjunc{e,c}[0,0,0]}$
before releasing $\spebble{\vsum{e,c}[0]}$.
Adjacency forces its image to be
$\dpebble{\vjunc{e,c}[\alpha_c,\beta_c,\trackterm{t_c}]}$,
where $\alpha_c+\beta_c=\trackterm{t_c}$.
If both $\sum_c\alpha_c=b_1$ and $\sum_c\beta_c=b_2$, then
$\sum_c \trackterm{t_c}=b_1+b_2=b$, a contradiction.
If $\sum_c\alpha_c\ne b_1$, replace the junction vertices by
$\spebble{\vcoord{u,\sigma(c)}[0]}$;
otherwise replace them by $\spebble{\vcoord{v,\tau(c)}[0]}$.
Pebble each new vertex before releasing the corresponding junction; adjacency forces
its image label to be $\alpha_c$ or $\beta_c$, respectively.
Each replacement uses one spare pair, and sweeping the $k+2$ stages
costs $O(k^2)$ moves.

For a binary equation $X_{u,\sigma a}=X_{v,\tau a}$, apply
Lemma~\ref{proof:lem:rowspace-transport} across the $k+2$ strip stages.
Unless \Spoiler{} wins sooner, the observed value is preserved; since
premise and conclusion have the same derived bit, the premise remains discrepant.
\end{proof}

The preceding lemmas turn a refutation into a winning strategy, thus providing \Spoiler{}'s part of Theorem~\ref{thm:compiler}.

\begin{theorem}\label{thm:spoiler-win}
\laxarchive{RowSpaceCompiler}
If propagation first reaches a conflict in round $\tau<\infty$, then
\Spoiler{} wins the bijective pebble game on $(G_0,G_1)$ with $k+1$ pebble
pairs in $O_k(\tau+1)$ moves.
\end{theorem}
\begin{proof}
Take contradictory facts $X_{v,a}=0$ and $X_{v,a}=1$ derived by round $\tau$.
\Spoiler{} pebbles the $k$ vertices
$\spebble{\vcoord{v,c}[0]}$ in $G_0$ for all $c\in\supp(a)$,
and chooses the fact whose value is opposite to the observed value.

As long as the current fact is not initial, let $r$ be the first round in which
it was derived, and choose an inference using premises known by round $r-1$.
Lemma~\ref{proof:lem:rowspace-discrepancy} allows us to move from a conclusion to a premise while preserving the disagreement.
At an initial fact, the corresponding coordinate color classes are singletons:
their prescribed images have the initialized bit in the first block and
$0$ elsewhere, so the observed value equals the initial fact's value.
This contradicts the maintained disagreement, so \Spoiler{} must have won.
The initial $k$ placements and at most $\tau$ applications of the lemma
take $O_k(\tau+1)$ moves.
\end{proof}

For the counter, \Spoiler{} heads toward $X_{z_0,s}=0$ if the observed
value based on \Duplicator{}'s response is $1$, and toward $X_{z_1,t}=1$ if it is $0$.
The endpoint's singleton coordinate color classes force its initialized bit,
which disagrees with the transported value.

\subsection{\Duplicator{}'s strategy}
\label{subsec:dup-strategy}

We prove Theorem~\ref{thm:compiler}\ref{item:compiler-duplicator}.
We use the convention that \Spoiler{} announces his color whenever he lifts a pebble (see Lemma~\ref{lem:color-game}).
Our proof is organized as follows:
In Section~\ref{sec:dup-description} we define \emph{seed descriptions} which are the key object \Duplicator{} maintains during the game.
In Section~\ref{sec:dup-response}, we explain how \Duplicator{} updates this description and announces a bijection after \Spoiler{} lifts a
pair and announces its destination color.
Finally, Section~\ref{sec:dup-correctness} verifies that these maps preserve the graphs and retained matches, and proves the survival bound.

\subsubsection{The maintained invariant}\label{sec:dup-description}
We call a color class \emph{pebbled} if at least one vertex
of that color carries a pebble. In a game state, let $\mathcal A$ be the
set of pebbled colors. The coordinates checked by \Duplicator{}
depend only on $\mathcal A$.
After \Spoiler{} lifts a pair and announces $A$, \Duplicator{} uses the
remaining set $\mathcal A$ and extends it to $\mathcal A\cup\{A\}$.

\begin{definition}\label{def:pebbled-coordinates}
For a set of colors $\mathcal A$, define coordinate sets
$\mathfrak{I}_v(\mathcal A)\subseteq\mathfrak{C}_v$ for every location $v\in W$ and
$\mathfrak{I}_e(\mathcal A)\subseteq\mathfrak{C}_e$ for every schema $e\in\mathcal{E}$
as the smallest sets satisfying the following.
\begin{itemize}[nosep]
\item For every $v\in W$ and $c\in\mathfrak{C}_v$: if $\mathcal A$ contains the coordinate color $\vcoord{v,c}$, then put $c$ in $\mathfrak{I}_v(\mathcal A)$.
\item For every schema $e\in\mathcal{E}$, write $e=(u,v,w,\mathfrak{C}_e,\sigma,\tau,\pi)$ if $e$ is ternary and $e=(u,v,\mathfrak{C}_e,\sigma,\tau)$ if $e$ is binary, and let $c\in\mathfrak{C}_e$.
If $\mathcal A$ contains a color of internal track ($1\leq h\leq k+1$), update, sum,
or junction vertices of schema $e$ at coordinate $c$, then put $c$ in $\mathfrak{I}_e(\mathcal A)$, and put $\sigma(c)$ in $\mathfrak{I}_u(\mathcal A)$ as well as $\tau(c)$ in $\mathfrak{I}_v(\mathcal A)$.
For a ternary schema, we also put $\pi(c)$ in $\mathfrak{I}_w(\mathcal A)$.
Mask color classes add no coordinates.
\end{itemize}
Write $\mathfrak{I}_v,\mathfrak{I}_e$ when $\mathcal A$ is fixed; each has size at most $|\mathcal A|$.
For $v\in W$, a variable $X_{v,a}$ is \emph{exposed} for $\mathcal A$ if
$\supp(a)\subseteq\mathfrak{I}_v(\mathcal A)$.
For $e\in\mathcal{E}$, an equation $h$ of schema $e$ at an allowed address $a$ is \emph{exposed}
if $\supp(a)\subseteq\mathfrak{I}_e(\mathcal A)$.
All variables occurring in $h$ are then exposed as well.
We write $\Var(\CA)$ and $\Eqs(\CA)$ for the variables and equations exposed for $\CA$, respectively.
\end{definition}

We start by bounding the number of exposed equations and variables.

\begin{lemma}[Exposure]\label{lem:exposed-variables}
Let $\mathcal A$ be a set of colors.
\begin{enumerate}[label=(\roman*)]
  \item\label{item:geometry-1} If $|\mathcal A|\leq k+1$, then $\Var(\mathcal A)$ contains at most one variable per location,
and we have $|\Var(\mathcal A)|\leq4$ and $|\Eqs(\mathcal A)|\leq1$.
  \item\label{item:geometry-2} If $|\mathcal A|\leq k$, then $|h\cap \Var(\mathcal A)|\leq1$ for every equation $h$ newly exposed by adding one color $A$ to $\mathcal A$, i.e., for every $h\notin\Eqs(\mathcal A)$ with $h\in\Eqs(\mathcal A\cup\{A\})$.
\end{enumerate}
\end{lemma}
\begin{proof}
Lemma~\ref{lem:checksum} gives at most one exposed variable per location.
Each requires $k$ coordinates, while a color class contributes to at most
three location sets, so there are at most $3(k+1)/k\leq4$ exposed
variables. An exposed equation requires $k$ color classes internal to its
schema. Since $2k>k+1$, only one schema can contain an exposed equation;
Lemma~\ref{lem:checksum} gives at most one equation $h$ within that schema.

Suppose two variables of an equation $h$ in schema $e$ were exposed for
$\mathcal A$ with $|\mathcal A|\leq k$. Every selected color would
have to contribute a coordinate to both argument locations.
Since distinct schemas share at most one location, every such color
must be internal to $e$. Their coordinates therefore already cover
the equation's address support, so the equation was already exposed.
\end{proof}

Throughout the game, \Duplicator{} maintains an assignment $\alpha\colon \Var(\CA) \to \F$ that satisfies all exposed equations.
Additionally, \Duplicator{} also maintains a \emph{seed description realizing $\alpha$} which is used to determine the bijection that \Duplicator{} plays next.
Recall that $K_0$ denotes the set of initial facts for the parity system defined by $\CI$.

\begin{definition}[Seed description]\label{def:seed-description}
Let $|\mathcal A|\leq k+1$ be a set of colors, and let $\alpha\colon \Var(\CA) \to \F$ be an assignment that is consistent with $K_0$.
A \emph{seed description for $\mathcal A$ realizing $\alpha$}
consists of partial seeds $\seedterm{z_v}\in\F^{\mathfrak{I}_v}$ for all $v \in W$ satisfying
\[
\begin{aligned}
 a\cdot \seedterm{z_v}&=\alpha(X_{v,a})
 &&\text{for all }X_{v,a} \in \Var(\CA),\\
 x\cdot \seedterm{z_v}&=0
 &&\text{for all block-even }x\in C\text{ with } \supp(x) \subseteq \mathfrak{I}_v.
\end{aligned}
\]
For initialized locations $v \in W$ (i.e., $\iota(v) \in \{0,1\}$), it holds that $\seedterm{z_v(c)} = \iota(v)$ for all $c = (1,b) \in \mathfrak{I}_v$, and $\seedterm{z_v(c)} = 0$ for all $c = (i,b) \in \mathfrak{I}_v$ with $i \in \{2,\dots,k\}$ (see also Example~\ref{ex:init-lift}).

For each schema $e \in \CE$, the description also specifies masks
$\maskterm{x_{e,1},\ldots,x_{e,k+2}\in\operatorname{rowspan}(B_e)}$ with
\begin{equation}\label{eq:seed-mask-sum}
 \maskterm{\sum_{h=1}^{k+2}x_{e,h}(c)}
 =\seedterm{z_u(\sigma(c))}+\seedterm{z_v(\tau(c))}+\seedterm{z_w(\pi(c))}
 \quad \text{for all }c\in\mathfrak{I}_e,
\end{equation}
omitting the last summand for a binary schema.
\end{definition}

\label{proof:par:affine-classes}
Now, let $\CD = (\seedterm{(z_v)_{v \in W}},\maskterm{(x_{e,h})_{e \in \CE, 1 \leq h \leq k+2}})$ be a seed description for $\mathcal A$ realizing $\alpha$.
For each schema $e \in \CE$, coordinate $c\in\mathfrak{I}_e$, and $1\leq h\leq k+2$, define
the \emph{track bits}
\[
 \trackterm{t_{e,0}(c)}\coloneqq
 \begin{cases}
 \seedterm{z_u(\sigma(c))},&\text{binary},\\
 \seedterm{z_u(\sigma(c))}+\seedterm{z_v(\tau(c))},&\text{ternary},
 \end{cases}
 \qquad
 \trackterm{t_{e,h}(c)} \coloneqq \trackterm{t_{e,0}(c)}+\maskterm{\sum_{i=1}^h x_{e,i}(c)}.
\]
The mask-sum condition~\eqref{eq:seed-mask-sum} ensures that
\[
 \trackterm{t_{e,k+2}(c)} = 
 \begin{cases}
 \seedterm{z_v(\tau(c))},&\text{binary},\\
 \seedterm{z_w(\pi(c))},&\text{ternary}.
 \end{cases}
\]
Let us write $V_\CA(G_0)$ and $V_\CA(G_1)$ for the set of vertices appearing in a color class from $\CA$ in the graphs $G_0$ and $G_1$, respectively.
Using the track bits, we can define a bijection $f_{\CA,\CD}\colon V_\CA(G_0) \to V_\CA(G_1)$ via
\begin{equation}\label{eq:duplicator-bijection}
\begin{gathered}
\begin{array}{@{}l@{\qquad}l@{}}
 \spebble{\vcoord{v,c}[s]} &
 \spebble{\vmask{e,h}[x]}\\[3pt]
 \dpebble{\vcoord{v,c}[s+\seedterm{z_v(c)}]} &
 \dpebble{\vmask{e,h}[x+x_{e,h}]}
\end{array}\\[10pt]
\begin{array}{@{}l@{\qquad}l@{}}
 \spebble{\vtrack{e,h,c}[s]} &
 \spebble{\vupdate{e,h,c}[s,t]}\\[3pt]
 \dpebble{\vtrack{e,h,c}[s+\trackterm{t_{e,h}(c)}]} &
 \dpebble{\vupdate{e,h,c}[s+\trackterm{t_{e,h-1}(c)},\,t+\trackterm{t_{e,h}(c)}]}
\end{array}\\[10pt]
\begin{array}{@{}l@{\qquad}l@{}}
 \spebble{\vsum{e,c}[s]} &
 \spebble{\vjunc{e,c}[s,t,s+t]}\\[3pt]
 \dpebble{\vsum{e,c}[s+\trackterm{t_{e,0}(c)}]} &
 \dpebble{\vjunc{e,c}[s+\seedterm{z_u(\sigma(c))},\,t+\seedterm{z_v(\tau(c))},\,s+t+\trackterm{t_{e,0}(c)}]}
\end{array}
\end{gathered}
\end{equation}
where $s,t \in \F$, and $\maskterm{x\in\operatorname{rowspan}(B_e)}$.\footnote{Observe that \eqref{eq:duplicator-bijection} may specify correspondences that are not relevant for the definition of $f_{\CA,\CD}$.
For example, $\CA$ may not contain a color of the form $\vmask{e,h}$; in this case the pairing $\spebble{\vmask{e,h}[x]} \leftrightarrow \dpebble{\vmask{e,h}[x+x_{e,h}]}$ can be ignored for the definition of $f_{\CA,\CD}$.}

Crucially, the bijection $f_{\CA,\CD}$ defines an isomorphism between the corresponding subgraphs.

\begin{lemma}\label{lem:class-maps}
The mapping $f_{\CA,\CD}$ is an isomorphism between the subgraphs induced by $V_\CA(G_0)$ and $V_\CA(G_1)$.
\end{lemma}
\begin{proof}
Each map is a translation bijection, with the prescribed seeds matching
initialized singletons. Coordinate--junction and sum--junction edges
are preserved because their translations add as in the junction labels.
Track--update edges are preserved by the matching track translations,
including the endpoints by~\eqref{eq:seed-mask-sum}.
For update--mask edges, $s+t=\maskterm{x_c}$ is equivalent to
\[
 (s+\trackterm{t_{e,h-1}(c)})+(t+\trackterm{t_{e,h}(c)})
 =\maskterm{x_c+x_{e,h}(c)},
\]
since $\trackterm{t_{e,h-1}(c)}+\trackterm{t_{e,h}(c)}
=\maskterm{x_{e,h}(c)}$. Thus adjacency is preserved in both directions
for every possible pair of selected color classes.
\end{proof}

Now, fix $T\geq0$ with $K_T$ conflict-free.
With $r$ moves remaining, suppose $\CA$ is the current set of pebbled color classes; observe that $|\CA| \leq k+1$.
\Duplicator{} maintains a seed description $\CD$ realizing an assignment $\alpha\colon \Var(\CA) \to \F$ such that
\begin{enumerate}[label=(\alph*)]
  \item\label{item:invariant-duplicator-1} $\alpha$ satisfies all exposed equations in $\Eqs(\CA)$,
  \item\label{item:invariant-duplicator-2} $\alpha$ agrees with $K_r$, and
  \item\label{item:invariant-duplicator-3} $f_{\CA,\CD}$ agrees with all current pebble matches.
\end{enumerate}
Observe that Duplicator does not directly loose in such a situation by Lemma \ref{lem:class-maps}.

Initially, \Duplicator{} chooses empty seeds and zero masks as a seed description for the empty set of color classes.

\label{proof:par:seed-restriction}
When \Spoiler{} lifts a pebble pair, \Duplicator{} restricts her description
to the colors that remain pebbled. For every
$\mathcal A_0\subseteq\mathcal A$, this means restricting each seed to
$\mathfrak{I}_v(\mathcal A_0)$ and keeping the masks.
Observe that the restricted seed description still realizes the restriction $\alpha|_{\Var(\CA_0)}$, and properties \ref{item:invariant-duplicator-1}--\ref{item:invariant-duplicator-3} remain satsified with respect to $\CA_0$.

\subsubsection{Responding to the announced color}\label{sec:dup-response}
Next, we describe how to update the seed description when \Spoiler{} announces the next color.
Let $\mathcal A$ be the retained colors (previously $\CA_0$), with $|\mathcal A|\leq k$, and let $A$ be the announced color.
Write $\mathcal A'\coloneqq \mathcal A\cup\{A\}$ and
$\mathfrak{I}_v\coloneqq\mathfrak{I}_v(\mathcal A)$,
$\mathfrak{I}'_v\coloneqq\mathfrak{I}_v(\mathcal A')$, and analogously for schemas.
Let $\CD$ be the ``old'' seed description realizing $\alpha\colon \Var(\CA) \to \F$, which agrees with
$K_r$ (see \ref{item:invariant-duplicator-2}), where $r\geq1$ and $K_r$ is conflict-free.

In the following, we construct a seed description $\CD'$ realizing some assignment $\alpha'\colon \Var(\CA') \to \F$ that agrees with $K_{r-1}$, and satisfies \ref{item:invariant-duplicator-1} and \ref{item:invariant-duplicator-3}.
\Duplicator{} then announces the restriction of $f_{\CA',\CD'}$ to the color class $A$, which preserves the invariant after the next pebble pair is placed.

We start by constructing the ``new'' assignment $\alpha'\colon \Var(\CA') \to \F$, which is achieved by the next lemma.

\begin{lemma}[Extending exposed values]\label{lem:extend-exposed-values}
Let $\mathcal A'=\mathcal A\cup\{A\}$ with $|\mathcal A|\leq k$,
and let $r\geq1$ with $K_r$ conflict-free.
Every assignment $\alpha\colon \Var(\CA)\to\F$ that satisfies every equation
in $\Eqs(\CA)$ and agrees with $K_r$ extends to an assignment
$\alpha'\colon \Var(\CA')\to\F$ satisfying every equation in $\Eqs(\CA')$
and agreeing with $K_{r-1}$.
\end{lemma}
\begin{proof}
Set $\alpha'(X) \coloneqq \alpha(X)$ for each $X\in\Var(\CA)$ and
$\alpha'(X) \coloneqq b$ for each $(X,b)\in K_{r-1}$ with $X\in\Var(\CA')$.
These prescriptions are compatible because $K_r$ is conflict-free,
$K_{r-1}\subseteq K_r$, and $\alpha$ agrees with $K_r$.
They already satisfy every equation in $\Eqs(\CA)$.

By Lemma~\ref{lem:exposed-variables}, at most one equation is newly
exposed. Suppose $h$ is such an equation. If $h$ has an unassigned
variable, choose one such variable and set any other unassigned variables
in $h$ arbitrarily. The value of the chosen variable is then determined
by $h$. Otherwise all but at most one of the variables in $h$ are
prescribed in $K_{r-1}$, since at most one belongs to $\Var(\CA)$ (see Lemma~\ref{lem:exposed-variables}).
Choose $X\in h$ to be that exception if it exists, and choose any
$X\in h$ otherwise. Unit propagation along $h$ from the facts for the
other variables in $K_{r-1}$ prescribes the required value of $X$ in
$K_r$. The value already assigned to $X$ agrees with $K_r$, so $h$ is
satisfied. In all cases, assign arbitrary values to any variables still
unassigned.
\end{proof}

We fix an assignment $\alpha'\colon \Var(\CA')\to\F$ according to Lemma~\ref{lem:extend-exposed-values}.
This already ensures \ref{item:invariant-duplicator-1} and \ref{item:invariant-duplicator-2} (with $r-1$ instead of $r$) are satisfied.
Observe that $K_0\subseteq K_{r-1}$, so $\alpha'$ also agrees with $K_0$.
The construction of $\CD'$ below applies to every extension $\alpha'$ of $\alpha$ that agrees
with $K_0$ and satisfies every equation in $\Eqs(\CA')$. In each case
the new seeds extend the old seeds and the resulting map satisfies
\[
 (f_{\CA',\CD'})\big|_{V_\CA(G_0)} = f_{\CA,\CD},
\]
which preserves the matches between all currently placed pebble pairs.
To describe $\CD'$, we distinguish according to the type of the color class $A$ announced by \Spoiler{}.

\paragraph{A mask color class.}
Suppose $A=\vmask{e,h}$. The coordinate sets are the same for $\CA$
and $\CA'$, so $\alpha'=\alpha$. We set $\CD' \coloneqq \CD$.

\paragraph{A coordinate color class.}
Suppose $A=\vcoord{v,c}$. Then
$\mathfrak I'_v=\mathfrak I_v\cup\{c\}$, and all other coordinate
sets are the same for $\CA$ and $\CA'$.

If $v$ is uninitialized, use Lemma~\ref{proof:lem:boundary}
to extend $\seedterm{z_v}$ to $\seedterm{z'_v}$ with the prescribed
value $\alpha'(X_{v,a})$ on the unique exposed address $a$ at $v$,
if there is one (see Lemma~\ref{lem:exposed-variables}).
If $v$ is initialized, set $\seedterm{z'_v(c)} \coloneqq \iota(v)$ for all $c = (1,b) \in \mathfrak{I}'_v$, and $\seedterm{z'_v(c)} \coloneqq 0$ for all $c = (i,b) \in \mathfrak{I}'_v$ with $i \in \{2,\dots,k\}$ (see also Example~\ref{ex:init-lift}).
Observe that $\seedterm{z'_v}$ extends $\seedterm{z_v}$.
This gives the value prescribed by $K_0$ on every exposed address.

Keep all other seeds and all masks.
Observe that \eqref{eq:seed-mask-sum} remains valid, since all relevant bits remain unchanged.
The formulas in \eqref{eq:duplicator-bijection} for colors in $\CA$ also use only the
old seed bits and masks, so $f_{\CA',\CD'}$ extends $f_{\CA,\CD}$.

\paragraph{An internal color class.}
Suppose that for some schema $e\in\CE$ and coordinate $c\in\mathfrak{C}_e$,
\[
 A\in\{\vtrack{e,h,c}: h\in[k+1]\}
    \cup\{\vupdate{e,h,c}: h\in[k+2]\}
    \cup\{\vsum{e,c},\vjunc{e,c}\},
\]
where the last set is included only for ternary schemas.
If $c\in\mathfrak I_e$, then all coordinate sets are the same for $\CA$ and $\CA'$, and so $\alpha'=\alpha$
We set $\CD' \coloneqq \CD$.

So suppose $c\notin\mathfrak I_e$. The schema coordinate set
$\mathfrak I'_e=\mathfrak I_e\cup\{c\}$ grows, and the coordinate set
at each argument location gains at most one coordinate. At each argument
location, extend the seed as in the coordinate case, using the prescribed
values from $\alpha'$. Keep all other seeds.
Overall, this provides the updated seets $\seedterm{z_v'} \in \F^{\mathfrak{I}_v'}$ for all $v \in W$.
The mask-sum conditions in \eqref{eq:seed-mask-sum} for the other schemas use the old seed bits and
remain satisfied with the old masks. We adjust the mask for $e$ to satisfy
\eqref{eq:seed-mask-sum} on $\mathfrak I'_e$.

\emph{Correct the mask sum.}
For a ternary schema
$e=(u,v,w,\mathfrak{C}_e,\sigma,\tau,\pi)$, define
\[
 \seedterm{b'_e(c')}=\seedterm{z'_u(\sigma(c'))}+\seedterm{z'_v(\tau(c'))}+\seedterm{z'_w(\pi(c'))}
 \quad(c'\in\mathfrak{I}'_e),
 \qquad \maskterm{x_e}=\maskterm{\sum_{h=1}^{k+2}x_{e,h}}.
\]
For a binary schema, omit the last summand in $\seedterm{b'_e}$.
The argument coordinates corresponding to $\mathfrak{I}_e$ already
belong to the old location sets. Since the extended seeds preserve
their bits, the old mask-sum condition~\eqref{eq:seed-mask-sum} gives
$\seedterm{b'_e(c_0)}=\maskterm{x_e(c_0)}$ for every $c_0\in\mathfrak{I}_e$.
We claim that there is a mask $\maskterm{\gamma}$ such that
\[
 \maskterm{\gamma}\in\maskterm{\operatorname{rowspan}(B_e)},\qquad
 \maskterm{\gamma}|_{\mathfrak{I}_e}=0,\qquad
 \maskterm{\gamma(c)}=\seedterm{b'_e(c)}+\maskterm{x_e(c)}.
\]

To prove the claim, let $y\in\ker B_e$ be supported in
$\mathfrak{I}'_e$. By the definition of $B_e$, its extension by zero
is a codeword of $C$. If $y$ is block-even, then its images under
the argument permutations are block-even codewords supported in
the corresponding sets $\mathfrak{I}'_v$. The seed conditions give
\[
 y\cdot \seedterm{b'_e}=(\sigma y)\cdot \seedterm{z'_u}
             +(\tau y)\cdot \seedterm{z'_v}+(\pi y)\cdot \seedterm{z'_w}=0,
\]
again omitting the last term for a binary schema.
If $y$ is block-odd, then $|\mathfrak{I}'_e|\leq k+1$ implies
that $y$ is an address $a\in\Sigma$. Its equation belongs to
$\Eqs(\CA')$, so the seed values and the hypothesis on $\alpha'$ give
\[
 a\cdot \seedterm{b'_e}=\alpha'(X_{u,\sigma a})
             +\alpha'(X_{v,\tau a})+\alpha'(X_{w,\pi a})=0,
\]
with the same binary convention. Hence $\seedterm{b'_e}$ is orthogonal to every
kernel word supported in $\mathfrak{I}'_e$.
Applying row-space--kernel duality to the matrix obtained by
restricting $B_e$ to these columns, we obtain a mask
$\maskterm{\widehat{x}_e}\in\maskterm{\operatorname{rowspan}(B_e)}$ with
$\maskterm{\widehat{x}_e}|_{\mathfrak{I}'_e}=\seedterm{b'_e}$.
Then $\maskterm{\gamma}=\maskterm{\widehat{x}_e}+\maskterm{x_e}$ has the claimed properties.

\emph{Preserve the old maps.}
Choose $h_*\in[k+2]$ such that
$\vmask{e,h_*}\notin\CA$; such a stage exists because
$|\CA|\leq k$. Set
\[
 \maskterm{x'_{e,h_*}}=\maskterm{x_{e,h_*}}+\maskterm{\gamma},
 \qquad
 \maskterm{x'_{f,h}}=\maskterm{x_{f,h}}\quad\text{for }(f,h)\neq(e,h_*).
\]
The corrected sum agrees with $\seedterm{b'_e}$ on $\mathfrak{I}'_e$, and all
other mask-sum conditions remain valid. Together with the extended
seeds, these masks define $\CD'$ realizing $\alpha'$.

For every retained coordinate, sum, or junction color class, the seed bits
appearing in the bijections belong to the old
location sets and are unchanged. For a retained internal track or update
color class of $e$ at coordinate $c_0$, we have
$c_0\in\mathfrak{I}_e$. Since $\maskterm{\gamma(c_0)}=0$, every mask entry
at $c_0$, and therefore every track bit $\trackterm{t_{e,h}(c_0)}$ used by its
map, is unchanged. Color classes internal to other schemas use unchanged
seed bits and masks. Finally, every retained mask color class has the
same translation as before, since the only modified mask belongs
to a color class outside $\CA$. Thus the bijections induced by $\CD$
and $\CD'$ agree on every color in $\CA$, so $f_{\CA',\CD'}$ extends
$f_{\CA,\CD}$.

\subsubsection{Completing proofs}\label{sec:dup-correctness}

Following the strategy outlined above, we obtain the theorem below.

\begin{theorem}\label{thm:duplicator-survival}
\laxarchive{RowSpaceCompiler}
Let $T\geq0$ be an integer. If $K_T$ is conflict-free, then \Duplicator{}
has a strategy in the bijective pebble game with $k+1$ pebble pairs on
$(G_0,G_1)$ to survive for the first $T$ moves.
\end{theorem}
\begin{proof}
The corresponding color classes of $G_0$ and $G_1$ have equal sizes,
so by Lemma~\ref{lem:color-game} we may work in the color-first game.
We maintain the invariant of Section~\ref{sec:dup-description} with
$r$ moves remaining. Initially $r=T$ and no color is pebbled. The
empty assignment, empty partial seeds, and zero masks satisfy the invariant.

Suppose the invariant holds with $r\geq1$ moves remaining. After
\Spoiler{} lifts a pebble pair, let $\CA$ be the set of retained colors
and let $\CD$ and $\alpha$ be the restricted seed description and
assignment. The restriction in Section~\ref{sec:dup-description}
preserves the invariant for the retained pairs. In particular, $\alpha$
satisfies $\Eqs(\CA)$ and agrees with $K_r$. The set $K_r$ is
conflict-free because $K_r\subseteq K_T$. Since $|\CA|\leq k$,
Lemma~\ref{lem:extend-exposed-values}
extends $\alpha$ to an assignment $\alpha'$ on $\Var(\CA')$, where
$\CA'=\CA\cup\{A\}$ for the announced color $A$. This assignment
satisfies $\Eqs(\CA')$ and agrees with $K_{r-1}$, hence with $K_0$.
The construction in Section~\ref{sec:dup-response} gives a seed
description $\CD'$ for $\CA'$ realizing $\alpha'$ such that
$f_{\CA',\CD'}$ extends $f_{\CA,\CD}$.

\Duplicator{} announces the restriction of $f_{\CA',\CD'}$ to
$V_{\{A\}}(G_0)$. Whichever vertex \Spoiler{} chooses in color $A$,
the new pair agrees with $f_{\CA',\CD'}$. The retained pairs also
agree with this map by the extension property. Lemma~\ref{lem:class-maps}
therefore implies that the pebbled pairs form a partial isomorphism.
The pebbled colors are now exactly $\CA'$, so $\CD'$ and $\alpha'$
establish the invariant with $r-1$ moves remaining. Induction gives
survival for all $T$ moves.
\end{proof}

\begin{proof}[Proof of Theorem~\ref{thm:compiler}]
Theorem~\ref{thm:spoiler-win} gives \Spoiler{}'s bound.
If $\tau<\infty$, apply Theorem~\ref{thm:duplicator-survival} with
$T=\tau-1$.
If no conflict occurs, it applies to every finite $T$; since the input graphs are finite, we obtain that \Duplicator{} wins the game.
\end{proof}

\subsection{Round Lower Bounds via a Simple Counter}
\label{sec:round-lower-bounds}

Combining Theorem~\ref{thm:compiler} with the construction presented in Section~\ref{sec:implicit-counter}, we directly obtain a proof of Theorem~\ref{thm:main-round-number}.

\mainroundlowerbound*

\begin{proof}
Fix $k\geq3$.
For every $\ell\geq1$, let $G_0^{(\ell)}$ and $G_1^{(\ell)}$ denote the graphs obtained from Theorem~\ref{thm:compiler} applied to the implicit parity system $\CI_{\mathrm{ctr}}^{k,\ell}$ constructed in Section~\ref{sec:implicit-counter}.
Let $n_\ell$ denote he number of vertices of $G_0^{(\ell)}$ (observe that $G_1^{(\ell)}$ has the same number of vertices).
By Lemma~\ref{lem:counter-resources} and \eqref{eq:size} we conclude that $n_\ell = O_k(2^\ell)$.

Moreover, by Lemma~\ref{lem:counter}, the first conflict time is
\[
 \tau_\ell\coloneqq\tau(\CI_{\mathrm{ctr}}^{k,\ell}) = 3\cdot2^{(k-1)\ell-1} = \Omega_k(n_\ell^{k-1}).
\]
Theorem~\ref{thm:compiler} implies that \Duplicator{} survives $\tau_\ell-1$ moves of the bijective $(k+1)$-pebble game on $(G_0^{(\ell)},G_1^{(\ell)})$, whereas \Spoiler{} wins in $O_k(\tau_\ell+1)$ moves.
In particular, $k$-WL eventually distinguishes the two graphs, but only after $\Omega_k(n_\ell^{k-1})$ many rounds.

To complete the theorem, we observe that $n_\ell \to \infty$ as $\ell \to \infty$, i.e., for every $n_0\in\mathbb{N}$ there is some $\ell \geq 1$ such that $n_\ell \geq n_0$.
Taking $n = n_\ell$ and $G_\varepsilon=G_\varepsilon^{(\ell)}$ for $\varepsilon\in\F$ proves the theorem.
\end{proof}

\section{The matrix construction}\label{sec:matrix-construction}
We give a second implementation of the graph compiler, i.e., we describe a second construction to turn an implicit parity system $\CI$ into a pair of graphs $\widetilde{G}_0$ and $\widetilde{G}_1$.
The construction is similar to the one presented in Section~\ref{sec:graph-compiler}, but the key difference is that it does not need a vertex $\textcolor{maskpurple}{\vmask{e,h}[x]}$ for every $\maskterm{x\in\operatorname{rowspan}(B_e)}$.
Instead, we represent the coefficients of a sum of check rows by individual bits.
As a result, the graph size only grows polynomially in $k$ (instead of exponentially in $k$ for the row construction).
Additionally, the resulting graphs have color classes of size at most four and a linear number of edges.

Since the construction and analysis is largely similar to Section~\ref{sec:graph-compiler}, we only focus on the differences and omit repeated arguments.

\subsection{Changes to the graph construction}
As before, we fix $k \geq 3$ and $\ell \geq$.
Also, fix an implicit parity system $\CI = (W,\mathfrak{C},(\mathfrak{C}_v)_{v\in W},\CE,\iota)$ with coordinate set $\mathfrak{C}=[k]\times\F^\ell$.
We set
\[R \coloneqq 6(k+1)+1.\]
For a schema $e \in \CE$, recall the definition of $B_e$ (see \eqref{eq:schema-code}).
Write
\[
 B_e=\begin{pmatrix}\beta_{e,1}\\\vdots\\\beta_{e,m_e}\end{pmatrix},
 \qquad
 \Lambda \coloneqq 1+\max\bigl(\{0\}\cup\{m_e:e\in\CE\}\bigr),
\]
and $\operatorname{nnz}(B_e)$ for the number of nonzero entries of $B_e$.
In other words, $\beta_{e,j}$ denotes the $j$-th row of $B_e$, where $m_e$ denotes the number of rows in $B_e$ (recall that all zero-rows are deleted in $B_e$).
We have $m_e \leq k-1+\ell$ for every $e \in \CE$ (see Fact~\ref{fact:check-matrix}), and hence $\Lambda\leq k+\ell$.

We denote the constructed pair of graphs by $\widetilde G_0,\widetilde G_1$.
We keep the coordinate color classes, their initialization by singletons, and the sum
and junction color classes of
items~\ref{item:graph-boundary} and~\ref{item:graph-junctions} in
Section~\ref{subsec:graph-construction}.
We replace
items~\ref{item:graph-tracks} and~\ref{item:graph-generators} by the
following strip for each schema $e \in \CE$.
\begin{enumerate}[label = (\Alph*$'$)]
\setcounter{enumi}{2}
\item
There are $R$ repetitions, each processing rows $1,\ldots,m_e$ in
that order. At coordinate $c\in\mathfrak C_e$, we use track vertices
$\vtrack{e,h,j,c}[s]$ for every $1\leq h\leq R$, $0\leq j\leq m_e$,
and $s\in\F$. We identify endpoints for consecutive repetitions, i.e.,
\[
 \vtrack{e,h,0,c}[s]=\vtrack{e,h-1,m_e,c}[s]
\]
for all $1 < h \leq R$.
The initial and final vertices have the same endpoint interpretation
as in Section~\ref{sec:graph-compiler}:
\[
\begin{aligned}
 \vtrack{e,1,0,c}[s]&=
 \begin{cases}
 \vcoord{u,\sigma(c)}[s]&\text{if }e\text{ is binary},\\
 \textcolor{countorange}{\vsum{e,c}[s]}&\text{if }e\text{ is ternary},
 \end{cases}\\
 \vtrack{e,R,m_e,c}[s]&=
 \begin{cases}
 \vcoord{v,\tau(c)}[s]&\text{if }e\text{ is binary},\\
 \vcoord{w,\pi(c)}[s]&\text{if }e\text{ is ternary}.
 \end{cases}
\end{aligned}
\]
If $\beta_{e,j}(c)=0$, we identify
$\vtrack{e,h,j-1,c}[s]$ and $\vtrack{e,h,j,c}[s]$. Each remaining
internal track color class is a pair. Distinct resulting color classes have
distinct colors; a color class identified with an endpoint keeps that
endpoint's color and its prescribed vertices.

\item
For every $1\leq h\leq R$ and $1\leq j\leq m_e$, introduce a coefficient pair
$\{\vcoef{e,h,j}[b]:b\in\F\}$. For each nonzero entry
$\beta_{e,j}(c)=1$, introduce the four-vertex update color class
\[
 \textcolor{countorange}{\{\vupdate{e,h,j,c}[s,t,b]:s,t,b\in\F,\ s+t+b=0\}}.
\]
The vertex $\textcolor{countorange}{\vupdate{e,h,j,c}[s,t,b]}$ is adjacent to
\[
 \vtrack{e,h,j-1,c}[s],\qquad
 \vtrack{e,h,j,c}[t],\qquad
 \vcoef{e,h,j}[b],
\]
whenever the indicated vertex is present. The two track color classes here
are distinct, since a nonzero entry separates them. All coefficient
and update color classes have fresh colors. There are no further edges.
\end{enumerate}

Roughly speaking, the last item encodes the homogeneous equation
$s+t+b=0$. A translation of coefficient pair $(e,h,j)$ by a bit
$\lambda_{e,h,j}$ changes the track seed by
$\lambda_{e,h,j}\beta_{e,j}$ across that row. A full repetition
therefore adds a mask from $\operatorname{rowspan}(B_e)$, as did one
stage in Section~\ref{sec:graph-compiler}, but no color class lists all masks.

\begin{figure}
\centering
\resizebox{\linewidth}{!}{%
\begin{tikzpicture}[x=1cm,y=1cm,font=\footnotesize,
 mat coordinate/.style={circle,draw=none,fill=countgreen,text=white,
   inner sep=0pt,outer sep=0pt,minimum size=3.5mm,font=\scriptsize},
 mat track/.style={mat coordinate,fill=countorange},
 mat update/.style={circle,draw=none,fill=countorange,text=white,
   inner sep=0pt,outer sep=0pt,minimum size=5mm,font=\scriptsize},
 mat coefficient/.style={mat coordinate,fill=maskpurple},
 mat edge/.style={draw=black,line width=0.8pt},
 mat schematic/.style={draw=black!40,dashed,line width=0.8pt}]

\begin{scope}[on background layer]
 \draw[draw=countorange!50,fill=countorange!2,rounded corners=4pt]
   (-3.75,-13.6) rectangle (1.95,1.05);
 \foreach \x in {2.75,3.35,3.95,4.55} {
  \draw[draw=countorange!45,fill=countorange!2,rounded corners=3pt]
    (\x-.18,-13.6) rectangle (\x+.18,1.05);
 }
\end{scope}
\node[text=countorange] at (-.9,1.55) {repetition $h=1$, row $j=1$};
\node[text=countorange,rotate=90] at (2.75,1.55) {$j=2$};
\node[text=countorange,rotate=90] at (3.35,1.55) {$j=3$};
\node[text=countorange] at (3.95,1.55) {$\cdots$};
\node[text=countorange,rotate=90] at (4.55,1.55) {$h=R$};
\node[text=countgreen] at (-5.35,2.15) {$\vcoord{u,c}[s]$};
\node[text=countorange] at (-1.4,2.15) {$\vupdate{e,1,1,c}[s,t,b]$};
\node[text=countorange] at (1.25,2.15) {$\vtrack{e,1,1,c}[t]$};
\node[text=countgreen] at (6,2.15) {$\vcoord{v,c}[t]$};

\foreach \r/\i/\a/\entry in {1/1/0/1,2/1/1/1,3/2/0/0,4/2/1/0,5/3/0/1,6/3/1/1} {
 \pgfmathsetmacro{\rowy}{-2*(\r-1)}
 \node[anchor=east,text=black!70] at (-6.05,\rowy)
   {$c_{\r}=(\i,\a)$};
 \begin{scope}[on background layer]
  \foreach \x in {-5.35,6} {
   \draw[draw=countgreen!55,fill=countgreen!7,rounded corners=4pt]
     (\x-.36,\rowy-.46) rectangle (\x+.36,\rowy+.46);
  }
 \end{scope}
 \foreach \bit/\offset in {0/.22,1/-.22} {
  \node[mat coordinate] (mat-u-\r-\bit) at (-5.35,\rowy+\offset) {$\bit$};
  \node[mat coordinate] (mat-v-\r-\bit) at (6,\rowy+\offset) {$\bit$};
 }
 \ifnum\entry=1\relax
  \begin{scope}[on background layer]
   \draw[draw=countorange!55,fill=countorange!9,rounded corners=4pt]
     (-3.23,\rowy-.96) rectangle (.53,\rowy+.96);
   \draw[draw=countorange!55,fill=countorange!9,rounded corners=4pt]
     (.89,\rowy-.46) rectangle (1.61,\rowy+.46);
  \end{scope}
  \foreach \bit/\offset in {0/.22,1/-.22} {
   \node[mat track] (mat-out-\r-\bit) at (1.25,\rowy+\offset) {$\bit$};
  }
  \foreach \x/\offset/\s/\t in {-2.85/.66/0/0,-1.85/.22/0/1,-.85/-.22/1/0,.15/-.66/1/1} {
   \pgfmathtruncatemacro{\b}{mod(\s+\t,2)}
   \node[mat update] (mat-upd-\r-\s\t) at (\x,\rowy+\offset) {$\s\t\b$};
  }
 \else
  \foreach \bit in {0,1} {
   \pgfnodealias{mat-out-\r-\bit}{mat-u-\r-\bit}
  }
  \node[align=center,fill=countorange!2,inner sep=3pt]
    at (-.9,\rowy)
    {$\beta_{e,1}(c_{\r})=0$\\[2pt]
     $\vtrack{e,1,1,c_{\r}}=\vcoord{u,c_{\r}}$};
 \fi
}

\begin{scope}[on background layer]
 \draw[draw=maskpurple!55,fill=maskpurple!7,rounded corners=4pt]
   (-2.1,-12.8) rectangle (.3,-11.7);
\end{scope}
\foreach \x/\bit in {-1.65/0,-.15/1} {
 \node[mat coefficient] (mat-coef-\bit) at (\x,-12.25) {$\bit$};
}
\node[text=maskpurple] at (-.9,-13.2) {$\vcoef{e,1,1}[b]$};

\begin{scope}[on background layer]
 \foreach \r in {1,2,5,6} {
  \foreach \s/\t in {0/0,0/1,1/0,1/1} {
   \draw[mat edge] (mat-u-\r-\s) -- (mat-upd-\r-\s\t);
   \draw[mat edge,preaction={draw=white,line width=1.8pt}]
     (mat-upd-\r-\s\t) -- (mat-out-\r-\t);
  }
 }
 \foreach \r in {1,...,6} {
  \foreach \bit in {0,1} {
   \draw[mat schematic] (mat-out-\r-\bit) -- (mat-v-\r-\bit);
  }
 }
 \foreach \s/\t in {0/0,0/1,1/0,1/1} {
  \pgfmathtruncatemacro{\b}{mod(\s+\t,2)}
  \draw[mat edge,preaction={draw=white,line width=1.8pt}]
    (mat-coef-\b) -- (mat-upd-6-\s\t);
 }
\end{scope}
\end{tikzpicture}%
}
\caption{Matrix construction for the full binary schema of
Figure~\ref{fig:binary-encoding}, with $k=3$, $\ell=1$, and $R=25$.
Only row $\beta_{e,1}=\mathtt{110011}$ of repetition $1$ is expanded.
Zero entries identify track and coordinate pairs; update labels satisfy
$s+t+b=0$. Coefficient edges are shown only at $c_6=(3,1)$.
Gray dashed lines indicate the remaining rows and repetitions.}
\label{fig:matrix-encoding}
\end{figure}
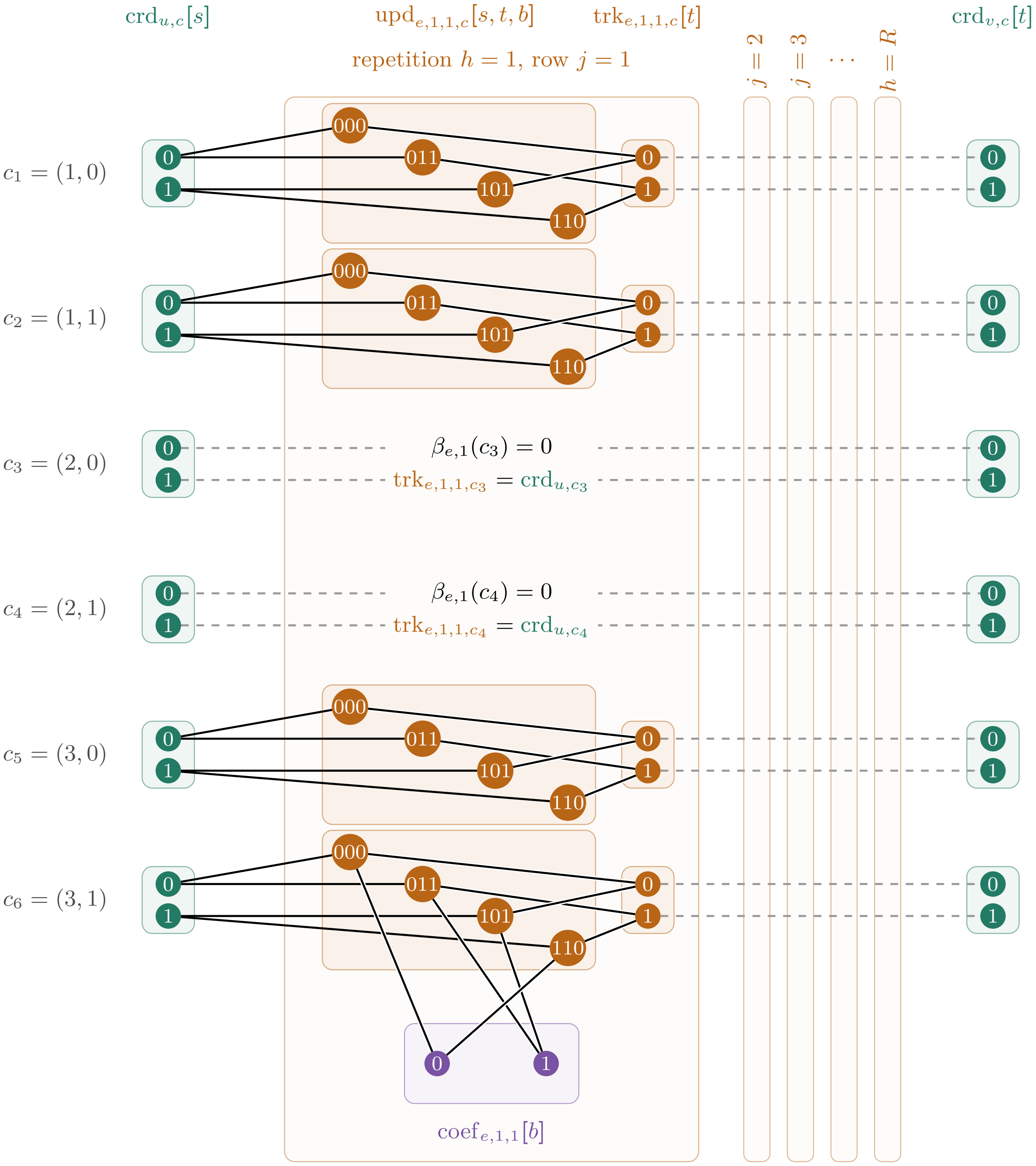

\begin{example}\label{matrix:ex:encoding}
Consider the full binary system of Example~\ref{ex:binary-encoding}, with
the same uninitialized locations $u,v$, coordinate order $c_1,\ldots,c_6$,
and check matrix $B_e$. Its rows are
\[
 \beta_{e,1}=\mathtt{110011},\qquad
 \beta_{e,2}=\mathtt{001111},\qquad
 \beta_{e,3}=\mathtt{010101}.
\]
Thus $m_e=3$ and $R=25$, and each repetition processes all three rows.
Figure~\ref{fig:matrix-encoding} expands row $1$ of repetition $1$.
Its four nonzero entries, at $c_1,c_2,c_5,c_6$, give four update color
classes, each containing the bit triples
$\mathtt{000},\mathtt{011},\mathtt{101},\mathtt{110}$.
These 16 update vertices share the coefficient pair
$\{\vcoef{e,1,1}[b]:b\in\F\}$.
At the two zero entries, no update vertices are introduced; instead,
\[
 \vtrack{e,1,1,c}[s]=\vcoord{u,c}[s]
 \qquad(c\in\{c_3,c_4\},\ s\in\F).
\]
\end{example}

\begin{lemma}\label{lem:matrix-size}
\laxarchive{MatrixCompiler}
Let 
\begin{equation}\label{matrix:eq:size-param}
 S  \coloneqq \sum_{v\in W}|\mathfrak C_v|
             +(k+1)\sum_{e\in\CE}\operatorname{nnz}(B_e).
\end{equation}
Then
\[\widetilde{N} \coloneqq |V(\widetilde G_0)| = |V(\widetilde G_1)| = O(S) \quad\quad\text{and}\quad\quad |E(\widetilde G_0)| = |E(\widetilde G_1)| \leq 3 \widetilde{N}.\]
Moreover, given an implicit parity system $\CI$, the graphs $\widetilde G_0$ and $\widetilde G_1$ can be constructed in
time $\widetilde O(\|\CI\|+S)$ on a deterministic multitape Turing machine.

\end{lemma}

For the computational part, we use the encoding of implicit parity systems decribed in Remark~\ref{rem:systemsize}.
Also, $\widetilde O$ suppresses a fixed power of $\log(\|\CI\|+S+2)$.

\begin{proof}
It can be easily verified that $|V(\widetilde G_0)| = |V(\widetilde G_1)|$ and $|E(\widetilde G_0)| = |E(\widetilde G_1)|$.
For a schema $e \in \CE$, there are $R \cdot m_e$ coefficient pairs and
$R \cdot \operatorname{nnz}(B_e)$ update color classes. Each nonzero entry
introduces at most one new track pair per repetition; zero entries
identify tracks. Since there are no zero rows or columns, we get  $m_e \leq \operatorname{nnz}(B_e)$ and $|\mathfrak C_e|\leq\operatorname{nnz}(B_e)$.
The sum and junction vertices are also covered by this bound.
Coordinate vertices contribute at most $2\sum_v|\mathfrak C_v|$ per graph.
Since $R=O(k+1)$, we conlcude that $\widetilde N=O(S)$.
Also, every edge is incident to an update or junction vertex, and these have degree at most three.
Hence, $|E(G_0)| \leq 3\widetilde N$.

It remains to prove that both graphs can be computed efficiently.
First observe that $\|\CI\| \geq k2^\ell$ (assuming $W \neq \emptyset$) which implies that $\log \|\CI\| \geq \ell+\log k$.
Also note that each coordinate $c = (i,b) \in \mathfrak{C} = [k] \times \F^\ell$ can be written using $O(\ell + \log k) = O(\log \|\CI\|)$ bits.
Hence, in time $\widetilde O(\|\CI\|+S)$, we can first list all tuples $(v,c)$ for $v \in W$ and $c \in \mathfrak{C}_v$, and all tuples $(e,c)$ for $e \in \CE$ and  $c\in\mathfrak C_e$ (here, we can identify $e$ with its location set).

Next, for every $e \in \CE$, we generate the list non-zero matrix entries of $B_e$.
For a column $c=(i,b)\in\mathfrak C_e$, its block-parity entries are
in row $i$ if $i<k$, and in every block-parity row if $i=k$.
Its checksum entries correspond to the set bits of $b$.
This lists the nonzero entries of all restricted matrices in time
$\widetilde O(\|\CI\|+\sum_e\operatorname{nnz}(B_e))$.
Sorting the entries by schema and original row index identifies the
nonzero rows and numbers them consecutively in their original order,
thereby implementing the deletion of zero rows.

To obtain the strip vertices, sort the entries of each column by row
index and repeat this ordered list $R$ times. Between successive
nonzero entries, all track symbols are identified, so we introduce
only one track color class for each such interval. The first and
last intervals use the prescribed endpoint classes.
Each nonzero entry in each repetition introduces one update class;
each retained row in each repetition introduces one coefficient pair.

The argument permutations of a schema $e \in \CE$ are given by block permutations and
translation vectors, rather than full tables on $\mathfrak C$.
For each argument of each schema and each $c=(i,b)\in\mathfrak C_e$,
retrieve its block data $(f(i),\delta_i)$ by sorting and merging
records with the same schema, argument, and block index.
The image $(f(i),b+\delta_i)$ is then computed in
$O(\ell+\log k)$ time. There are at most
$3\sum_e|\mathfrak C_e|=O(S)$ such images.
They determine the coordinate endpoints of the strips and the
neighbors of the junction vertices.
\end{proof}

For the matrix construction, we obtain the following variant of Theorem~\ref{thm:compiler}.

\begin{theorem}\label{thm:compiler-matrix}
\laxarchive{MatrixCompiler}
Let $k\geq3$ and $\ell\geq1$.
Let $\CI = (W,\mathfrak{C},(\mathfrak{C}_v)_{v\in W},\CE,\iota)$ be an implicit parity system with coordinate set $\mathfrak{C}=[k]\times\F^\ell$, and let $\tau \coloneqq \tau(\CI)$.
Let $\widetilde G_0$ and $\widetilde G_1$ be the graphs constructed from the system as above. Then the following hold:
\begin{enumerate}[label = (\Roman*)]
  \item\label{item:compiler-matrix-spoiler} If $\tau<\infty$, then \Spoiler{} wins the bijective pebble game on $(\widetilde G_0,\widetilde G_1)$ with $k+1$ pebbles in $O_k(\Lambda(\tau+1))$ rounds.
  \item\label{item:compiler-matrix-duplicator} \Duplicator{} survives the bijective pebble game on $(\widetilde G_0,\widetilde G_1)$ with $k+1$ pebbles for $\tau-1$ rounds, or indefinitely if $\tau=\infty$.
\end{enumerate}
\end{theorem}

The remainder of this section is devoted to the proof of Theorem~\ref{thm:compiler-matrix}

\subsection{Changes to \Spoiler{}'s strategy}
We first focus on Theorem~\ref{thm:compiler-matrix}\ref{item:compiler-matrix-spoiler}.
Recall the definition of observed values from Definition~\ref{def:observed-value} which remains unchanged for the matrix construction.
For \Spoiler{}'s strategy, the key is to replace Lemma~\ref{proof:lem:rowspace-transport} by the following lemma, which sweeps one check row, rather than one whole mask.

\begin{lemma}[Sweeping one check row]\label{matrix:lem:transport}
In the gadget of a schema $e\in\mathcal E$, fix an address
$a\in\Sigma$ supported in $\mathfrak C_e$, a repetition $1\leq h\leq R$,
and a row $1\leq j\leq m_e$.
Suppose that $k$ pebble pairs match
\[
 \spebble{\vtrack{e,h,j-1,c}[0]}
 \leftrightarrow
 \dpebble{\vtrack{e,h,j-1,c}[\trackterm{b_c}]}
 \quad\text{for every }c\in\supp(a),
\]
so the observed value is $\sum_{c\in\supp(a)}\trackterm{b_c}$.
With one additional pebble pair and $O(k)$ moves, \Spoiler{} can
either win or reach a game state matching
\[
 \spebble{\vtrack{e,h,j,c}[0]}
 \leftrightarrow
 \dpebble{\vtrack{e,h,j,c}[\trackterm{t_c}]}
 \quad\text{for every }c\in\supp(a),
\]
such that the observed value
$\sum_{c\in\supp(a)}\trackterm{t_c}
 =\sum_{c\in\supp(a)}\trackterm{b_c}$ is preserved.
The same statement holds with the row indices $j-1$ and $j$ interchanged.
\end{lemma}
\begin{proof}
Suppose the vertices held by \Spoiler{} are
$\spebble{\vtrack{e,h,j-1,c}[0]}$, for $c\in\supp(a)$,
and their images have labels $\trackterm{b_c}$.
Let $\mathfrak S=\supp(a)\cap\supp(\beta_{e,j})$.
For $c\in\supp(a)\setminus\mathfrak S$, the track color classes at
indices $(h,j-1)$ and $(h,j)$ are identical; keep these pebble pairs
and put $\trackterm{t_c}=\trackterm{b_c}$.
If $\mathfrak S=\emptyset$, this already gives the required game state.
Otherwise, \Spoiler{} performs three steps:
\begin{enumerate}
\item For each $c\in\mathfrak S$, pebble
$\spebble{\vupdate{e,h,j,c}[0,0,0]}$ before releasing
$\spebble{\vtrack{e,h,j-1,c}[0]}$.
Its image must be adjacent to
$\dpebble{\vtrack{e,h,j-1,c}[\trackterm{b_c}]}$, so \Duplicator{}
must choose
$\dpebble{\vupdate{e,h,j,c}[\trackterm{b_c},\trackterm{t_c},s_c]}$
for some $\trackterm{t_c},s_c\in\F$ with
$\trackterm{b_c}+\trackterm{t_c}=s_c$.
After these replacements, the held updates record the old and new bits.
\item Pebble $\spebble{\vcoef{e,h,j}[0]}$ with the spare pair.
Its image is $\dpebble{\vcoef{e,h,j}[s]}$ for some $s\in\F$.
Adjacency to all held updates forces $s_c=s$ for every
$c\in\mathfrak S$. Hence
\begin{equation}\label{matrix:eq:parity-transport}
 \sum_{c\in\supp(a)}\trackterm{b_c}
 +\sum_{c\in\supp(a)}\trackterm{t_c}
 =\sum_{c\in\mathfrak S}s
 =s\,(a\cdot\beta_{e,j})=0,
\end{equation}
since $B_ea=0$.
It follows that
$\sum_{c\in\supp(a)}\trackterm{b_c}
 =\sum_{c\in\supp(a)}\trackterm{t_c}$
(or \Spoiler{} wins immediately).
\item Release the pair on $\spebble{\vcoef{e,h,j}[0]}$ to obtain
a spare pair. For each $c\in\mathfrak S$, use it to pebble
$\spebble{\vtrack{e,h,j,c}[0]}$ while keeping
$\spebble{\vupdate{e,h,j,c}[0,0,0]}$ pebbled.
The update's image
$\dpebble{\vupdate{e,h,j,c}[\trackterm{b_c},\trackterm{t_c},s]}$
forces \Duplicator{} to choose its unique neighbor
$\dpebble{\vtrack{e,h,j,c}[\trackterm{t_c}]}$ in the track color class
at index $(h,j)$. Then release the update's pair, making it available
for the next coordinate $c\in\mathfrak S$.
\end{enumerate}

Every replacement uses just the spare pebble pair. A failed adjacency
check wins immediately; otherwise the selected parity is preserved.
All queried zero vertices exist in $\widetilde G_0$, including at
initialized endpoints. The same procedure works backwards through a
row, interchanging track indices $(h,j-1)$ and $(h,j)$ and the first
two update labels. Each of the three steps takes $O(k)$ rounds.
\end{proof}

An entire strip has $R \cdot m_e$ row steps, so the preceding lemma
transports an observed address value through it in $O_k(m_e+1)$
moves. Sum and junction color classes are unchanged. Thus
Lemma~\ref{proof:lem:rowspace-discrepancy} holds for the matrix pair
with cost $O_k(m_e+1)$ instead of $O(k^2)$.

\begin{proof}[Proof of Theorem~\ref{thm:compiler-matrix}\ref{item:compiler-matrix-spoiler}]
Suppose $\tau<\infty$ and
choose contradictory facts $X_{v,a}=0$ and $X_{v,a}=1$ in $K_\tau$.
As in the proof of Theorem~\ref{thm:spoiler-win}, \Spoiler{} first
pebbles the $k$ zero-labeled coordinate vertices on $\supp(a)$
and selects the fact that disagrees with their observed value.
The matrix version of Lemma~\ref{proof:lem:rowspace-discrepancy}
(which follows from Lemma~\ref{matrix:lem:transport}) moves
from a discrepant noninitial fact to a discrepant premise of an
inference deriving that fact. If the fact is first derived in round
$r\geq1$, we choose an inference whose premises belong to $K_{r-1}$.
Thus the first derivation round strictly decreases at each step,
and after at most $\tau$ steps either \Spoiler{} has won or the
discrepant fact is initial. In the latter case, the singleton
coordinate color classes force the observed value to equal the
initial value, so \Spoiler{} must also have won.
Each step uses at most $k+1$ pebble pairs and, for an inference in
schema $e$, costs $O_k(m_e+1)$ rounds. Since $m_e+1\leq\Lambda$,
the initial $k$ placements and at most $\tau$ steps take
$O_k(\Lambda(\tau+1))$ rounds.
\end{proof}

\subsection{Changes to \Duplicator{}'s strategy}
Next, we describe the changes to \Duplicator{}'s strategy.
As before, we use the color-first variant of the bijective pebble game (see Lemma~\ref{lem:color-game}) on $(\widetilde G_0,\widetilde G_1)$.

\subsubsection{The maintained invariant}\label{matrix:sec:dup-description}
A color is \emph{pebbled} if a vertex of that color carries a pebble.
Let $\CA$ be the set of pebbled colors. For a binary schema we write
$e=(u,v,\mathfrak C_e,\sigma,\tau)$, and for a ternary schema we write
$e=(u,v,w,\mathfrak C_e,\sigma,\tau,\pi)$.

\begin{definition}[Pebbled coordinates in the matrix construction]
\label{matrix:def:pebbled-coordinates}
For a set $\CA$ of colors of the matrix graphs, define
$\mathfrak I_v(\CA)\subseteq\mathfrak C_v$ for each $v\in W$ and
$\mathfrak I_e(\CA)\subseteq\mathfrak C_e$ for each $e\in\CE$ as the
smallest sets satisfying the following rules.
\begin{itemize}[nosep]
\item If $\vcoord{v,c}\in\CA$, include $c$ in $\mathfrak I_v(\CA)$.
\item For $e\in\CE$ and $c\in\mathfrak C_e$, suppose $\CA$ contains the
color of an internal track class represented by $\vtrack{e,h,j,c}$,
an update color $\vupdate{e,h,j,c}$ with $\beta_{e,j}(c)=1$, or,
for a ternary schema, one of the colors $\vsum{e,c},\vjunc{e,c}$.
Include $c$ in $\mathfrak I_e(\CA)$, $\sigma(c)$ in $\mathfrak I_u(\CA)$,
and $\tau(c)$ in $\mathfrak I_v(\CA)$. For a ternary schema, also
include $\pi(c)$ in $\mathfrak I_w(\CA)$.
\end{itemize}
An identified endpoint contributes according to its coordinate or sum
color. A coefficient color $\vcoef{e,h,j}$ adds no coordinates.

Write $\mathfrak I_v$ and $\mathfrak I_e$ when $\CA$ is fixed.
A variable $X_{v,a}$ is \emph{exposed} for $\CA$ if
$\supp(a)\subseteq\mathfrak I_v$. An equation of schema $e$ at an
allowed address $a$ is \emph{exposed} for $\CA$ if
$\supp(a)\subseteq\mathfrak I_e$. In that case every variable in the
equation is exposed. Write $\Var(\CA)$ and $\Eqs(\CA)$ for the exposed
variables and equations, respectively.
\end{definition}

Each color contributes at most one coordinate to one schema set and
at most one coordinate to each of at most three location sets. In
particular, each coordinate set has size at most $|\CA|$. The proofs
of Lemmas~\ref{lem:exposed-variables} and~\ref{lem:extend-exposed-values}
therefore apply to the matrix graphs. We use
Lemma~\ref{proof:lem:boundary} to extend the partial seeds on the
location sets.

\begin{definition}[Matrix seed description]\label{matrix:def:seed-description}
Let $\CA$ be a set of at most $k+1$ colors and let
$\alpha\colon\Var(\CA)\to\F$ agree with $K_0$. A \emph{matrix seed
description for $\CA$ realizing $\alpha$} is a tuple
\[
 \CD=\left(
   \seedterm{(z_v)_{v\in W}},
   \maskterm{(\lambda_{e,h,j})_{e\in\CE,\ h\in[R],\ j\in[m_e]}}
 \right)
\]
with partial seeds $\seedterm{z_v}\in\F^{\mathfrak I_v}$ satisfying
\[
\begin{aligned}
 a\cdot\seedterm{z_v}&=\alpha(X_{v,a})
 &&\text{for every }X_{v,a}\in\Var(\CA),\\
 y\cdot\seedterm{z_v}&=0
 &&\text{for every block-even }y\in C\text{ with }\supp(y)\subseteq\mathfrak I_v.
\end{aligned}
\]
At each initialized location $v$, with $\iota(v)\in\F$, the seed
at $c=(i,b)\in\mathfrak I_v$ has value $\iota(v)$ if $i=1$ and
value $0$ if $2\leq i\leq k$, as in Example~\ref{ex:init-lift}.

For each $e\in\CE$, $h\in[R]$, and $j\in[m_e]$, the coefficient
$\maskterm{\lambda_{e,h,j}}\in\F$ specifies a shift of the
corresponding coefficient pair. The mask of repetition $h$ is
\[
 \maskterm{x_{e,h}\coloneqq\sum_{j=1}^{m_e}\lambda_{e,h,j}\beta_{e,j}}
 \in\operatorname{rowspan}(B_e).
\]
The coefficients must satisfy the endpoint condition
\begin{equation}\label{matrix:eq:seed-mask-sum}
 \maskterm{\sum_{h=1}^R x_{e,h}(c)}
 =\seedterm{z_u(\sigma(c))}+\seedterm{z_v(\tau(c))}+\seedterm{z_w(\pi(c))}
 \qquad(e\in\CE,\ c\in\mathfrak I_e),
\end{equation}
with the last summand included only for ternary schemas.
\end{definition}

Let $\CD$ be a matrix seed description for $\CA$ as in
Definition~\ref{matrix:def:seed-description}. For a schema $e\in\CE$
and coordinate $c\in\mathfrak I_e$, the initial track bit is
\[
 \trackterm{t_{e,1,0}(c)}\coloneqq
 \begin{cases}
  \seedterm{z_u(\sigma(c))}, & \text{if }e\text{ is binary},\\
  \seedterm{z_u(\sigma(c))}+\seedterm{z_v(\tau(c))}, & \text{if }e\text{ is ternary}.
 \end{cases}
\]
For $h\in[R]$ and $0\leq j\leq m_e$, the track bit at row index $j$
in repetition $h$ is given by
\begin{equation}\label{matrix:eq:track-bits}
 \trackterm{t_{e,h,j}(c)}=\trackterm{t_{e,1,0}(c)}
  +\maskterm{\sum_{h'=1}^{h-1}x_{e,h'}(c)}
  +\maskterm{\sum_{i=1}^j\lambda_{e,h,i}\beta_{e,i}(c)}.
\end{equation}
At a repetition boundary, $t_{e,h,0}(c)=t_{e,h-1,m_e}(c)$ for
$h>1$. Across row $j\in[m_e]$ we have
\[
 \trackterm{t_{e,h,j-1}(c)+t_{e,h,j}(c)}
 =\maskterm{\lambda_{e,h,j}\beta_{e,j}(c)}.
\]
Thus the track bits agree across a zero entry and at identified
repetition boundaries. At the final endpoint,
\eqref{matrix:eq:seed-mask-sum} gives
\[
 \trackterm{t_{e,R,m_e}(c)}=
 \begin{cases}
  \seedterm{z_v(\tau(c))}, & \text{if }e\text{ is binary},\\
  \seedterm{z_w(\pi(c))}, & \text{if }e\text{ is ternary}.
 \end{cases}
\]

For $\varepsilon\in\{0,1\}$, let $V_\CA(\widetilde G_\varepsilon)$
be the set of vertices of $\widetilde G_\varepsilon$ whose colors
belong to $\CA$. The map
$f_{\CA,\CD}\colon V_\CA(\widetilde G_0)\to V_\CA(\widetilde G_1)$
sends each upper vertex to the vertex below it in the same column:
\begin{equation}\label{matrix:eq:duplicator-bijection}
\begin{gathered}
\begin{array}{@{}l@{\qquad}l@{}}
 \spebble{\vcoord{v,c}[s]} &
 \spebble{\vcoef{e,h,j}[b]}\\[3pt]
 \dpebble{\vcoord{v,c}[s+\seedterm{z_v(c)}]} &
 \dpebble{\vcoef{e,h,j}[b+\maskterm{\lambda_{e,h,j}}]}
\end{array}\\[10pt]
\begin{array}{@{}l@{\qquad}l@{}}
 \spebble{\vtrack{e,h,j,c}[s]} &
 \spebble{\vupdate{e,h,j,c}[s,t,b]}\\[3pt]
 \dpebble{\vtrack{e,h,j,c}[s+\trackterm{t_{e,h,j}(c)}]} &
 \dpebble{\vupdate{e,h,j,c}[s+\trackterm{t_{e,h,j-1}(c)},\,
  t+\trackterm{t_{e,h,j}(c)},\,b+\maskterm{\lambda_{e,h,j}}]}
\end{array}\\[10pt]
\begin{array}{@{}l@{\qquad}l@{}}
 \spebble{\vsum{e,c}[s]} &
 \spebble{\vjunc{e,c}[s,t,s+t]}\\[3pt]
 \dpebble{\vsum{e,c}[s+\trackterm{t_{e,1,0}(c)}]} &
 \dpebble{\vjunc{e,c}[s+\seedterm{z_u(\sigma(c))},\,
  t+\seedterm{z_v(\tau(c))},\,s+t+\trackterm{t_{e,1,0}(c)}]}
\end{array}
\end{gathered}
\end{equation}
where $s,t,b\in\F$.

As before, we obtain the following lemma.
Its proof is analogous to the proof of Lemma \ref{lem:class-maps}; we omit the details here.

\begin{lemma}\label{matrix:lem:class-maps}
The mapping $f_{\CA,\CD}$ is an isomorphism between the subgraphs induced by $V_\CA(\widetilde G_0)$ and $V_\CA(\widetilde G_1)$.
\end{lemma}

With $r$ moves remaining, \Duplicator{} maintains a matrix seed
description $\CD$ for the set $\CA$ of pebbled colors, realizing an
assignment $\alpha$ with the following properties.
\begin{enumerate}[label=(\alph*)]
\item $\alpha$ satisfies every equation in $\Eqs(\CA)$.
\item $\alpha$ agrees with $K_r$.
\item $f_{\CA,\CD}$ gives all current pebble matches.
\end{enumerate}
To restrict the description to $\CA_0\subseteq\CA$, restrict each
$z_v$ to $\mathfrak I_v(\CA_0)$ and keep the coefficient bits. The
restricted seeds realize $\alpha|_{\Var(\CA_0)}$, and the endpoint
condition holds on the smaller schema coordinate sets. Each color
in $\CA_0$ still uses the same seed entries and coefficient bits
in \eqref{matrix:eq:duplicator-bijection}, so the map on the retained
colors is the restriction of $f_{\CA,\CD}$.

\subsubsection{Responding to the announced color}\label{matrix:sec:dup-response}
After \Spoiler{} lifts a pair, let $\CA$ be the retained colors,
with $|\CA|\leq k$. Let $A$ be the announced color and set
$\CA'\coloneqq\CA\cup\{A\}$.
Write $\mathfrak I_v=\mathfrak I_v(\CA)$ and
$\mathfrak I'_v=\mathfrak I_v(\CA')$, and analogously for schemas.
Let $\CD$ be the restricted matrix seed description realizing the
retained assignment $\alpha$.

With $r\geq1$ moves remaining and $K_r$ being conflict-free,
Lemma~\ref{lem:extend-exposed-values} gives an extension
$\alpha'\colon\Var(\CA')\to\F$ that satisfies $\Eqs(\CA')$ and
agrees with $K_{r-1}$, hence with $K_0$, as in
Section~\ref{sec:dup-response}. In each case below, the new matrix
seed description $\CD'$ for $\CA'$ realizes $\alpha'$, extends the
old seeds, and satisfies
\[
 f_{\CA',\CD'}\big|_{V_\CA(\widetilde G_0)}=f_{\CA,\CD}.
\]

\paragraph{A coefficient color class.}
Suppose $A=\vcoef{e,h,j}$. The coordinate sets coincide for $\CA$
and $\CA'$, so $\alpha'=\alpha$ and we set $\CD'\coloneqq\CD$.

\paragraph{A coordinate color class.}
Suppose $A=\vcoord{v,c}$. Extend $\seedterm{z_v}$ to
$\mathfrak I'_v=\mathfrak I_v\cup\{c\}$ using $\alpha'$, as in the
coordinate case of Section~\ref{sec:dup-response}. Keep all other
seeds and all coefficient bits. The same argument preserves
\eqref{matrix:eq:seed-mask-sum} and the map on the retained colors.

\paragraph{An internal color class.}
Suppose $A$ is the color of an internal track class represented by
$\vtrack{e,h,j,c}$, an update class $\vupdate{e,h,j,c}$, or, for a
ternary schema, one of $\vsum{e,c}$ and $\vjunc{e,c}$. If
$c\in\mathfrak I_e$, the coordinate sets coincide, so $\alpha'=\alpha$
and we set $\CD'\coloneqq\CD$.

Suppose $c\notin\mathfrak I_e$. Then
$\mathfrak I'_e=\mathfrak I_e\cup\{c\}$, and we extend the argument
seeds as in the coordinate case. Let $\seedterm{b'_e}\in\F^{\mathfrak I'_e}$
be the right-hand side of \eqref{matrix:eq:seed-mask-sum} with the
extended seeds, and let $\maskterm{x_e=\sum_{h=1}^R x_{e,h}}$ be the old
total mask. The old endpoint condition gives
$\seedterm{b'_e}|_{\mathfrak I_e}=\maskterm{x_e}|_{\mathfrak I_e}$. The
mask-sum argument in Section~\ref{sec:dup-response} uses the old masks
through their sum and gives a correction mask satisfying
\begin{equation}\label{matrix:eq:repair-mask}
 \maskterm{\gamma\in\operatorname{rowspan}(B_e)},\qquad
 \maskterm{\gamma}|_{\mathfrak I_e}=0,\qquad
 \maskterm{\gamma(c)}=\seedterm{b'_e(c)}+\maskterm{x_e(c)}.
\end{equation}

\begin{definition}[Touched repetitions]\label{matrix:def:touched-repetitions}
Fix a schema $e \in \CE$. For $h\in[R]$, $0\leq j\leq m_e$, and
$c\in\mathfrak C_e$, let $A_{e,h,j,c}$ be the color of the class
represented by $\vtrack{e,h,j,c}$ after all identifications. At an
identified endpoint this is the corresponding coordinate or sum color.
For each color $A_0$ of the matrix graphs, define
$H_e(A_0)\subseteq[R]$ as follows.
\begin{enumerate}[label=(\roman*)]
\item If $A_0$ is an internal track color of $e$ at coordinate $c$, set
\[
 H_e(A_0)\coloneqq
 \bigl\{h\in[R]\bigm|\exists j\in\{0,\ldots,m_e\}
 \text{ with }A_{e,h,j,c}=A_0\bigr\}.
\]
\item If $A_0=\vcoef{e,h,j}$, set $H_e(A_0)\coloneqq\{h\}$.
\item If $A_0=\vupdate{e,h,j,c}$, set
\[
 H_e(A_0)\coloneqq\{h\}\cup H_e(A_{e,h,j-1,c})\cup H_e(A_{e,h,j,c}).
\]
\item In all other cases, set $H_e(A_0)\coloneqq\varnothing$.
\end{enumerate}
A color $A_0$ \emph{touches} repetition $h$ of $e$ if $h\in H_e(A_0)$.
\end{definition}

An internal track class has representatives in at most two consecutive
repetitions. Otherwise its identifications would span an entire
repetition at its coordinate, including a nonzero entry of that column
of $B_e$. Thus the first case gives $|H_e(A_0)|\leq2$. In the update
case, the two track classes each contribute at most two repetition
indices and the coefficient pair contributes one. Hence
$|H_e(A_0)|\leq6$ for every color $A_0$. Since $|\CA|\leq k$ and
$R>6k$, choose a repetition $h_*\in[R]\setminus\bigcup_{A_0\in\CA}H_e(A_0)$.

Choose bits $\maskterm{\mu_1,\ldots,\mu_{m_e}}$ such that
$\maskterm{\gamma=\sum_{j=1}^{m_e}\mu_j\beta_{e,j}}$ and set
\[
 \maskterm{\lambda'_{e,h_*,j}\coloneqq\lambda_{e,h_*,j}+\mu_j}
 \qquad(j\in[m_e]).
\]
Keep all other coefficient bits. This adds $\maskterm{\gamma}$ to
the total mask of $e$, so \eqref{matrix:eq:repair-mask} gives
\eqref{matrix:eq:seed-mask-sum} on $\mathfrak I'_e$. For every other
schema, both the endpoint condition and the maps on retained colors
use the old seed entries and coefficient bits.

Retained coefficient colors of $e$ use the old bits because their
repetitions differ from $h_*$. A retained internal track at
$c_0\in\mathfrak I_e$ has no representative in $h_*$. In
\eqref{matrix:eq:track-bits}, its shift $\trackterm{t_{e,h,j}(c_0)}$
uses the old coefficients for $h<h_*$, and changes by
$\maskterm{\gamma(c_0)}=0$ for $h>h_*$. The same reasoning applies to the
coefficient and internal track shifts used by a retained update at
$c_0\in\mathfrak I_e$, by Definition~\ref{matrix:def:touched-repetitions}.
The endpoint shifts and the maps for coordinate, sum, and junction
colors use the old seed bits, as in Section~\ref{sec:dup-response}.
Thus $f_{\CA',\CD'}$ extends $f_{\CA,\CD}$.

\subsubsection{Completing the proof}
\begin{proof}[Proof of Theorem~\ref{thm:compiler-matrix}\ref{item:compiler-matrix-duplicator}]
Fix an integer $T\geq0$ such that $K_T$ is conflict-free. Initially,
the empty assignment, empty partial seeds, and zero coefficient bits
satisfy the invariant of Section~\ref{matrix:sec:dup-description}
with $r=T$ moves remaining.

Suppose $r\geq1$. After \Spoiler{} lifts a pair, let $\CA$ be the
set of retained colors and let $A$ be the announced color. Restriction
gives a matrix seed description $\CD$ for $\CA$ realizing an assignment
$\alpha$ that satisfies $\Eqs(\CA)$ and agrees with $K_r$, with
$f_{\CA,\CD}$ giving the retained pebble matches. Since $|\CA|\leq k$ and
$K_r$ is conflict-free, Lemma~\ref{lem:extend-exposed-values} supplies
an extension $\alpha'$ to $\Var(\CA')$, where $\CA'=\CA\cup\{A\}$.
It satisfies $\Eqs(\CA')$ and agrees with $K_{r-1}$, hence with $K_0$.
The construction in Section~\ref{matrix:sec:dup-response} gives a
matrix seed description $\CD'$ realizing $\alpha'$ such that
$f_{\CA',\CD'}$ extends $f_{\CA,\CD}$.

\Duplicator{} announces the restriction of $f_{\CA',\CD'}$ to
$V_{\{A\}}(\widetilde G_0)$. Whichever vertex \Spoiler{} chooses,
the new pair and the retained pairs follow $f_{\CA',\CD'}$.
They form a partial isomorphism by Lemma~\ref{matrix:lem:class-maps}.
Thus $\CD'$ and $\alpha'$ establish the invariant with $r-1$
moves remaining. By induction and Lemma~\ref{lem:color-game},
\Duplicator{} survives $T$ moves of the bijective pebble game.

The initial facts are conflict-free, so for finite $\tau$ we may
take $T=\tau-1$. If $\tau=\infty$, the argument applies to every
finite $T$. Since there are only finitely many game states and
bijections, surviving every finite number of rounds gives a strategy
that survives indefinitely. This proves~\ref{item:compiler-matrix-duplicator}.
\end{proof}

\section{From Turing machines to parity systems}
\label{sec:direct-dtm}

In this section, we simulate a deterministic multitape Turing machine
$\CM$ on input $x\in\{0,1\}^n$ using an implicit parity system.
We write $Q_{\CM}$ for its finite state set, $\Gamma_{\CM}$ for its finite
tape alphabet and $d_{\CM}$ for its number of tapes. Each tape is
two-way infinite and its head moves at most one position per step.
Initially $\CM$ is in state $q_0$ with all heads at position zero.
The first tape holds $x$ starting at position zero and all other
cells are blank. We make the accepting state $q_{\mathrm{acc}}$ and
the rejecting state $q_{\mathrm{rej}}$ absorbing. Thus $\CM$ accepts $x$ within $T$ steps
if and only if its state after exactly $T$ steps is $q_{\mathrm{acc}}$.

\begin{theorem}
\label{thm:dtm-unified-reduction}
\laxarchive{TMParitySystems}
  There is an algorithm that, given $k \geq 3$, a deterministic multitape Turing machine $\CM$, and input word $x \in \{0,1\}^n$ with $n\geq3$,
  computes an implicit parity system $\CI = (W,\mathfrak{C},(\mathfrak{C}_v)_{v\in W},\CE,\iota)$ with coordinate set $\mathfrak{C} = [k] \times \F^\ell$ such that
  \[\ell = \lceil\log_2(n) + 2\rceil, \quad\quad |W| + |\CE| = O_{\CM}(k^2\cdot(\log n)^2), \quad\quad \|\CI\| = O_\CM(n \cdot (\log n)^2 \cdot k^3 \log k),\]
  and $\tau(\CI) < \infty$ if and only if $\CM$ accepts $x$ within $T$ steps,
  where $T$ is the smallest power of 4 with $T\geq n^{k-1}$.
  Moreover, the algorithm can be implemented in time $O_\CM(n \cdot (k \log n)^c)$ for some constant $c$ on a deterministic multitape Turing machine.
\end{theorem}

To prove the theorem, we cast the computation into a particularly well-structured type of implicit constraint system, which we call an \emph{implicit spreadsheet}.
Such spreadsheets contain Boolean cells that are filled uniformly by rules similar to those defining implicit parity systems.
We first translate implicit spreadsheets into implicit parity systems (defined in Section~\ref{sec:parity-systems}).
Then we describe $T$ steps of $\CM$ on $x$ efficiently in an implicit spreadsheet.

\subsection{Implicit spreadsheets}\label{subsec:dtm-sheets}

This subsection establishes \emph{implicit spreadsheets}, our intermediate model for implicitly defined constraint systems. We show that the semantics of implicit spreadsheets can be compiled fairly directly into implicit parity systems.

\begin{definition}[Implicit spreadsheet]\label{def:dtm-sheet}
Let $s,\ell\in\mathbb N$ and let $\mathcal R$ be a finite set of row names. 
Let $B=\{0,1\}^{\ell}$ and $A=B^s$.
An \emph{implicit spreadsheet} is a triple $(\mathcal R,\mathcal L,o)$ that induces cells $(C,a)\in\mathcal R\times A$, where $o\in\mathcal R\times A$ is considered as the output cell and $\mathcal L$ is a finite set of \emph{rules}. 
For $r\in\{0,1,2\}$, a rule of arity $r$ specifies
\begin{itemize}
  \setlength{\itemsep}{0pt}
  \item a target row $C\in\mathcal R$,
  \item a list of source rows and shifts $(U_j,\delta_j)_{j=1}^r\in(\mathcal R\times A)^r$,
  \item a function $f\colon\{0,1\}^r\to\{0,1\}$ and
  \item a domain $D_1\times\cdots\times D_s$ with $D_i\subseteq B$ for each $i$.
\end{itemize}
Write $C[a]$ for the Boolean value of cell $(C,a)$. The rule defines
\[
 C[a]\gets f\bigl((U_j[a\oplus\delta_j])_{j=1}^r\bigr)
 \qquad \text{for }a\in D_1\times\cdots\times D_s.
\]
Each target cell depends on the
source cells on the right-hand side. Each used cell (the output cell
or any cell read or written by a rule) must be defined by exactly one rule.
The dependency graph on cells must be acyclic.
The output value of the spreadsheet is the bit in cell $o$.
\end{definition}

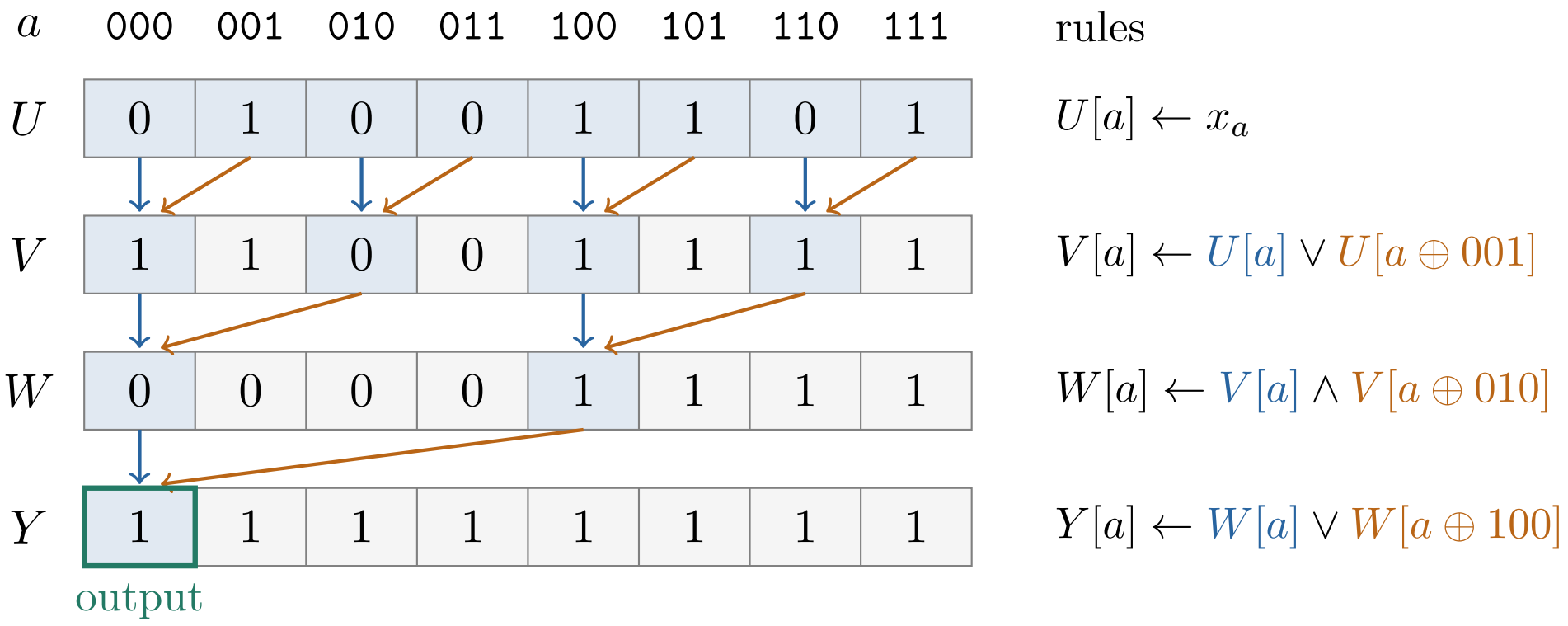
\begin{figure}[H]
\centering
\begin{tikzpicture}[x=.89cm,y=.78cm]
  \node at (-1,.95) {$a$};
  \foreach \a [count=\i from 0] in {000,001,010,011,100,101,110,111}
    \node[font=\small\ttfamily] at (\i,.95) {\a};
  \def\pitch{1.4}
  \foreach \level/\rowname/\bits in {
    0/U/{0,1,0,0,1,1,0,1},
    1/V/{1,1,0,0,1,1,1,1},
    2/W/{0,0,0,0,1,1,1,1},
    3/Y/{1,1,1,1,1,1,1,1}}{
    \pgfmathsetmacro{\y}{-\level*\pitch}
    \node at (-1,\y) {$\rowname$};
    \fill[black!4] (-.5,\y-.4) rectangle (7.5,\y+.4);
    \foreach \i [count=\j from 0] in \bits {
      \pgfmathtruncatemacro{\activecell}{mod(\j,2^\level)==0}
      \ifnum\activecell=1
        \fill[countblue!14] (\j-.5,\y-.4) rectangle (\j+.5,\y+.4);
      \fi
      \node at (\j,\y) {$\i$};
    }
    \draw[gray] (-.5,\y-.4) rectangle (7.5,\y+.4);
    \foreach \i in {1,...,7}
      \draw[gray] (\i-.5,\y-.4) -- (\i-.5,\y+.4);
  }
  \def\rulex{8.1}
  \node[anchor=west,font=\small] at (\rulex,.95)
    {rules};
  \node[anchor=west,font=\small] at (\rulex,0)
    {$U[a]\gets x_a$ \quad};
  \foreach \level/\step/\starts/\target/\source/\op/\mask in {
    0/1/{0,2,4,6}/V/U/\lor/001,
    1/2/{0,4}/W/V/\land/010,
    2/4/{0}/Y/W/\lor/100}{
    \pgfmathsetmacro{\y}{-\level*\pitch}
    \node[anchor=west,font=\small] at (\rulex,\y-\pitch)
      {$\target[a]\gets \textcolor{countblue}{\source[a]}
        \op \textcolor{countorange}{\source[a\oplus\mask]}$};
    \foreach \i in \starts {
      \draw[->,thick,countblue] (\i,\y-.4) -- (\i,\y-\pitch+.44);
      \draw[->,thick,countorange] (\i+\step,\y-.4) -- (\i+.19,\y-\pitch+.44);
    }
  }
  \draw[very thick,countgreen] (-.5,-3*\pitch-.4) rectangle (.5,-3*\pitch+.4);
  \node[anchor=north,text=countgreen,font=\small] at (0,-3*\pitch-.4) {output};
\end{tikzpicture}
\caption{An implicit spreadsheet $(\mathcal R,\mathcal L,o)$ with
$\mathcal R=\{U,V,W,Y\}$ and output $o=(Y,000)$.
Here $s=3$ and $\ell=1$, so each $a\in A=\{0,1\}^3$
consists of three one-bit blocks.
The rules $\mathcal L$ contain eight constant rules that hard-code the input string at row $U$, 
and one binary rule for each target row $R\in\{V,W,Y\}$. In these binary rules,
both sources read the row immediately above $R$, and all involved domains are $\{0,1\}$.}
\label{fig:dtm-sheet}
\end{figure}

A spreadsheet rule tells us what we can conclude once we know the
values of its source cells. For instance, one entry of the truth table
for the first binary rule in Figure~\ref{fig:dtm-sheet} gives
\[
 [U[a]=0]\land[U[a\oplus 001]=1]\ \Longrightarrow\ [V[a]=1].
\]
Here each bracketed statement is a proposition. We first show how
unit propagation can simulate reasoning with such implications.

\begin{definition}[Forward closure]\label{def:dtm-forward-closure}
Let $\Phi$ be a finite set of propositions and let $\Gamma$
consist of implications of the form $F\Rightarrow H$ or
$F\land G\Rightarrow H$ with $F,G,H \in \Phi$.
The \emph{forward closure} of a set $I\subseteq\Phi$ under $\Gamma$
is the least set $D\subseteq\Phi$ containing $I$ such that
\begin{itemize}
  \item if $(F\Rightarrow H)\in\Gamma$ and $F\in D$, then $H\in D$,
  \item if $(F\land G\Rightarrow H)\in\Gamma$ and both $F,G\in D$, then $H\in D$.
\end{itemize}
\end{definition}

Equivalently, compute the forward closure by forward chaining on
definite Horn clauses~\cite{DowlingGallier84}. Start with $I$ and
repeatedly add the conclusion of any implication whose premises are
already present until no new proposition can be added.
Using the gadgets from Lemma~\ref{lem:parity-oneway}, we can compute the forward closure through unit propagation.

\begin{lemma}\label{lem:dtm-forward}
Let $D$ be the forward closure of $I\subseteq\Phi$ under $\Gamma$.
There is a conflict-free parity system $\CP=(V,\CH,K_0)$ with
$|V|+|\CH|=O(|\Phi|+|\Gamma|)$ and distinguished variables
$(X_F)_{F\in\Phi}$ such that, for every $F\in\Phi$,
\[
  \text{unit propagation in $\CP$ derives } X_F=0 \iff F\in D.
\]
Moreover, for each $T\in\Phi$, there is an extension $\CP_T$ of $\CP$
by $O(1)$ variables and equations and one initial fact such that
\[
  \text{unit propagation in $\CP_T$ derives a conflict} \iff T\in D.
\]
\end{lemma}
\begin{proof}
We represent each proposition $F$ by the fact $X_F=0$ and use the one-way gadgets $X\leadsto Y$ of~\eqref{eq:stall}.
We use auxiliary variables for each initial proposition and implication and fresh internal variables for each gadget.
The system $\CP$ with the claimed size is constructed as follows;
to obtain $\CP_T$, add $X_T\leadsto Y$ with $Y$ fresh and $Y=1$ initially.
\begin{center}
\begin{tabular}{@{}lll@{}}
  \toprule
  Proposition or implication & Initial fact & Equations and gadgets \\
  \midrule
  $F\in I$ & $J=0$ & $J+X_F=0$ \\
  $F\Rightarrow H$ & -- & $X_F\leadsto X_H$ \\
  $F\land G\Rightarrow H$ & -- &
    $X_F\leadsto P,\quad X_G\leadsto Q,\quad P+Q+X_H=0$ \\
  \bottomrule
\end{tabular}
\end{center}

By Lemma~\ref{lem:parity-oneway}(i), each gadget propagates zero
forward. In the binary case, $P=Q=0$ then yields $X_H=0$.
Thus induction on a forward derivation gives $X_F=0$ for every
$F\in D$, causing a conflict at $Y$ in $\CP_T$ if $T\in D$.

Conversely, $\CP$ derives only zeros, so it is conflict-free.
Suppose $X_H=0$ is the first fact derived for a proposition $H\notin D$.
Since $H\notin I$ and an outgoing gadget cannot supply the first fact
at its input by Lemma~\ref{lem:parity-oneway}(ii), this fact must come
from an implication with conclusion $H$.
Whenever a gadget supplies the first fact at its output, its input
was known earlier, since deriving $Z$ without the output requires
both $A$ and $B$ in~\eqref{eq:stall}.
Thus for $F\Rightarrow H$, we already knew $X_F=0$.
For $F\land G\Rightarrow H$, both $P$ and $Q$ must already be known.
While $X_H$ was unknown, the equation $P+Q+X_H=0$ could supply neither
copy. Hence both copies came from their gadgets, so $X_F=0$ and $X_G=0$
were known earlier. In either case all premises belong to $D$, contradicting
its closure.

Finally, if $T\notin D$, then $X_T$ remains unknown even after adding
the final gadget, by Lemma~\ref{lem:parity-oneway}(ii). As in~\eqref{eq:stall},
the initial fact $Y=1$ propagates only to $Z=1$, so no conflict occurs.
\end{proof}

We are ready to translate implicit spreadsheets into implicit parity systems.

\begin{lemma}\label{lem:dtm-compile}
Let $k\ge3$ and $s=k-1$. Given an implicit spreadsheet
$\mathcal S=(\mathcal R,\mathcal L,o)$ with block length $\ell$, we can
construct an implicit parity system
$\CI=(W,\mathfrak C,(\mathfrak C_v)_{v\in W},\CE,\iota)$ with
$\mathfrak C=[k]\times\F^\ell$ such that
\[
 |W|+|\CE|=O(|\mathcal R|+|\mathcal L|)
 \qquad\text{and}\qquad
 \tau(\CI)<\infty \iff \text{the output value of $\mathcal S$ is $1$}.
\]

\end{lemma}
\begin{proof}
We start with an explicit construction and show in the second part of the proof how to obtain a succinct implicit representation.
For each cell $(C,a)$ introduce the propositions $[C[a]=0]$ and
  $[C[a]=1]$. A constant rule of value $b$ makes $[C[a]=b]$ initial
  at every address $a$ in its domain. For a rule of arity $r\in\{1,2\}$,
  each truth-table entry $(b_1,\ldots,b_r)$ gives, at every address in the rule domain, the implication
  \[
    \bigwedge_{j=1}^r [U_j[a\oplus\delta_j]=b_j]
    \ \Longrightarrow\ [C[a]=f(b_1,\ldots,b_r)].
  \]
  By induction in topological order, forward chaining derives exactly
  the proposition recording the correct value of each used cell.
  Writing $T=[C_*[a_*]=1]$ for $o=(C_*,a_*)$, we obtain that $T$ belongs to the forward closure exactly when the spreadsheet outputs one.
  Then applying Lemma~\ref{lem:dtm-forward} with this target gives an
  explicit parity system $\CP_T$ such that
  \[
    \tau(\CP_T)<\infty \iff \text{the output value of $\mathcal S$ is $1$}.
  \]

It remains to represent $\CP_T$ succinctly. For a fixed rule and
truth-table entry, the construction of Lemma~\ref{lem:dtm-forward}
uses the same equations at every target address in the rule domain.
We describe these equations simultaneously by schemas.
\begin{itemize}
  \item \textbf{Addresses and shifts.} Write a column address as
  $a=(a_1,\ldots,a_s)\in A$, where each $a_i\in\F^\ell$.
  Since $s=k-1$, we obtain an address in the sense of
  Section~\ref{sec:parity-systems} by appending a checksum:
  \[
    \widehat a=(a_1,\ldots,a_s,\underbrace{a_1\oplus\cdots\oplus a_s}_{a_k}).
  \]
  Extending each shift $\delta$ in the same way, we have
  $\widehat{a\oplus\delta}=\widehat a+\widehat\delta$, so a shifted
  read is indeed a block-induced permutation, as required in an implicit parity system. A rule with domain
  $D_1\times\cdots\times D_s$ uses these same sets in the first $s$
  blocks and all of $\F^\ell$ in the checksum block. This selects
  exactly the intended columns.

  \item \textbf{Locations and initialization.}
  For each row $C$, use two uninitialized locations with full domains,
  one for each $b\in\{0,1\}$. The variable at address $\widehat a$
  in the location for $b$ plays the role of $X_F$ for $F=[C[a]=b]$
  in Lemma~\ref{lem:dtm-forward}.

  For each rule and each truth-table entry, allocate a fresh location
  on the rule domain for each auxiliary variable in the corresponding
  row of the table in the proof of Lemma~\ref{lem:dtm-forward}.
  Index these variables by the target
  address $\widehat a$, so different instances have disjoint auxiliary
  variables. For a constant rule initialize the location for $J$ to
  zero. All other rule locations are uninitialized. For the final
  gadget use the singleton domain of $\widehat{a_*}$ and initialize
  (only) the location for $Y$, namely, to one.

  \item \textbf{Equation schemas.}
  We turn each equation in the table in the proof of
  Lemma~\ref{lem:dtm-forward} into a schema on the
  rule domain and each equation of the final gadget into a schema
  on its singleton domain. Only reads of source cells require
  the shifts described above. All other arguments use the identity
  permutation.
  Each schema contains at most one proposition location. Within
  a one-way gadget the four schemas in~\eqref{eq:stall} share at most
  one location pairwise. The ternary schema for a binary implication
  meets its two gadgets only in the respective locations for $P$ and $Q$.
  Different implications share only proposition locations. This verifies
  the intersection condition even for repeated arguments.
\end{itemize}

The resulting implicit parity system $\CI$ expands to $\CP_T$.
Each row contributes two locations. Each rule has at most four
truth-table entries, each contributing $O(1)$ locations and schemas.
The final gadget adds only $O(1)$ more, so
$|W|+|\CE|=O(|\mathcal R|+|\mathcal L|)$.
\end{proof}

By Lemma~\ref{lem:dtm-compile}, it will suffice to simulate $\CM$ on $x$
by an implicit spreadsheet with sufficiently few rows and rules.
We first establish two useful operations on spreadsheet rows.
Numbering columns from zero, we call a block of $2^b$ consecutive
columns \emph{aligned} if it starts at a multiple of $2^b$.

\begin{lemma}[Operations on a row]\label{lem:dtm-operations}
Let $U$ be a row of an implicit spreadsheet with $m=s\ell$ address bits.
Identify $A$ with $\{0,1\}^m$ and assume that all cells read below are defined.
\begin{enumerate}[label=(\roman*)]
  \item \textbf{Pattern replacement.}
  For $S\subseteq[m]$ and $p,q\in\{0,1\}^S$, let
  $D_p=\{a\in A:a|_S=p\}$ and write $a[S\gets q]$ for the address
  obtained by replacing the bits of $a$ in $S$ by $q$.
  Then $D_p$ is a product domain and one unary rule suffices to define
  \[
    V[a]\gets U[a[S\gets q]] \qquad \text{for } a\in D_p.
  \]
  \item \textbf{Blockwise OR.}
  For $0\le b\le m$, let $B_b(a)$ be the aligned block of $2^b$
  columns containing $a$. Let $D\subseteq A$ be a product domain
  that is a union of such blocks. Using $b$ new rows and $b$ rules,
  we can obtain a row $U_b$ satisfying
  \[
    U_b[a]=\bigvee_{a'\in B_b(a)} U[a'] \qquad \text{for } a\in D.
  \]
\end{enumerate}
\end{lemma}
\begin{proof}
For (i), let $D_j$ consist of the $\ell$-bit strings satisfying the
restrictions of $p$ in the $j$th address block. Then
$D_p=D_1\times\cdots\times D_s$. Choose the shift $\delta$ as
$p\oplus q$ on $S$ and zero elsewhere. For every $a\in D_p$ we have
$a\oplus\delta=a[S\gets q]$, so the unary identity function with
shift $\delta$ gives the desired rule.

For (ii), set $U_0=U$ and for each $0\le i<b$ use the rule
\[
  U_{i+1}[a]\gets U_i[a]\lor U_i[a\oplus 2^i] \qquad (a\in D).
\]
For $a\in D$, the two blocks $B_i(a)$ and $B_i(a\oplus 2^i)$
are the two halves of $B_{i+1}(a)\subseteq D$. Thus both reads stay
in $D$, and induction on $i$ gives
$U_i[a]=\bigvee_{a'\in B_i(a)}U[a']$ for $0\le i\le b$.
\end{proof}

We fix binary encodings of the symbols in $\Gamma_{\CM}$ and the
states in $Q_{\CM}$ of constant length for fixed $\CM$. Any fixed
function of constantly many such bits can be evaluated pointwise
by a constant number of rules, for instance by
expanding its truth table. These constants may depend on $\CM$.
All logarithms below are to base two unless indicated otherwise.

\subsection{Simulating Turing machines with shrinking windows}

Recall that $\CM$ is a deterministic Turing machine with state set
$Q_{\CM}$, tape alphabet $\Gamma_{\CM}$ and $d_{\CM}$ two-way infinite
tapes, each with a head that moves at most one position per step.

\begin{remark}
We could encode the computation tableau from the standard proof of
the Cook--Levin theorem~\cite[Chapter~7]{Sipser13} as an implicit
spreadsheet by giving each pair of a time and a tape position its own column.
For $T=4^H$ steps however, the $T+1$ configurations require $2H+1$ time bits,
and the $4T$ positions in $[-T,3T)$ require $2H+2$ position bits.
This interval contains the input and every position a head can visit.
The two indices together cost $4H+3=2\log T+3$ bits, whereas
Theorem~\ref{thm:dtm-unified-reduction} gives us only
$(k-1)\ell=\log T+O_k(1)$ bits.
\end{remark}

Instead, we adapt Kouck\'y's recursive circuit simulation~\cite[Section~3.13]{BKST23},
described in detail by Shalunov~\cite[Appendix~B]{Shalunov}. In that
construction, each of three successive phases works on three of nine
equal blocks on each tape. We use four phases, each working on four
of sixteen blocks. Reducing the window length by a factor of four
frees exactly the two address bits needed to encode the phase number.

To simulate $t$ steps of $\CM$, we keep a window $[L_\nu,L_\nu+4t)$ on each of the $d_{\CM}$
tapes $\nu\in[d_{\CM}]$. We number its positions locally from $0$ to $4t-1$.
The caller remembers the origin $L_\nu$ to translate a local position
$j$ back to tape position $L_\nu+j$.

\begin{definition}\label{def:dtm-window}
For $t=4^r$ with $r\ge0$ an integer,
a \emph{window call} of duration $t$ for $\CM$ is the map
\[
  \begin{aligned}
    Q_{\CM}\times\bigl(\Gamma_{\CM}^{4t}\times[t,3t)\bigr)^{d_{\CM}}
      &\quad\longrightarrow\quad Q_{\CM}\times\bigl(\Gamma_{\CM}^{4t}\times[0,4t)\bigr)^{d_{\CM}}\\
    \bigl(q,(w_\nu,h_\nu)_{\nu=1}^{d_{\CM}}\bigr)
      &\quad\longmapsto\quad \bigl(q',(w'_\nu,h'_\nu)_{\nu=1}^{d_{\CM}}\bigr).
  \end{aligned}
\]
Here $q$ is the initial state of the call, $w_\nu$ lists the symbols
in window $\nu$ from left to right, and $h_\nu$ is the local head
position. The primed quantities give the state, contents of the same
windows and local head positions after exactly $t$ steps of $\CM$.
\end{definition}

The above map is well defined because each head starts in the middle half
of its window and moves by at most one position per step. Its local
position stays between $h_\nu-t\ge0$ and $h_\nu+t\le4t-1$, so the
symbols outside the window cannot affect the output. The head may
leave the middle half during the call.
The root call has duration $T=4^H$ and uses the interval $[-T,3T)$
on each tape before renumbering. Each head starts at local position $T$.

Let $t=4^r$ with $r>0$ and $B=t/4$. The \emph{phase transformation}
$P_t$ maps a configuration on the parent windows of length $4t$ to
the configuration on those same windows after $B$ steps of $\CM$.
Its domain consists of configurations with $h_\nu\in[B,4t-B)$ on
every tape. This leaves enough room for $B$ steps even if a head
has already left the middle half of its parent window.

Now, a window call of duration $t$ can be simulated by four successive phase transformations.

\begin{lemma}\label{lem:dtm-phases}
On every valid input to a window call of duration $t$, the map $(P_t)^4$ is defined and equals the output of the call.
Each application of $P_t$ requires only a single window call of
duration $B$ on one subwindow per tape, leaving all other tape
cells unchanged. Each subwindow consists of $4$ consecutive
blocks of length $B$ determined solely by the block containing that
tape's head at the start of the phase.
\end{lemma}
\begin{proof}
Partition each parent window into $16$ blocks of length $B$, numbered
from $0$. We use the following transformation in each phase
$p\in\{0,1,2,3\}$ to simulate steps $pB+1,\ldots,(p+1)B$.
\begin{enumerate}
  \item On each tape $\nu$, let $\beta_\nu=\lfloor h_\nu/B\rfloor$
  be the block containing the current head. Select the four consecutive
  blocks starting at $w_\nu^*=\min(\beta_\nu-1,12)$ and let
  $s_\nu=B w_\nu^*$ be the start of the selected subwindow.
  \item Make one window call of duration $B$ with the current state
  and, for each tape $\nu$, the symbols in $[s_\nu,s_\nu+4B)$ and
  the local head position $h_\nu-s_\nu$.
  \item Adopt the returned state. On each tape $\nu$, overwrite
  $[s_\nu,s_\nu+4B)$ with the returned word, leaving all other
  symbols unchanged. If the returned head position is $j_\nu$,
  set $h_\nu=s_\nu+j_\nu$.
\end{enumerate}
For any configuration in the domain of $P_t$, we have
$h_\nu\in[B,15B)$ on every tape. Hence
$1\le\beta_\nu\le14$ and $\beta_\nu-w_\nu^*\in\{1,2\}$.
Thus $h_\nu-s_\nu\in[B,3B)$ on every tape, as required by the child
call. During the next $B$ steps no head leaves its selected window.
The child therefore computes all changes to the parent configuration,
and step~3 restores the parent coordinates. This implements $P_t$.

Now start with a valid input to the parent call. Each head starts in
$[4B,12B)$ and moves at most $3B$ positions in the first three phases.
Thus before each of the four phases every head lies in $[B,15B)$.
All four applications of $P_t$ are therefore defined and together
simulate $4B=t$ steps.
\end{proof}

The recursive choice of windows in Lemma~\ref{lem:dtm-phases} adapts
Kouck\'y's construction~\cite[Section~3.13]{BKST23}. For the spreadsheet simulation below we also need to bound the number of address bits and rules.
The next lemma shows how to share columns among recursion levels
and implement the head-dependent choice of windows using fixed XOR shifts.

\begin{lemma}[Window simulation]\label{lem:dtm-packed}
Let $T=4^H\ge n\ge3$, $\lceil\log n\rceil\le\ell\le 2H$ and
$s\ell\ge 2H+2$. An implicit spreadsheet can decide whether $\CM$ accepts $x$
within $T$ steps using $2H+2$ address bits, hence $4T$ active columns,
and $O_\CM(H^2)$ rows and rules. Any additional high bits are fixed
to zero.
\end{lemma}
\begin{proof}
We encode the recursion of Lemma~\ref{lem:dtm-phases} by dependencies
between spreadsheet cells. We allocate rows for each depth and specify
one set of rules for all calls at that depth.

\smallskip
\textbf{Layout of the calls.}
Write $(u)_b$ for the $b$-bit encoding of $u$, with $(0)_0$ the empty string.
The root has the empty path. The child for phase $p$ of a call with
path $\omega$ has path $\omega(p)_2$.
At depth $d=H-r$, a call is identified by its path $\omega$ of $d$
phase numbers, two bits each. We assign local position $j$ of this call
to column $\omega\,(j)_{2r+2}$. All calls at this depth share the
same rows and use disjoint intervals, since
\[
  \underbrace{2d}_{\text{path}}+
  \underbrace{(2r+2)}_{\text{position}}=2H+2,
  \qquad
  \underbrace{4^d}_{\text{calls}}\cdot
  \underbrace{4^{r+1}}_{\text{positions per call}}=4T.
\]
Thus every two bits added to the path come from the local position.
The four children occupy the four quarters of their parent's
interval in the rows of the next depth, as in Figure~\ref{fig:dtm-windows}.

For a call with path $\omega$ and duration $4^r>1$, let $C_\omega^p$
be its configuration after $p$ phases, for $0\le p\le4$.
Thus $C_\omega^0$ is its input and $C_\omega^4$ its output.
We use separate rows for each of these five configurations.
A one-step call needs only input and output rows.
In each configuration, we store the symbol and a head flag for each tape
at every position, and the machine state at local position $0$.

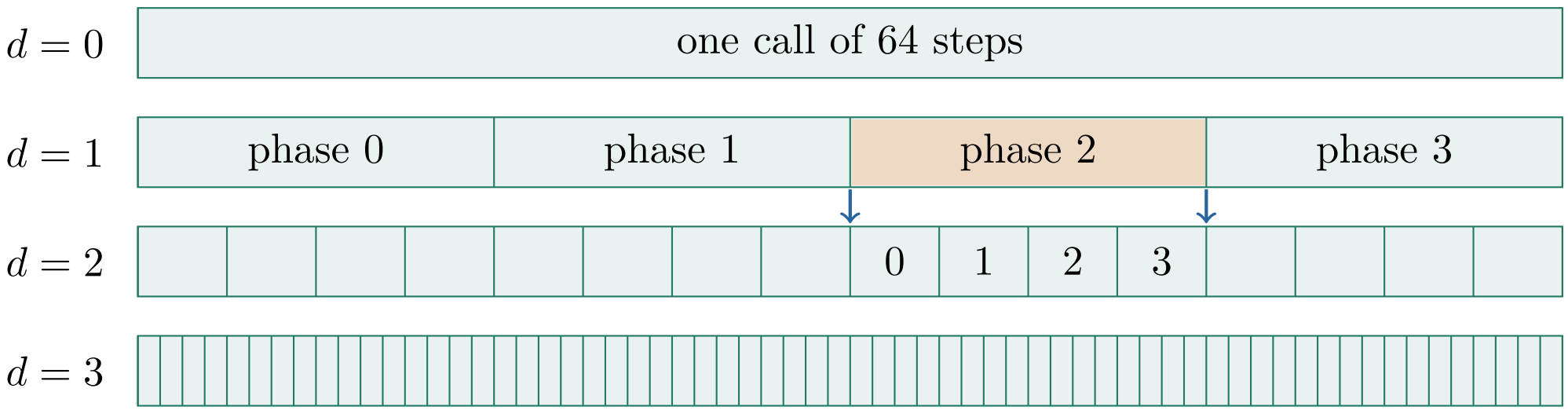
\begin{figure}[htbp]
\centering
\begin{tikzpicture}[x=.75cm,y=-.92cm,font=\small]
\foreach \d/\n in {0/1,1/4,2/16,3/64}{
 \node[anchor=east] at (-.2,\d){$d=\d$};
 \fill[countgreen!10] (0,\d-.32) rectangle (16,\d+.32);
 \foreach \i in {0,...,\n}{\draw[countgreen] ({16*\i/\n},\d-.32)--++(0,.64);}
 \draw[countgreen] (0,\d-.32) rectangle (16,\d+.32);}
\node at (8,0){one call of 64 steps};
\fill[countorange!25] (8.02,.7) rectangle (11.98,1.3);
\foreach \p in {0,...,3}{\node at (4*\p+2,1){phase $\p$};}
\foreach \i in {0,...,3}{\node at (8.5+\i,2){$\i$};}
\draw[countblue,thick,->] (8,1.34)--(8,1.65);
\draw[countblue,thick,->] (12,1.34)--(12,1.65);
\end{tikzpicture}
\caption{At $T=64$ every strip represents rows of 256 columns.
The successive layouts are $1\times256$, $4\times64$, $16\times16$
and $64\times4$. The four children of phase 2 occupy exactly the
highlighted interval. The last strip contains 64 one-step calls.}
\label{fig:dtm-windows}
\end{figure}

\smallskip
\textbf{Rules for the root input.}
We define $C_{\emptyset}^0$, the input configuration of the root call,
using constant rules. The input $x$ occupies positions $T,\ldots,T+n-1$
on the first tape. Since
$n\le2^\ell\le T$, positions $T+j$ for $0\le j<n$ have fixed high
blocks and low block $j$. For each symbol bit we list the indices giving
each value in a low-block domain and use one constant rule per value.
The remaining positions are blank, and each head flag is one only
at position $T$. To initialize these intervals, we split the full window
into halves recursively, splitting only blocks that straddle an interval
boundary. At most two blocks per interval need splitting at each depth,
so each interval is a union of $O(H)$ aligned blocks. Each block fixes
a prefix and hence gives a product domain for a constant rule.
We specify $q_0$ at local position zero by constant rules.

\smallskip
\textbf{Rules for a window call.}
Fix a depth $d=H-r$. In all rules below we leave the path $\omega$
unrestricted. For $r=0$, the low two address bits specify the $4$
positions of each tape. By Lemma~\ref{lem:dtm-operations}(i),  fixed shifts let us 
read all $4$ positions and the state at position
zero $0$ each output position. We implement the transition function
of $\CM$ on these bits using $O_{\CM}(1)$ rows and rules.

For $r>0$, we introduce three groups of rules for each
phase $p\in\{0,1,2,3\}$. They link $C_\omega^p$ to $C_\omega^{p+1}$
through the input and output rows of the child $\omega(p)_2$ at
depth $d+1$. Put $B=4^{r-1}=2^{2r-2}$. We describe the rules for
one tape, except for the state, which is common to all tapes.
\begin{enumerate}
  \item \textbf{Window selection.}
  We apply Lemma~\ref{lem:dtm-operations}(ii) to the head flags in
  $C_\omega^p$. With $2r-2$ rows and rules we obtain at every position
  the OR of the flags in its block of length $B$. For each of the
  sixteen possible block numbers, we introduce rules replacing the
  four block bits by that number, as in Lemma~\ref{lem:dtm-operations}(i).
  This makes all sixteen results available at every position.

  Exactly one block $\beta$ contains the head. We use a fixed Boolean
  function of the sixteen results to define thirteen indicator rows,
  one for each $w\in\{0,\ldots,12\}$. The row for $w$ contains a $1$
  throughout the call's interval precisely when $w=\min(\beta-1,12)$.
  Both groups of rules below read these same indicators.

  \item \textbf{Child input.}
  We define the input symbols and head flags of $\omega(p)_2$ by
  copying four consecutive blocks from $C_\omega^p$. For child block
  $c\in\{0,1,2,3\}$ and offset $0\le u<B$, the desired copy for
  window start $w$ is
  \begin{equation}\label{eq:dtm-window-copy}
   \underbrace{\omega\,(p)_2\,(c)_2\,(u)_{2r-2}}_{\text{child column}}
   \quad\longleftarrow\quad
   \underbrace{\omega\,(w+c)_4\,(u)_{2r-2}}_{\text{parent column}} .
  \end{equation}
  The window start depends on the head position, but each rule must
  specify a fixed shift. For fixed $p,c$ we therefore introduce a read
  for each of the thirteen possible starts. Each read replaces the
  four bits $(p)_2(c)_2$ by $(w+c)_4$, preserving the path and offset.
  For each symbol bit and head flag we take the OR of the thirteen
  candidate bits, each conjoined with its indicator.
  Separate rules copy the state from local position zero of the parent
  to local position zero of the child by changing only the phase bits.

  \item \textbf{Next parent configuration.}
  We define $C_\omega^{p+1}$ from $C_\omega^p$ and the output rows
  of $\omega(p)_2$. For each parent block $q$ and each start $w$
  with $w\le q<w+4$, we introduce a read of child block $c=q-w$
  by reversing the replacement in~\eqref{eq:dtm-window-copy}.
  For the remaining starts the candidate is the old value in
  $C_\omega^p$. We use the indicators from step~1 to select among
  these candidates for each symbol bit and head flag and copy the
  output state of the child to local parent position $0$.
\end{enumerate}
Finally, we designate as output the bit testing whether the state
in $C_{\emptyset}^4$ equals $q_{\mathrm{acc}}$.

\smallskip
\textbf{Evaluation order and correctness.}
The rules have been fixed now. To see that the cell dependencies are acyclic,
start with the root input and evaluate each call as follows:
A one-step call depends only on its input. For a longer call, consider
the phases in order $p=0,1,2,3$. Once $C_\omega^p$ is available, all
indicators and all candidate reads for the child input can be evaluated.
Evaluate the child recursively, then compute $C_\omega^{p+1}$.
Every read of a child output in this last step refers to the completed
child of phase $p$. Different phases define disjoint intervals of the
child input rows.

By induction on $r$, the output rows of each call give the configuration
after $4^r$ steps. The base case implements one transition of $\CM$.
In each phase the indicators select the same window for the input
and the return, so by induction the phase implements $P_{4^r}$.
Lemma~\ref{lem:dtm-phases} gives the claim after four phases.
Thus the output bit is one exactly when $\CM$ accepts $x$ within $T$ steps.

\smallskip
\textbf{Size bound.}
At a fixed depth the rules leave the path $\omega$ unrestricted,
so they serve all calls at that depth. There are constantly many
phases, blocks and candidate windows per tape. Apart from the block
ORs, each depth thus uses $O_{\CM}(1)$ rows and rules. Including
the ORs and the $O_{\CM}(H)$ initialization rules, the total is
$O_{\CM}(H)+\sum_{r=0}^H O_{\CM}(r+1)=O_{\CM}(H^2).$
\end{proof}

We are ready for the final proof.

\begin{proof}[Proof of Theorem~\ref{thm:dtm-unified-reduction}]
Set $s=k-1$, $\ell=\lceil\log n\rceil+2$ and $H=\lceil s\log_4 n\rceil$.
Then $4^H$ is the required time bound. Since $s\ge2$,
\[
  2H+2\le s\log n+4\le s\ell,
  \qquad H\ge\lceil\log n\rceil\ge2,
  \qquad \ell\le 2H .
\]
Apply Lemma~\ref{lem:dtm-packed} and translate the resulting spreadsheet
by Lemma~\ref{lem:dtm-compile}. Thus $\tau(\CI)<\infty$ exactly when
$\CM$ accepts $x$ within $4^H$ steps. As $H=\Theta(k\log n)$ and
$2^\ell=\Theta(n)$, the counts and the encoding of
Remark~4.9 give
\[
\begin{aligned}
 |W|+|\CE|&=O_\CM(H^2)=O_\CM(k^2\log^2 n),\\
 \|\CI\|&=O_\CM\bigl(H^2 k2^\ell\log k+H^2\log(H+1)\bigr)
          =O_\CM(n k^3\log k\,\log^2 n).
\end{aligned}
\]

To generate the system on a multitape machine, compute $H$ by
comparing powers of four with $n^s$ using $O(H)$-bit integers.
Enumerate depths, phases, block cases and bit positions. The path
$\omega$ is free in the rules, so this loop never enumerates calls.

The resulting polynomial-size list of rule descriptions, with input
domains specified by the symbol bit to test, suffices to number all
locations and compute the shifts and their checksums in time
polynomial in $H$ for fixed $\CM$. For each location and schema
write its domain one block at a time, iterating over $2^\ell$ words
per block. Fixed bit tests cost polynomial time in $H$ per word.
For a low-block input domain scan $x$ sequentially as the index
increases. This takes $O_\CM(k2^\ell H^{c_0})$ time in total for an
absolute constant $c_0$, hence $O_\CM(n(k\log n)^c)$ for some
absolute constant $c$.
\end{proof}

\section{Complexity consequences}
\label{sec:register-complexity}

In this section, we prove our main complexity results.
As the first step, we combine Theorem~\ref{thm:dtm-unified-reduction} with Lemma~\ref{lem:matrix-size} and Theorem~\ref{thm:compiler-matrix} to obtain a reduction from the acceptance problem of Turing
machines to the \WLDistinguishing{} problem.

\begin{corollary}
\label{cor:dtm-wl-reduction}
  There is an algorithm that, given $k\geq3$, a deterministic multitape
  Turing machine $\CM$, and input word $x\in\{0,1\}^n$ with $n\geq3$,
  computes a graph pair $(\widetilde G_0,\widetilde G_1)$ whose total
  numbers of vertices and edges, denoted by $N$ and $E$, satisfy
  \begin{equation}\label{eq:dtm-unified-graph-resources}
    N+E=O_\CM(nk^4(\log n)^3),
  \end{equation}
  and the graphs are distinguished by $k$-WL if and only if $\CM$
  accepts $x$ within $T$ steps, where $T$ is the smallest power of 4
  with $T\geq n^{k-1}$.

  Moreover, the algorithm can be implemented in time
  $O_\CM(n\cdot(k\log n)^c)$ for some constant $c$ on a deterministic multitape Turing machine..
\end{corollary}

\begin{proof}
We apply the matrix compiler (Theorem~\ref{thm:compiler-matrix}) to the system $\CI$ in Theorem~\ref{thm:dtm-unified-reduction}.
By Theorems~\ref{thm:game-wl} and~\ref{thm:compiler-matrix}, the resulting graph pair $(\widetilde{G}_0,\widetilde{G}_1)$ is distinguished by $k$-WL if and only if $\tau(\CI)<\infty$,
which is further equivalent to $\CM$ accepting $x$ within $T$ steps.

For every $e \in \CE$, the matrix $B_e$ is a submatrix of $B$ (defined in Fact~\ref{fact:check-matrix}), and hence $\operatorname{nnz}(B_e)=O(2^\ell k\ell)$ by Fact~\ref{fact:check-matrix}.
Substitution to~\eqref{matrix:eq:size-param} yields
\[
 S=O\!\left(2^\ell k|W|+2^\ell k^2\ell|\CE|\right),\qquad N+E=O(S).
\]
Together with the bounds
\[
 \ell=\Theta(\log n),\qquad 2^\ell=\Theta(n),\qquad
 |W|+|\CE|=O_\CM(k^2(\log n)^2)
\]
in Theorem~\ref{thm:dtm-unified-reduction}, we have $S=O_\CM(nk^4(\log n)^3)$, proving the graph-size bound.

The time to generate $\CI$ is $O_\CM(n(k\log n)^{c_0})$ for some
constant $c_0$ by Theorem~\ref{thm:dtm-unified-reduction}, and the matrix compiler takes
$\widetilde O(\|\CI\|+S)$ time by Lemma~\ref{lem:matrix-size}.
Both construction times are controlled by the desired $O_\CM(n\cdot(k\log n)^c)$.
\end{proof}

Using the last corollary, we can now prove Theorems~\ref{thm:main-runtime} and~\ref{thm:main-xp-exptime}.

\mainwlcomplexity*
\begin{proof}
The standard WL algorithm gives membership in \XP{} and \EXPTIME{}~\cite{IL1990}.
For \EXPTIME{} membership, dimensions exceeding the graph order can be
handled by isomorphism testing through brute-force.

\paragraph{\XP-hardness.}
Let $(L,\kappa)$ be a parameterized problem in \XP{} (see, e.g., \cite{FlumG06}).
There are a fixed deterministic multitape machine $\CM$ and computable
positive integer-valued functions $f,g$ such that $\CM$ decides $L$
within $f(b)n^{g(b)}$ steps on an input $x$ of length $n\geq3$ and
parameter $b=\kappa(x)$. Let
\[
 k \coloneqq 1+g(b)+\lceil\log_2 f(b)\rceil.
\]
Since $n\geq3$, we have $n^{k-1}\geq f(b)n^{g(b)}$.
Apply Corollary~\ref{cor:dtm-wl-reduction} to $k,\CM$ and $x$.
The construction time is bounded by $F(b)n(\log n)^d$ for computable function $F$ and an absolute constant $d$.
The parameter $k$ of the \WLDistinguishing{} problem depends only on $b$, and the
graph pair is distinguished by $k$-WL if and only if $\CM$ accepts $x$.
This is an fpt many-one reduction.

\paragraph{\EXPTIME-hardness.}
Let $L\in\EXPTIME{}$. There is a deterministic multitape machine $\CM$
deciding $L$ within $2^{p(n)}$ steps, where $p$ is a polynomial on $n$.
For an input $x$ of length $n\geq3$, put
\[
 k \coloneqq 1+\left\lceil\frac{p(n)}{\log_2n}\right\rceil.
\]
Then
\[
 n^{k-1}=2^{(k-1)\log_2n}\geq2^{p(n)}.
\]
Apply Corollary~\ref{cor:dtm-wl-reduction} to $k,\CM$ and $x$.
The construction time is bounded by $O_\CM(n(k\log n)^d)=n^{O(1)}$
The resulting graph pair is distinguished by $k$-WL if and only if $\CM$ accepts
$x$. This is a polynomial-time many-one reduction.
\end{proof}

\begin{theorem}\label{thm:register-exponential}
\laxarchive{ExponentialLowerBound}
There is a constant $\varepsilon>0$ such that no deterministic multitape Turing machine decides \WLDistinguishing{} in time $O(2^{\varepsilon N^{1/5}})$, where $N$ is the total order of the input graphs.
\end{theorem}

\begin{proof}
By the deterministic time hierarchy theorem~\cite{HS,AB}, there is a language
\[
 L\in\mathsf{DTIME}(2^n)\setminus\mathsf{DTIME}(2^{n/2}),
\]
where $n$ is the length of input $x$ for $L$.
Fix a deterministic multitape machine $\CM$ deciding $L$ within
$C_0 2^n$ steps for some constant $C_0$.
For an input $x$ of length $n\geq3$, define
\[
 k \coloneqq 1+\left\lceil\frac{n+\log_2C_0}{\log_2n}\right\rceil.
\]
Then $n^{k-1}\geq C_0 2^n$ and $k=O_\CM(n/\log n)$.
Apply Corollary~\ref{cor:dtm-wl-reduction} to $k,\CM,x$.
The output graph pair has a total number of vertices and edges
\[
 N+E=O_\CM(nk^4(\log n)^3)=O_\CM(n^5/\log n)
\]
and can be constructed in time $O_\CM(n(k\log n)^d)=n^{O(1)}$.
It is distinguished by $k$-WL if and only if $x\in L$.

In particular, $N\leq Cn^5$ for some constant $C$.
Choose $\varepsilon=1/(4C^{1/5})$.
Suppose an algorithm decides \WLDistinguishing{} in $O(2^{\varepsilon N^{1/5}})$
time. Then we can decide $L$ in time
\[
 n^{O(1)}+O(2^{\varepsilon N^{1/5}})
 \leq n^{O(1)}+O(2^{n/4})
 =O(2^{n/2}),
\]
which contradicts the choice of $L$.
\end{proof}

\mainruntimelowerbound*
\begin{proof}
It suffices to consider rational $0<\varepsilon\leq1/2$.
By the deterministic time hierarchy theorem~\cite{HS,AB}, choose
\[
 L\in\mathsf{DTIME}(n^{k-1})\setminus
       \mathsf{DTIME}(n^{k-1-\varepsilon/2}).
\]
Fix a deterministic multitape Turing machine $\CM$ deciding $L$ within $n^{k-1}$ steps, and let $x \in \{0,1\}^n$ denote an input word.
Apply Corollary~\ref{cor:dtm-wl-reduction} to $k,\CM$ and $x$.
The resulting graph pair $(\widetilde{G}_0,\widetilde{G}_1)$ has total number of vertices and edges
\[
 N+E=O_{\CM,k}(n(\log n)^3)
\]
and can be constructed in time $O_{\CM,k}(n(\log n)^d)$ for some constant $d$.
The graph pair is distinguished by $k$-WL if and only if $x\in L$.

Suppose a deterministic multitape Turing machine decides \kWLDistinguishing{} in time $O(N^{k-1-\varepsilon})$.
Then $L$ can be decided in time
\[
 O_{\CM,k}\!\left(n(\log n)^d+
   n^{k-1-\varepsilon}(\log n)^{3(k-1-\varepsilon)}\right)
 =O(n^{k-1-\varepsilon/2}),
\]
contradicting the choice of $L$.
\end{proof}

\section{Homomorphism witnesses}
\label{sec:hom-patterns}

By~\cite{dvorak_recognizing_2010,DGR}, $k$-WL distinguishes colored graphs
$G,H$ if and only if some colored graph $F$ of treewidth at most $k$ has
$\hom(F,G)\neq\hom(F,H)$, where $\hom(F,G)$ counts the color-preserving
homomorphisms $F\to G$. The proof applies verbatim to vertex-colored
graphs, see also~\cite{dawar_lovasz-type_2021}. We call such an $F$ a
\emph{witness}. For graph pairs obtained by the compiler of
Section~\ref{sec:graph-compiler}, we relate the order of witnesses to
the size of contradiction trees of the underlying parity system. The
two directions use the sweeps and the seed descriptions from
Subsections~\ref{subsec:spoiler-strategy} and~\ref{subsec:dup-strategy},
respectively. We then apply this relation to prove
Theorem~\ref{thm:main-witness-size}.

For Subsections~\ref{subsec:hom-witness} and~\ref{subsec:hom-converse},
let us fix $k\geq3$, $\ell\geq1$, an implicit parity
system $\CI=(W,\mathfrak C,(\mathfrak C_v)_{v\in W},\CE,\iota)$ with
coordinate set $\mathfrak C=[k]\times\F^\ell$
(Definition~\ref{def:implicit-parity-system}), and the colored graphs
$G_0,G_1$ it compiles to (Subsection~\ref{subsec:graph-construction}).

\subsection{Contradiction trees give patterns}
\label{subsec:hom-witness}

Recall from Subsection~\ref{sec:parity-basics} that $\CI$ is also viewed
as a parity system $(V,\CH,K_0)$, with variable set~$V$, equations
$\CH\subseteq\binom{V}{2}\cup\binom{V}{3}$, initial facts
$K_0\subseteq V\times\F$, and facts $K_r$ known after round $r$ (\cref{eq:kr}).

Derivation and contradiction trees are those of
Definition~\ref{def:contradiction-trees}. By Lemma~\ref{lem:contradiction-trees},
$\tau(\CI)$ is their minimum contradiction height; $S(\CI)$ is their
minimum contradiction size, as in~\eqref{eq:contradiction-size}.

The disjoint-subtree requirement in the definition gives two independent
copies of a derivation whenever its fact is used twice. This is what makes
contradiction trees exponentially larger than $\tau(\CI)$ in
Subsection~\ref{subsec:hom-exponential}. Figure~\ref{fig:contradiction-tree}
shows an example for the one-way gate~\eqref{eq:stall}, whose four
equations we label $h_1,\ldots,h_4$ in the order displayed there.

\begin{figure}
\centering
\[
 \frac{\displaystyle
   \raisebox{\dimexpr\dp\strutbox-\depth\relax}{$\displaystyle
   \frac{\displaystyle
     \frac{\displaystyle
       \frac{\strut X=0}{\strut A=0}\;\text{\scriptsize\color{blue!60!black}by $h_1$}
       \qquad
       \frac{\strut X=0}{\strut B=0}\;\text{\scriptsize\color{blue!60!black}by $h_2$}
     }{\strut Z=0}\;\text{\scriptsize\color{blue!60!black}by $h_3$}
   }{\strut Y=0}\;\text{\scriptsize\color{blue!60!black}by $h_4$}
   $}\qquad\strut Y=1
 }{\strut\bot\text{ at }Y}\;\text{\scriptsize\color{blue!60!black}conflict}
\]
\caption{A contradiction tree of size $8$ for the equations of the
one-way gate~\eqref{eq:stall} together with the initial facts $X=0$
and $Y=1$. The root $\bot$ is at the bottom, with premises above
their conclusions and initial facts at the leaves. The two copies
of $X=0$ show that every use of a premise is derived separately.}
\label{fig:contradiction-tree}
\end{figure}

For a variable $X_{v,a}$, an \emph{$X_{v,a}$-port} in a colored
graph is a family $(p_c)_{c\in\supp(a)}$ of distinct vertices,
where $p_c$ has color $\vcoord{v,c}$. A homomorphism $\varphi$
to $G_1$ maps $p_c$ to some $\vcoord{v,c}[s_c]$, and
$\sum_{c\in\supp(a)}s_c$ is its \emph{port value}. For a graph whose
colors occur in $G_0$, the \emph{zero map} sends every vertex to
the all-zero vertex of its color class in $G_0$.
For a definition of tree decompositions and width, see \cref{def:one-vertex-td}.

\begin{lemma}[Equation gadgets]\label{lem:equation-gadget}
Let $\eta$ be an equation of schema $e$ at an allowed address $a$.
There is a colored graph $E_\eta$ with pairwise disjoint ports at the
variables of $\eta$ and the following properties.
\begin{enumerate}[label=(\alph*)]
\item\label{item:gadget-sum} Under every homomorphism $E_\eta\to G_1$, the port values sum to zero.
\item\label{item:gadget-zero} The zero map of $E_\eta$ is a homomorphism $E_\eta\to G_0$.
\item\label{item:gadget-size} $|V(E_\eta)|\leq 2k^2+9k+2$.
\item\label{item:gadget-width} The graph $E_\eta$ has a tree decomposition of width at
most $k$ such that for every port some bag contains all its vertices.
\end{enumerate}
\end{lemma}

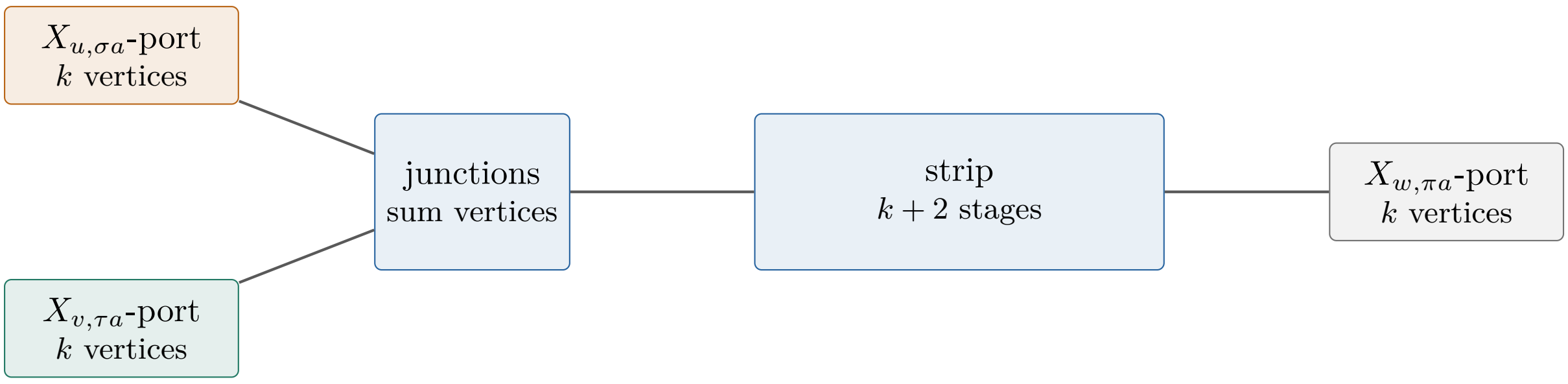
\begin{figure}
\centering
\resizebox{\linewidth}{!}{%
\begin{tikzpicture}[x=1cm,y=1cm]
\node[counter first,minimum width=24mm] (uport) at (0,1.4)
 {$X_{u,\sigma a}$-port\\[-1pt]\footnotesize $k$ vertices};
\node[counter second,minimum width=24mm] (vport) at (0,-1.4)
 {$X_{v,\tau a}$-port\\[-1pt]\footnotesize $k$ vertices};
\node[counter main,minimum width=20mm,minimum height=16mm] (junc) at (3.6,0)
 {junctions\\[-1pt]\footnotesize sum vertices};
\node[counter main,minimum width=42mm,minimum height=16mm] (strip) at (8.6,0)
 {strip\\[-1pt]\footnotesize $k+2$ stages};
\node[counter end,minimum width=24mm] (wport) at (13.6,0)
 {$X_{w,\pi a}$-port\\[-1pt]\footnotesize $k$ vertices};
\draw[counter link] (uport) -- (junc);
\draw[counter link] (vport) -- (junc);
\draw[counter link] (junc) -- (strip);
\draw[counter link] (strip) -- (wport);
\end{tikzpicture}%
}
\caption{For a ternary equation $\eta\colon X_{u,\sigma a}+X_{v,\tau a}+X_{w,\pi a}=0$,
the junctions in $E_\eta$ combine the labels of the $u$- and $v$-ports
coordinate by coordinate. The strip carries the parity of the sum
labels to the $w$-port. For a binary equation, a strip joins the two
argument ports directly. See Figure~\ref{fig:binary-encoding} for the
structure of the strip.}
\label{fig:equation-gadget}
\end{figure}

\begin{proof}
Put $\mathfrak I=\supp(a)$. Take the subgraph of $G_0$ consisting
of the all-zero vertices of the track and update classes at
coordinates $c\in\mathfrak I$, with one all-zero mask vertex
at every stage of $e$. At the ends of the tracks, use the boundary
vertices specified in item~\ref{item:graph-tracks}. For a ternary
schema, also include the all-zero junction and both input coordinate
vertices at every $c\in\mathfrak I$, as in item~\ref{item:graph-junctions}.
Use the edges between these vertices in $G_0$. This defines $E_\eta$
and its argument ports and gives~\ref{item:gadget-zero}.

Let $\varphi\colon E_\eta\to G_1$ be a homomorphism. In its image, each
update label has the two adjacent track labels as its components.
The edge to the stage's mask vertex forces the sum of those
components to be the mask entry at $c$. The mask label belongs to
$\operatorname{rowspan}(B_e)$, and $a\in\ker B_e$ by
\eqref{eq:schema-code}. Hence the sums of the track labels at
indices $h-1$ and $h$ agree for every stage $h$, by the computation in
\eqref{proof:eq:parity-transport}. For a ternary schema, the initial
track labels are the sum labels, so their sum equals the sum of the
two input port values by the junction edges. For a binary schema,
index $0$ already gives the first port value. In both cases the sum
at index $k+2$ is the last port value, giving~\ref{item:gadget-sum}.
The strip uses $(k+3)k$ track vertices, including its ends, $(k+2)k$
update vertices, and $k+2$ mask vertices. In the ternary case the
junctions and the two input ports add $3k$ vertices. This gives
\ref{item:gadget-size}.

For~\ref{item:gadget-width}, use the sweep of
Lemma~\ref{proof:lem:rowspace-transport} to form bags. Begin a stage
with a bag containing its $k$ incoming track vertices. Replace each
track vertex by its update vertex in turn, using a bag containing both
before dropping the track vertex. Attach a bag with all $k$ updates
and the mask to the bag of updates. Then replace the updates one at a
time by the outgoing track vertices, again including both vertices
in the bag for each replacement. Concatenate the resulting bag paths
at the track bags between successive stages. Each strip edge is
covered, the bags containing any one vertex are connected, and each
bag has at most $k+1$ vertices.

In the ternary case, attach a path from the initial track bag to a
bag of the $k$ junction vertices, using the same coordinate-by-coordinate
replacements between the sum vertices and the junctions. From the
junction bag, attach one path of replacements to each input port.
These paths cover the junction edges. The junction bag connects the
bags containing each junction vertex, and the paths end in bags
containing the two input ports. Thus each argument port is contained
in a bag of the resulting width-$k$ decomposition.
\end{proof}

\begin{lemma}[A contradiction tree gives a pattern]\label{lem:tree-pattern}
For every contradiction tree $D$ of $\CI$ there is a colored graph $F_D$
of treewidth at most $k$ with
\[
 \hom(F_D,G_0)>0=\hom(F_D,G_1),\qquad
 |V(F_D)|\leq(2k^2+9k+2)|D|.
\]
\end{lemma}
\begin{proof}
\emph{Gluing} two disjoint colored graphs at $X$-ports $(p_c)_c,(p'_c)_c$
identifies $p_c$ with $p'_c$ for every $c$. Given tree decompositions
with a bag containing the port in each graph, join these two bags
by an edge after the identification. Every identified vertex lies in
both bags, so its bags remain connected. The bag sizes are preserved.

By induction on a derivation tree $T$ of $(X,b)$, build a colored graph
$P_T$ with an $X$-port such that every homomorphism $P_T\to G_1$ gives
it port value $b$, the zero map
of $P_T$ is a homomorphism to $G_0$, and $|V(P_T)|\leq(2k^2+9k+2)|T|$.
We also maintain a tree decomposition of width at most $k$ with a bag
containing the $X$-port. For a single node with $X=X_{v,a}$ and
$b=\iota(v)$, take the $k$ isolated port vertices in one bag. By
item~\ref{item:graph-boundary}, their port value in $G_1$ is $\iota(v)$
because $a$ has one coordinate in the first block.
Otherwise, let $\eta$ be the equation used at the root and glue
$E_\eta$ to $P_{T_Y}$ at the $Y$-port for each child tree $T_Y$ of a
fact $(Y,b_Y)$. Lemma~\ref{lem:equation-gadget} gives a port bag for each
gluing and enforces the $X$-port value $\sum_Y b_Y=b$. The $X$-port bag
of $E_\eta$ stays in the decomposition. The zero maps agree on the
identified vertices, and the size is at most the sum of the sizes of
the gadget and the child graphs. For $D$ with
children $T_0,T_1$ of $(X,0),(X,1)$, glue $P_{T_0}$ and $P_{T_1}$ at
their $X$-ports to get $F_D$. A homomorphism to $G_1$ would give the port
both values, so $\hom(F_D,G_1)=0$. The zero map is a homomorphism to
$G_0$, and gluing the two decompositions gives width at most $k$.
\end{proof}

By the homomorphism characterization of $k$-WL,
Lemma~\ref{lem:tree-pattern} also shows that a conflict in $\CI$
implies that $k$-WL distinguishes $G_0$ and $G_1$.
Theorem~\ref{thm:spoiler-win} gives a bound on the number of game rounds.

\subsection{Patterns give contradiction trees}
\label{subsec:hom-converse}
The exposure bounds and seed descriptions of Subsection~\ref{subsec:dup-strategy}
give the converse translation
(Theorem~\ref{thm:pattern-tree}). Together with Lemma~\ref{lem:tree-pattern},
this shows that the minimum witness order and the minimum contradiction
tree size agree up to a factor depending only on $k$.
Throughout, recall that $G_0,G_1$ partition into \emph{color classes}
(e.g.\ a coordinate class $\vcoord{v,c}$ or a mask class $\vmask{e,h}$,
Subsection~\ref{subsec:graph-construction}), each with its own color,
and that which classes are adjacent does not depend on $\varepsilon$
(only which vertices within a class survive does). Let $G$ be the
colored graph whose vertices are these classes, each given its class's
color, with an edge between two classes exactly when $G_0$
(equivalently $G_1$) has an edge between them. Sending every vertex of
$G_\varepsilon$ to its class is then a color-preserving homomorphism
$G_\varepsilon\to G$, for $\varepsilon\in\F$.

A colored graph $F$ is \emph{admissible} if $F$ admits a homomorphism
to $G$; equivalently, the color of every vertex of $F$ is the color of
some class, and every edge of $F$ joins two adjacent classes. If $F$
is not admissible, some vertex or edge of $F$ cannot be mapped at all,
so $\hom(F,G_0)=\hom(F,G_1)=0$ trivially.

\begin{lemma}[Affine dichotomy]\label{prop:affine-hom}
For every colored graph $F$, $\hom(F,G_1)\in\{0,\hom(F,G_0)\}$.
\end{lemma}
\begin{proof}
If $F$ is not admissible, $\hom(F,G_0)=\hom(F,G_1)=0$. Otherwise fix
the homomorphism $\pi\colon F\to G$ sending every vertex to its class.
Since $G_\varepsilon\to G$ sends each vertex to its own class, every
homomorphism $\phi\colon F\to G_\varepsilon$ satisfies $\phi(p)\in\pi(p)$
for all $p\in V(F)$, i.e.\ lies over $\pi$; conversely, any such $\phi$
is a homomorphism to $G_\varepsilon$ as soon as it respects the edges
of $F$, since $\pi$ already respects those of $G$.

Identify the vertices of each class with their bracketed value; the
class $\pi(p)$ of $G_0$ is then a linear subspace $U_p$ of some
$\F^m$, and the corresponding class of $G_1$ is $U_p+o_p$ for an
offset $o_p$ that is $\iota(v)$ on initialized coordinate classes in
the first block and $0$ otherwise (item~\ref{item:graph-boundary}).
Every edge of $F$ imposes the same homogeneous linear condition on its
endpoints' bracketed values in $G_0$ and in $G_1$
(items~\ref{item:graph-junctions}--\ref{item:graph-generators}), since
this condition only depends on the edge $\pi(p)\pi(q)$ of $G$ it
realizes. Writing $x_p=y_p+\varepsilon o_p$ for the bracketed value of
$\phi(p)$, the homomorphisms $\phi$ over $\pi$ correspond to the
solutions $y\in\prod_pU_p$ of a linear system $My=\varepsilon b$ with
$M,b$ independent of $\varepsilon$. Hence $\hom(F,G_0)=|\ker M|$ and
$\hom(F,G_1)$ is $0$ or $|\ker M|$.

A similar dichotomy, obtained by fixing a homomorphism to a connected
base graph and solving a linear system over $\F$ for its lifts, is
Theorem~3.13 of~\cite{roberson_oddomorphisms_2026}.
\end{proof}

\begin{definition}[One-vertex tree decomposition]\label{def:one-vertex-td}
A \emph{tree decomposition} of a colored graph $F$ is a tree $T$
together with bags $\beta(t)\subseteq V(F)$ for $t\in V(T)$ such that
\begin{enumerate}[label=(\roman*)]
\item\label{item:td-edge} every edge of $F$ lies in some bag $\beta(t)$, and
\item\label{item:td-subtree} for every $p\in V(F)$, the nodes $t$ with $p\in\beta(t)$ induce a nonempty subtree of $T$.
\end{enumerate}
Its \emph{width} is $\max_{t\in V(T)}|\beta(t)|-1$, and the
\emph{treewidth} $\operatorname{tw}(F)$ is the minimum width of a tree
decomposition of $F$. Rooted at
$\rho\in V(T)$, it is \emph{one-vertex} if $\beta(\rho)=\emptyset$ and
every other node $t$, with parent $s$, satisfies
$\beta(t)\setminus\beta(s)=\{p_t\}$ for a single vertex $p_t$.
\end{definition}

Every graph of treewidth at most $k$ has a one-vertex tree
decomposition of width at most $k$. Indeed, root a width-$k$ decomposition
below a new empty bag. Along every edge from a parent to a child,
interpolate by deleting the vertices absent from the child bag one at
a time, then adding the vertices absent from the parent bag one at a
time. This preserves the decomposition properties and the width
bound. Contract every edge to a child bag contained in its parent
bag, keeping the parent bag. This preserves the decomposition
properties because the retained bag contains every vertex of the
contracted bag. By~\ref{item:td-subtree}, for each
grandchild the vertices it shares with the parent were also in the
contracted bag, so the contraction preserves the set of vertices
introduced at the grandchild. The remaining non-root bags each
introduce one vertex.

In a one-vertex tree decomposition, $t\mapsto p_t$ is a bijection from
the non-root nodes to $V(F)$: by~\ref{item:td-subtree} and
$\beta(\rho)=\emptyset$, the nodes containing a given $p\in V(F)$ form
a nonempty subtree missing $\rho$, whose node closest to $\rho$ is the
unique $t$ with $p_t=p$. Also $\beta(t)\setminus\{p_t\}\subseteq\beta(s)$
for the parent $s$ of $t$, since $p_t$ is the only element of
$\beta(t)$ outside $\beta(s)$.

Fix such a decomposition $(T,\rho,\beta)$ of $F$, of width at most
$k$. Delete $\rho$ and identify every
other node with the vertex it introduces, turning $T$ into a rooted
forest on $V(F)$. Write $\beta(p)$ for the bag of $p\in V(F)$ and
$\beta^-(p)=\beta(p)\setminus\{p\}$; then $|\beta(p)|\leq k+1$,
$\beta^-(p)\subseteq\beta(q)$ for the parent $q$ of $p$. Every edge of
$F$ joins some $p$ to a vertex of $\beta^-(p)$. Indeed, the nodes
introducing its endpoints are ancestors of a common bag, and the
earlier endpoint belongs to the bag introducing the later one by
\ref{item:td-subtree}. For $S\subseteq V(F)$, let
$\mathcal A(S)$ be the set of colors of the vertices in $S$; we reuse the
coordinate sets $\mathfrak I_v(\mathcal A(S))$, $\mathfrak I_e(\mathcal
A(S))$, exposed variables and equations $\Var(\mathcal A(S))$, $\Eqs(\mathcal
A(S))$ of Definition~\ref{def:pebbled-coordinates}, and the bounds of Lemma~\ref{lem:exposed-variables}, which apply here since every bag has
size at most $k+1$. We write $\Var(S) \coloneqq \Var(\mathcal A(S))$, $\Eqs(S) \coloneqq \Eqs(\mathcal
A(S))$ for brevity.

\begin{lemma}[Local realization]\label{lem:local-realization}
Let $F$ be admissible, and let $\alpha_p\colon \Var(\beta(p))\to\F$, for
$p\in V(F)$, satisfy
\begin{enumerate}[label=(\roman*)]
\item\label{item:real-agree} $\alpha_p$ agrees with $\alpha_q$ on $\Var(\beta^-(p))$ whenever $q$ is the parent of $p$;
\item\label{item:real-eq} $\alpha_p$ satisfies every equation of $\Eqs(\beta(p))$;
\item\label{item:real-init} $\alpha_p$ agrees with $K_0$.
\end{enumerate}
Then there is a homomorphism $F\to G_1$.
\end{lemma}
\begin{proof}
Write $\CA_p=\mathcal A(\beta(p))$ and
$\CA_p^-=\mathcal A(\beta^-(p))$. In top-down order, construct a seed
description $\CD_p$ for $\CA_p$ realizing $\alpha_p$, as in
Definition~\ref{def:seed-description}. If $p$ has a parent $q$,
restrict the seeds of $\CD_q$ to the coordinate sets for $\CA_p^-$
and keep the masks, as in the restriction rule in
Subsection~\ref{subsec:dup-strategy}. This realizes
$\alpha_p|_{\Var(\CA_p^-)}$ by~\ref{item:real-agree}. At a root start
with empty seeds and zero masks. If the color of $p$ belongs to
$\CA_p^-$, this already gives $\CD_p$. Otherwise, apply the seed
extension in Section~\ref{sec:dup-response} with $\alpha'=\alpha_p$,
using~\ref{item:real-eq} and~\ref{item:real-init}. It applies since
$|\CA_p^-|\leq k$ and preserves the map on the retained colors.

Let $\psi(p)=f_{\CA_p,\CD_p}(0_p)$, where $0_p$ denotes the all-zero
vertex of the color of $p$ in $G_0$, and $f_{\CA_p,\CD_p}$ is the
bijection from~\eqref{eq:duplicator-bijection}. For $q\in\beta^-(p)$,
every step from the bag introducing $q$ to the bag introducing $p$
retains the color of $q$. Hence $f_{\CA_p,\CD_p}(0_q)=\psi(q)$.
For each edge $qp$ of $F$, choose its endpoint $p$ with
$q\in\beta^-(p)$. By admissibility, the classes of $q$ and $p$ are
adjacent, and their all-zero vertices are adjacent in $G_0$ by the
edge definitions in Subsection~\ref{subsec:graph-construction}.
Lemma~\ref{lem:class-maps} then gives $\psi(q)\psi(p)\in E(G_1)$.
Thus $\psi$ is a homomorphism $F\to G_1$.
\end{proof}

\begin{theorem}\label{thm:pattern-tree}
\laxarchive{RowSpaceCompiler}
Let $F$ be a colored graph with a one-vertex tree decomposition of width
at most~$k$ such that $\hom(F,G_0)\neq\hom(F,G_1)$. Then $\CI$ has a
contradiction tree with at most $5|V(F)|+1$ nodes.
\end{theorem}
\begin{proof}
Use the notation above. By Lemma~\ref{prop:affine-hom}, $F$ is admissible
and $\hom(F,G_1)=0$.

\emph{The system $\mathcal L$.} Consider pairs $(p,\gamma)$ with $p\in
V(F)$, $\gamma\in \Var(\beta(p))$, and let $\sim$ be the equivalence
relation generated by declaring $(p,\gamma)\sim(q,\gamma)$ whenever
$q$ is the parent of $p$ and $\gamma$ is inherited by $p$ from $q$,
i.e.\ $\gamma\in \Var(\beta^-(p))$; write $[p,\gamma]$ for the class.
The linear system $\mathcal L$ over $\F$ has these classes as variables and the
following equations: for every $p$ and every
equation $\gamma_1+\cdots+\gamma_m=0$ of $\Eqs(\beta(p))$, the
\emph{nonunit equation} $[p,\gamma_1]+\cdots+[p,\gamma_m]=0$; for every
$p$ and $\gamma=X_{v,a}\in \Var(\beta(p))$ with $\iota(v)\in\F$, the
\emph{unit equation} $[p,\gamma]=\iota(v)$. Say these equations are
\emph{contributed} at $p$.

\emph{Homes.} For a variable $x$ of $\mathcal L$, the set $N(x)$ of
vertices $p$ with $x=[p,\gamma]$ for some $\gamma$ is connected in $T$,
and contains the parent of $p\in N(x)$ exactly when $x=[p,\gamma]$ with
$\gamma\in \Var(\beta^-(p))$. A nonunit equation contributed at $p$ is
\emph{new} if its underlying equation of $\CI$ lies in
$\Eqs(\beta(p))\setminus\Eqs(\beta^-(p))$. By
Lemma~\ref{lem:exposed-variables}\ref{item:geometry-2}:
\begin{enumerate}[label=(P)]
\item\label{item:home-parent} at most one argument $x$ of an equation new at $p$ has the parent of $p$ in $N(x)$.
\end{enumerate}
An equation contributed at $p$ but not new there is already contributed
at the parent $q$ on the same variables. So every nonunit equation is new
at exactly one vertex, its \emph{home}: if it were new at $p\neq p'$, the
sets $N(x)$ of its (at least two) arguments would contain the path
between $p,p'$ and hence the parent of $p$ or of $p'$,
contradicting~\ref{item:home-parent}. By
Lemma~\ref{lem:exposed-variables}\ref{item:geometry-1}, distinct nonunit
equations have distinct homes.

\emph{The incidence graph of the nonunit equations is a forest.} Adding
them in a top-down order of their homes, a variable $x$ of a new equation
$e$ that is already present has a vertex in $N(x)$ outside the subtree of
$e$'s home, hence the parent of that home; by~\ref{item:home-parent}, $e$
meets the forest already built in at most one vertex.

\emph{$\mathcal L$ is unsolvable.} A solution $y$ gives
$\alpha_p(\gamma)=y([p,\gamma])$ satisfying the hypotheses of
Lemma~\ref{lem:local-realization}, hence a homomorphism $F\to G_1$. Since
$\hom(F,G_1)=0$, no such homomorphism exists, so $\mathcal L$ has no
solution.

\emph{A contradiction tree.} Let $\mathcal L'\subseteq\mathcal L$ be an
inclusion-minimal unsolvable subsystem. Some subset of its equations sums
to $0=1$ over $\F$, so by minimality all of them do. Thus every variable
occurring in $\mathcal L'$ has positive even degree in its incidence
graph. The incidence graph is a forest, since the nonunit equations
form a forest and each unit equation adds a leaf. In each component,
summing the equations cancels every variable. At least one component
therefore sums to $0=1$, and minimality implies that it is the entire
incidence graph.

Suppose a variable $x$ has degree $d\geq4$. Deleting $x$ from the
incidence tree gives $d$ components. Summing the equations in each
component gives $x=b_i$ for some $b_i\in\F$, because the component
contains exactly one equation involving $x$ and all incidences of
each of its other variables. The $b_i$ sum to $1$, so, as $d$ is even,
two of them differ. The equations of those two components give a
proper unsolvable subsystem, a contradiction. Thus every variable
has degree two.

Root the incidence tree at any variable $x_0$. Each equation node
derives a fact for its parent variable from the child variables,
starting with unit equations. As each variable other than $x_0$ has
one child equation, the two branches at $x_0$ give derivation trees
for $(x_0,c)$ and $(x_0,c')$. Their values are the sums of the
right-hand sides in the corresponding branches, so $c+c'=1$. This
gives a contradiction tree
with $|\mathcal L'|+1$ nodes (Definition~\ref{def:contradiction-trees}),
after replacing every class $[p,\gamma]$ by $\gamma$: nonunit equations
become equations of $\CI$ on distinct variables, and unit equations
become facts of $K_0$.

\emph{Size.} By Lemma~\ref{lem:exposed-variables}, each vertex of $F$
contributes at most one nonunit and four unit equations, so
$|\mathcal L'|\leq5|V(F)|$.
\end{proof}

\subsection{An exponential lower bound on witness size}
\label{subsec:hom-exponential}
The counter of Subsection~\ref{sec:implicit-counter} gives a lower
bound on contradiction-tree height and hence on the number of WL
rounds in Subsection~\ref{sec:round-lower-bounds}. To obtain a lower bound
on the number of nodes of every contradiction tree, we retain its
coordinate domains and replace each increment by the one-way gadget
of Lemma~\ref{lem:parity-oneway}. Theorem~\ref{thm:pattern-tree} then
turns this lower bound into one on witness order.

\begin{lemma}[Doubling along a relay chain]\label{lem:oneway-tree-size}
For $L\geq1$, take variables $x_0,\ldots,x_L$ and
$y_i,y'_i,y''_i$ for $i\in[L]$, with equations
\[
 x_{i-1}+y_i=0,\qquad x_{i-1}+y'_i=0,\qquad
 y_i+y'_i+y''_i=0,\qquad y''_i+x_i=0
 \quad(i\in[L]).
\]
With initial facts $x_0=0$ and $x_L=1$, every contradiction tree for this system
has at least $2^L$ leaves labeled $x_0=0$.
\end{lemma}
\begin{proof}
Put $M=2^L$ and assign
\[
 \lambda(x_i)=2^i\quad(0\leq i\leq L),\qquad
 \lambda(y_i)=\lambda(y'_i)=2^{i-1},\qquad
 \lambda(y''_i)=2^i\quad(1\leq i\leq L).
\]
For a variable $\xi$ of the chain, give the fact $\xi=0$ weight
$\lambda(\xi)$ and the fact $\xi=1$ weight $M-\lambda(\xi)$. Every inference has conclusion weight at most the
sum of its premise weights. For binary equations the weights are
equal at both ends. For a ternary equation the three $\lambda$
values are $t,t,2t$, where $2t\leq M$; the four satisfying bit
assignments give weight triples
\[
 (t,t,2t),\quad(t,M-t,M-2t),\quad
 (M-t,t,M-2t),\quad(M-t,M-t,2t).
\]
Each component is at most the sum of the other two.
The initial zero and one facts have weights $1$ and $0$.
Induction on any derivation tree therefore bounds its root weight
by its number of initial zero leaves. Opposite facts at any variable
have weights summing to $M$, so every contradiction tree needs at
least $M$ such leaves, including a contradiction inside a relay.
\end{proof}

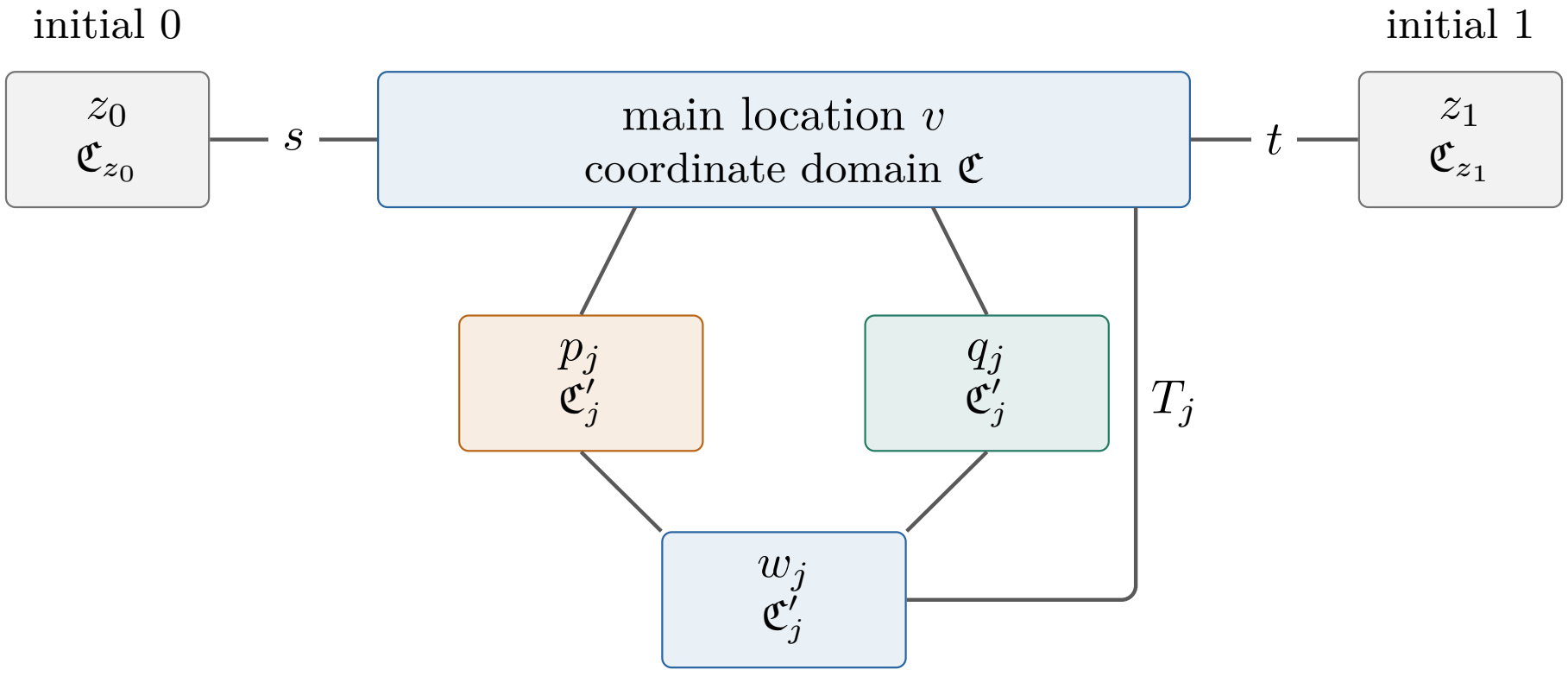
\begin{figure}
\centering
\resizebox{0.75\linewidth}{!}{%
\begin{tikzpicture}[x=1cm,y=1cm]
\node[counter main,minimum width=60mm] (main) at (0,0)
 {main location~$v$\\[-1pt]\footnotesize coordinate domain $\mathfrak{C}$};
\node[counter end,minimum width=15mm] (zero) at (-5,0)
 {$z_0$\\[-1pt]\footnotesize $\mathfrak{C}_{z_0}$};
\node[counter end,minimum width=15mm] (one) at (5,0)
 {$z_1$\\[-1pt]\footnotesize $\mathfrak{C}_{z_1}$};
\node[above=3pt,font=\footnotesize] at (zero.north) {initial $0$};
\node[above=3pt,font=\footnotesize] at (one.north) {initial $1$};
\draw[counter link] (zero) -- node[counter label] {$s$} (main);
\draw[counter link] (main) -- node[counter label] {$t$} (one);
\node[counter first,minimum width=18mm] (p) at (-1.5,-1.8)
 {$p_j$\\[-1pt]\footnotesize $\mathfrak{C}'_j$};
\node[counter second,minimum width=18mm] (q) at (1.5,-1.8)
 {$q_j$\\[-1pt]\footnotesize $\mathfrak{C}'_j$};
\node[counter main,minimum width=18mm] (w) at (0,-3.4)
 {$w_j$\\[-1pt]\footnotesize $\mathfrak{C}'_j$};
\draw[counter link] (-1.1,-0.5) -- (p.north);
\draw[counter link] (1.1,-0.5) -- (q.north);
\draw[counter link] (p.south) -- (w.north west);
\draw[counter link] (q.south) -- (w.north east);
\draw[counter link,rounded corners=3pt]
  (w.east) -- (2.6,-3.4) -- (2.6,-0.5);
\node[anchor=west,font=\small,inner sep=3pt] at (2.6,-1.95) {$T_j$};
\end{tikzpicture}%
}
\caption{One increment case $j$ of the relay counter. The private
locations $p_j,q_j,w_j$ all have domain $\mathfrak C'_j$. The two
equality schemas at $v$ supply the premises at $p_j$ and $q_j$ for
the ternary schema at $w_j$. The return schema applies $T_j$ at $v$.
The endpoint schemas are the same as in Figure~\ref{fig:counter-schemas}.}
\label{fig:relay-schema}
\end{figure}

\paragraph{A relay counter.}
Fix $k\geq3$ and $\ell\geq1$ and use the notation of
Subsection~\ref{sec:implicit-counter}. In particular, $m=(k-1)\ell$
and, for $0\leq j<m$, $\mathfrak C'_j$ and $T_j$ are the coordinate
domain and the successor map for increment case $j$. The \emph{relay
counter} $\widehat\CI^{k,\ell}_{\mathrm{ctr}}$ uses the same main
location $v$, endpoint locations $z_0,z_1$, endpoint schemas, and
initial facts as $\CI^{k,\ell}_{\mathrm{ctr}}$. For each $j$ it has
three private, uninitialized locations $p_j,q_j,w_j$, all with
domain $\mathfrak C'_j$. The one-way gate in~\eqref{eq:stall} now
gives four schemas of domain $\mathfrak C'_j$, with equations
\begin{equation}\label{eq:relay-increment}
 X_{v,a}+X_{p_j,a}=0,\quad
 X_{v,a}+X_{q_j,a}=0,\quad
 X_{p_j,a}+X_{q_j,a}+X_{w_j,a}=0,\quad
 X_{w_j,a}+X_{v,T_ja}=0
\end{equation}
for every address $a$ supported in $\mathfrak C'_j$. All argument
permutations are identities except for $T_j$ at $v$ in the last
schema. For a fixed $j$, the four sets of locations in
\eqref{eq:relay-increment} meet pairwise in at most one location.
Between different increment cases and the endpoint schemas, the
only shared location is $v$. Thus the schemas satisfy
\ref{item:schema-meet} of Definition~\ref{def:implicit-parity-system}.
Figure~\ref{fig:relay-schema} shows the schemas for a single increment case.

Write $L=2^m-1$ and let $a_0=s,a_1,\ldots,a_L=t$ be the addresses in
counter order. As in the proof of Lemma~\ref{lem:counter}, for every
$i\in[L]$ the unique increment case $j_i$ for $a_{i-1}$ is the position
of its first zero data bit. Hence $T_{j_i}a_{i-1}=a_i$. The equations in
\eqref{eq:relay-increment} at $j_i$ and $a_{i-1}$ replace this increment.

\begin{lemma}\label{lem:relay-size}
Write $\widehat\CI^{k,\ell}_{\mathrm{ctr}}=(W,\mathfrak C,(\mathfrak
C_v)_{v\in W},\CE,\iota)$. Then $\tau(\widehat\CI^{k,\ell}_{\mathrm{ctr}})<\infty$,
and
\[
 \sum_{v\in W}|\mathfrak C_v|+\sum_{e\in\CE}\bigl(|\mathfrak C_e|+2^{\rank B_e}\bigr)=\Theta_k(2^\ell).
\]
\end{lemma}
\begin{proof}
The endpoint schemas give $X_{v,s}=0$ and $X_{v,t}=1$ in the first
round. For each $i\in[L]$, the four equations for increment case
$j_i$ at $a_{i-1}$ give $X_{v,a_i}=0$ within three rounds of
$X_{v,a_{i-1}}=0$ by Lemma~\ref{lem:parity-oneway}. Thus
$X_{v,t}=0$ is derived by round $1+3L$ and
$\tau(\widehat\CI^{k,\ell}_{\mathrm{ctr}})<\infty$.

The main location contributes $|\mathfrak C_v|=k\cdot 2^\ell$,
giving the lower bound. As in Lemma~\ref{lem:counter-resources}, the
endpoint locations and their schemas contribute $O_k(1)$. For each
increment case $j$, every one of its four schemas $e$ has $B_e=B_j$,
the restricted check matrix of $\mathfrak C'_j$. Thus by
Observation~\ref{obs:counter-domain-size} the three private locations
and four schemas contribute
\[
 7|\mathfrak C'_j|+4\cdot 2^{\rank B_j}
 \leq (7k+4\cdot 2^{k-1})2^{\ell-r_j},
 \qquad r_j=\lfloor j/(k-1)\rfloor .
\]
Each $r\in\{0,\dots,\ell-1\}$ occurs as $r_j$ exactly $k-1$ times.
Since $\sum_{r=0}^{\ell-1}2^{\ell-r}=2^{\ell+1}-2$, the contribution
of all increments is $O_k(2^\ell)$. This gives the upper bound.
\end{proof}

\begin{lemma}[No small contradiction tree]\label{lem:relay-tree}
Every contradiction tree of $\widehat\CI^{k,\ell}_{\mathrm{ctr}}$ has at
least $2^L$ nodes, where $L=2^m-1$.
\end{lemma}
\begin{proof}
We first list the variables and equations of
$\widehat\CI^{k,\ell}_{\mathrm{ctr}}$. Every address is a counter
value, so the variables at $v$ are $X_{v,a_0},\ldots,X_{v,a_L}$.
The constraints defining $\mathfrak C'_j$ act on each data block
separately, so an address is supported in $\mathfrak C'_j$ exactly
when its data bits have the form $1^j0x$, that is, when its first
zero data bit is at position $j$. Hence the variables at
$p_j,q_j,w_j$ are indexed by exactly the addresses $a_{i-1}$ with
$j_i=j$, and each such address contributes exactly the four
equations~\eqref{eq:relay-increment} at $j_i$ and $a_{i-1}$. By
Lemma~\ref{lem:checksum}, the endpoint locations carry only
$X_{z_0,s}$ and $X_{z_1,t}$. Setting
\[
 x_i=X_{v,a_i}\quad(0\leq i\leq L),\qquad
 (y_i,y'_i,y''_i)=
 (X_{p_{j_i},a_{i-1}},X_{q_{j_i},a_{i-1}},X_{w_{j_i},a_{i-1}})
 \quad(i\in[L]),
\]
the system therefore consists of the chain of
Lemma~\ref{lem:oneway-tree-size}, the two endpoint equalities
$X_{z_0,s}=x_0$ and $X_{z_1,t}=x_L$, and the initial facts
$X_{z_0,s}=0$ and $X_{z_1,t}=1$.

Now take a contradiction tree $D$ of
$\widehat\CI^{k,\ell}_{\mathrm{ctr}}$ and contract the endpoint
equalities: relabel $X_{z_0,s}$ as $x_0$ and $X_{z_1,t}$ as $x_L$,
and splice out every node that used an endpoint equality, which
now has a single child with its own label. The result is a
contradiction tree of the chain with initial facts $x_0=0$ and
$x_L=1$, with at most $|D|$ nodes. Its leaves labeled $x_0=0$ are
the images of the leaves of $D$ labeled $X_{z_0,s}=0$, since $x_0$
carries no initial fact in $\widehat\CI^{k,\ell}_{\mathrm{ctr}}$.
By Lemma~\ref{lem:oneway-tree-size}, $D$ has at least $2^L$ such
leaves and therefore at least $2^L$ nodes.
\end{proof}

We restate Theorem~\ref{thm:main-witness-size} before giving its proof.

\mainwitnesssize*

\begin{proof}
Fix $k\geq3$. For each $\ell\geq1$, let
$G_0^{(\ell)},G_1^{(\ell)}$ be the graphs constructed from
$\widehat\CI^{k,\ell}_{\mathrm{ctr}}$ in
Subsection~\ref{subsec:graph-construction}, and let $n_\ell$ be
their common number of vertices. Lemma~\ref{lem:relay-size}
gives a finite conflict time and, together with~\eqref{eq:size},
gives $n_\ell=\Theta_k(2^\ell)$. Theorems~\ref{thm:compiler}
and~\ref{thm:game-wl} therefore imply that
$k$-WL distinguishes $G_0^{(\ell)}$ and $G_1^{(\ell)}$.

Let $F$ be any witness for this pair. It admits a one-vertex tree
decomposition of width at most~$k$, so Theorem~\ref{thm:pattern-tree}
gives a contradiction tree of
$\widehat\CI^{k,\ell}_{\mathrm{ctr}}$ with at most $5|V(F)|+1$
nodes. Lemma~\ref{lem:relay-tree}, applied with
$L_\ell=2^{(k-1)\ell}-1$, therefore gives
\[
 5|V(F)|+1\geq2^{L_\ell},
 \qquad\text{so}\qquad
 |V(F)|\geq\frac{2^{L_\ell}-1}{5}.
\]
Since $n_\ell=\Theta_k(2^\ell)$, we have $L_\ell=\Theta_k(n_\ell^{k-1})$
and thus $|V(F)|\geq2^{\Omega_k(n_\ell^{k-1})}$. As $n_\ell\to\infty$,
for every $n_0$ we can take $\ell$ with $n_\ell\geq n_0$ and set
$n=n_\ell$ and $G_\varepsilon=G_\varepsilon^{(\ell)}$ for
$\varepsilon\in\F$.
\end{proof}

\subsection{A matching upper bound on witness size}
\label{sec:hom-upper-bound}
We complement Theorem~\ref{thm:main-witness-size} with a general upper
bound, independent of $\CI$ and of the construction in
Section~\ref{sec:hom-patterns}: \emph{every} pair of $n$-vertex graphs distinguished
by $k$-WL already has a witness of order exponential in the
iteration number bound of $k$-WL. With the stabilization bound of
D\"oring and Neuen~\cite{DN}, this shows that Theorem~\ref{thm:main-witness-size}
is tight up to a logarithmic factor in the exponent
(Corollary~\ref{cor:witness-upper}).

Throughout this section, fix $k\geq2$ and colored graphs $G,H$ (in the
sense of Section~\ref{sec:preliminaries}); as there, $\hom(F,\cdot)$ counts color-preserving
homomorphisms. We freely use the $k$-WL coloring $\chi^{(r)}_k[\cdot]$,
atomic types $\operatorname{atp}$, and the notions of stabilizing and
distinguishing after $r$ rounds, all from Section~\ref{sec:preliminaries}.
Put
\[
 X=V(G)^k\sqcup V(H)^k
\]
and let $\chi_r\colon X\to\mathcal K_r$ restrict to $\chi^{(r)}_k[G]$ on
$V(G)^k$ and to $\chi^{(r)}_k[H]$ on $V(H)^k$; colors are named
canonically across both graphs, so this is well defined, and its color
classes partition $X$.

\paragraph{Labeled graphs.}
We use the framework of homomorphism tensors and labeled graphs
of~\cite{MR2020,GRS2025,SeppeltThesis2024}, refining an argument
of~\cite{seppelt_algorithmic_2024}. A \emph{$k$-labeled graph}
$\boldsymbol F=(F,\boldsymbol u)$ consists of a graph $F$ and a tuple
$\boldsymbol u\in V(F)^k$ whose entries need not be distinct. Here $F$
may have loops, parallel edges, and any number of unary color
predicates on each vertex; homomorphisms must respect these
predicates. Its \emph{tensor} $\boldsymbol F_{G\oplus H}\colon
X\to\mathbb Q$ -- the concatenation of its homomorphism count vectors
on $G$ and on $H$ -- maps $\boldsymbol v\in V(G)^k$ to the number of
homomorphisms $h\colon F\to G$ with $h(\boldsymbol u)=\boldsymbol v$, and
similarly on $V(H)^k$. Every homomorphism $h$ determines the tuple
$h(\boldsymbol u)$, so
\begin{equation}\label{eq:tensor-sum}
 \sum_{\boldsymbol v\in V(G)^k}\boldsymbol F_{G\oplus H}(\boldsymbol v)=\hom(F,G).
\end{equation}
Let $\mathcal L_s$ be the set of $k$-labeled graphs $\boldsymbol F$
of order at most $s$ having a tree decomposition of width at most $k$
with a bag containing every label. Let $\mathcal V_s\leq\mathbb Q^X$ be
the span of their tensors. Then $\mathcal V_s\subseteq\mathcal V_{s+1}$.

We use two operations on labeled graphs
(cf.~\cite[Section~3.2]{SeppeltThesis2024}).
\begin{enumerate}
 \item \emph{Gluing.} For $\boldsymbol F=(F,\boldsymbol u),\boldsymbol
 F'=(F',\boldsymbol u')$, take the disjoint union and identify $u_i$
 with $u'_i$ for every $i$, keeping the labels. The tensor of the
 result is $\boldsymbol F_{G\oplus H}\boldsymbol F'_{G\oplus H}$,
 computed pointwise, and its order is at most $|V(F)|+|V(F')|$.
 Joining the two label bags by a tree edge gives a decomposition of
 width at most $k$ with a bag containing every label; only labels lie
 in both parts.
 \item \emph{Extension.} For $\boldsymbol F_1=(F_1,\boldsymbol
 u^1),\ldots,\boldsymbol F_k=(F_k,\boldsymbol u^k)$, take a fresh
 vertex $w$ and labels $b_1,\ldots,b_k$ forming $\boldsymbol b$. In the
 disjoint union of the $F_j$, identify $u^j_j$ with $w$ and $u^j_i$
 with $b_i$ for $i\neq j$, and label the result by $\boldsymbol b$.
 Its tensor is
 \[
  \boldsymbol v\longmapsto\sum_{x}\prod_{j=1}^k(\boldsymbol F_j)_{G\oplus H}
   \bigl(\boldsymbol v[x/j]\bigr),
 \]
 where $x$ ranges over the graph containing $\boldsymbol v$. Every
 identified vertex was a label, so the order is at most
 $\sum_j|V(F_j)|$. Attach each label bag to a central bag
 $\{b_1,\ldots,b_k,w\}$, of at most $k+1$ vertices, which contains
 every new label.
\end{enumerate}
Both tensors are multilinear in the input tensors, so these operations
extend to the spans: gluing maps $\mathcal V_s\times\mathcal V_{s'}$
into $\mathcal V_{s+s'}$, and extension maps $\mathcal V_s^k$ into
$\mathcal V_{ks}$.

\begin{lemma}[Polynomial closure]\label{lem:polynomial-closure}
Let $\mathcal G$ be a finite set of functions on a finite set $X$ of
size $M\geq1$. Let $A_d$ be the span of the products of at most $d$
elements of $\mathcal G$, where the empty product is the constant
function $1$. Then $A_{M-1}$ has a basis of $\{0,1\}$-vectors with
pairwise disjoint supports.
\end{lemma}
\begin{proof}
We have $A_{d+1}=A_d+\mathcal G\cdot A_d$. If $A_{d+1}=A_d$, then
$A_{d+2}=A_d+\mathcal G\cdot A_d=A_{d+1}$, so the chain is constant
from $d$ on. Since $\dim A_0=1$ and $\dim A_d\leq M$, the chain is
constant from $d=M-1$ on, so $A\coloneqq A_{M-1}$ contains $1$ and is
closed under multiplication. Call $x,y\in X$ equivalent if $f(x)=f(y)$
for all $f\in A$. For an equivalence class $\alpha$ and a basis $B$ of
$A$, the product
\[
 \prod_{f\in B}\ \prod_{y\in f(X)\setminus\{f(\alpha)\}}
 \frac{f-y}{f(\alpha)-y}
\]
is the $\{0,1\}$-vector supported on $\alpha$ and lies in $A$ by
closure. These vectors have disjoint supports and span $A$, since
every $f\in A$ is constant on each class.
\end{proof}

\begin{theorem}[Witness size from rounds]\label{thm:witness-from-rounds}
\laxarchive{WitnessFromRounds}
Let $r\geq0$. If $k$-WL distinguishes $G$ and $H$ after $r$ rounds, then
some graph~$F$ with $\operatorname{tw}(F)\leq k$ and
\[
 |V(F)|\leq k(kM)^r \qquad \text{for } M \coloneqq |V(G)|^k+|V(H)|^k
\]
satisfies $\hom(F,G)\neq\hom(F,H)$.
\end{theorem}
\begin{proof}
Put $s_r=k(kM)^r$. We show by induction on $r\geq0$ that every
color-class indicator of $\chi_r$ lies in $\mathcal V_{s_r}$, and then
use this for the given $r$.

\emph{Round zero.} The class of $\boldsymbol v$ records its atomic type
$\operatorname{atp}(\boldsymbol v)$: a partition $\pi$ of $[k]$ together with
the adjacencies and colors of its entries. Let $\boldsymbol
F_\pi=(F_\pi,\boldsymbol u)$ have one vertex per block of $\pi$, with
$u_i$ the block of $i$. Its tensor is the
indicator of the tuples whose equality type is coarser than or equal
to $\pi$. M\"obius inversion on the partition lattice gives the
indicator of type exactly $\pi$. Adjacency and color conditions
multiply this by indicators of edges and colors, and their negations
$1-[\cdot]$ expand by inclusion--exclusion into further edges and
color predicates. Thus every class indicator is a linear combination
of tensors of labeled graphs whose at most $k$ vertices are all
labels. These lie in $\mathcal L_k$, and $s_0=k$.

\emph{From round $r$ to $r+1$.} For a tuple $\boldsymbol c=(c_1,\ldots,c_k)$
of round-$r$ classes,
\[
 N_{\boldsymbol c}(\boldsymbol v)=\sum_x\prod_{j=1}^k[\chi_r(\boldsymbol v[x/j])=c_j]
\]
is the extension of $k$ class indicators. By induction and
multilinearity, $N_{\boldsymbol c}\in\mathcal V_{ks_r}$. The round-$(r+1)$
color of $\boldsymbol v$ consists of $\chi_r(\boldsymbol v)$ and the counts
$N_{\boldsymbol c}(\boldsymbol v)$, since colors are named canonically,
so each round-$(r+1)$ class indicator is a function of the values of
\[
 \mathcal G=\{[\chi_r=c]:c\text{ a round-}r\text{ class}\}
  \cup\{N_{\boldsymbol c}:\boldsymbol c\},
\]
all of which lie in $\mathcal V_{ks_r}$. The constant function $1$ is
the tensor of $k$ distinct isolated labeled vertices, which lies in
$\mathcal L_k$. Take the basis of $A_{M-1}\supseteq\mathcal G$ from
Lemma~\ref{lem:polynomial-closure}. Every $g\in\mathcal G$ is constant
on the support of each basis vector, hence so is every round-$(r+1)$
class indicator, which is therefore a sum of basis vectors. So each
new class indicator lies in $A_{M-1}$, i.e.\ is a linear combination
of products of at most $M-1$ elements of $\mathcal V_{ks_r}$. By gluing, each such product lies in
$\mathcal V_{\max\{k,(M-1)ks_r\}}\subseteq\mathcal V_{s_{r+1}}$.

\emph{Unlabeling.} Choose a round-$r$ class $c$ with
$|c\cap V(G)^k|\neq|c\cap V(H)^k|$, and write
$[\chi_r=c]=\sum_i\lambda_i(\boldsymbol F_i)_{G\oplus H}$ with
$\boldsymbol F_i=(F_i,\boldsymbol u^i)\in\mathcal L_{s_r}$. Summing over $V(G)^k$ and over
$V(H)^k$ and applying~\eqref{eq:tensor-sum},
\[
 \sum_i\lambda_i\bigl(\hom(F_i,G)-\hom(F_i,H)\bigr)
 =|c\cap V(G)^k|-|c\cap V(H)^k|\neq0.
\]
Some $F_i$ therefore distinguishes $G$ and $H$; forgetting its labels
keeps a tree decomposition of width at most $k$, and
$|V(F_i)|\leq s_r$. As $\hom(F_i,G)$ and $\hom(F_i,H)$ are not both
zero, $F_i$ has no loop and no vertex with two distinct color
predicates, since every vertex of $G,H$ has exactly one color. Merging
parallel edges changes neither homomorphism counts, treewidth, nor
order. Finally, $\hom(F_i,\cdot)$ is the sum of $\hom(F',\cdot)$ over
all colorings $F'$ of the uncolored vertices of $F_i$, so one such
colored graph $F'$, of the same order and treewidth, distinguishes $G$
and $H$.
\end{proof}

\begin{corollary}[Witness size upper bound]\label{cor:witness-upper}
\laxarchive{WitnessUpperBound}
Let $k\geq2$, and let $G,H$ be $k$-WL-distinguished graphs with at most
$n$~vertices each. Then some graph $F$ with $\operatorname{tw}(F)\leq k$
and $\hom(F,G)\neq\hom(F,H)$ satisfies $|V(F)|\leq2^{O_k(n^{k-1}\log n)}$.
\end{corollary}
\begin{proof}
Assume $n \geq 2$. 
Write $R_k(n)$ for the maximum, over colored graphs on at most $n$
vertices, of the number of rounds after which $k$-WL stabilizes.
Let $r$ be the first round whose histograms differ. Since $G$
stabilizes after at most $R_k(n)$ rounds, $r\leq R_k(n)+1$
(Section~\ref{sec:preliminaries}, p.~\pageref{fact:wl-compare}).
Apply Theorem~\ref{thm:witness-from-rounds} with this $r$ and
$M\leq2n^k$ to get
\[
 \log_2|V(F)|\leq\log_2k+\bigl(R_k(n)+1\bigr)\log_2\bigl(2kn^k\bigr).
\]
D\"oring and Neuen prove $R_2(n)\leq5(n-1)$ and
$R_k(n)=O_k(n^{k-1})$ for $k\geq3$~\cite{DN}, so in either case
$R_k(n)+1=O_k(n^{k-1})$ and $\log_2(2kn^k)=O_k(\log n)$, giving
$|V(F)|\leq2^{O_k(n^{k-1}\log n)}$.
\end{proof}

Closing the logarithmic gap between \cref{cor:witness-upper,thm:main-witness-size} would
require either reducing this degree or forcing polynomial branching at
each step of the lower-bound construction.

\bibliographystyle{plainurl}
\bibliography{references}

\end{document}